\documentclass[a4paper,11pt]{article}
\pdfoutput=1 

\usepackage{jheppub} 
\usepackage{physics}
\usepackage{stmaryrd}
\usepackage[T1]{fontenc} 
\usepackage{appendix}
\usepackage{amsmath, amssymb, graphicx}
\usepackage{amsfonts}
\usepackage{stmaryrd}
\usepackage{mathtools}
\usepackage{tikz}
\usetikzlibrary{arrows.meta}
\usepackage{ifthen}

\usepackage{bbding,twemojis}
\usepackage{subcaption}

\usetikzlibrary{decorations.pathmorphing,arrows.meta}

\newcommand{\nn}{\nonumber \\}
\newcommand{\del}{\partial}
\newcommand{\gym}{g_{\text{YM}}}

\newcommand{\dexpval}[2][\big]{#1\langle\mkern-4.5mu#1\langle #2 #1\rangle\mkern-4.5mu#1\rangle}

\newcommand{\Fhyp}[6]{{}_3F_2\!\left(\begin{matrix}#1,\,#2,\,#3\\ #4,\,#5\end{matrix};#6\right)}

\newcommand{\circcolon}{\mathpalette\circcolonInner{}}
\newcommand{\circcolonInner}[2]{%
  \vcenter{\offinterlineskip\mathsurround=0pt
    \hbox{$\circcolonSize{#1}\circ$}%
    \kern0.2ex
    \hbox{$\circcolonSize{#1}\circ$}}}
\newcommand{\circcolonSize}[1]{%
  \ifx#1\displaystyle\scriptstyle\else
  \ifx#1\textstyle\scriptstyle\else
  \scriptscriptstyle\fi\fi}

\newcommand{\normord}[1]{\mathopen{\circcolon}\mskip2mu#1\mskip2mu\mathclose{\circcolon}}

\def\cO{{\mathcal O}}

\def\cI{{\mathcal{I}}}
\def\cH{{\mathcal{H}}}
\def\cF{{\mathcal{F}}}

\def\equationautorefname~#1\null{Eq.~(#1)\null}
\def\figureautorefname~#1\null{Figure~#1\null}
\def\sectionautorefname~#1\null{Section~#1\null}
\def\appendixautorefname~#1\null{Appendix~#1\null}

\title{On the universality of giant correlators}

\usepackage{tocloft}

\author[\twemoji{four leaf clover},\twemoji{shamrock}]{Nejc Ceplak}
\author[\twemoji{shamrock},\twemoji{croissant}]{Adolfo Holguin}
\author[\twemoji{shamrock}]{Hiroki Kawai} 
\author[\twemoji{evergreen tree}]{Wayne W. Weng}

\affiliation[\twemoji{four leaf clover}]{School of Mathematics \& Statistics, University College Dublin, Belfield, Dublin 4, Ireland}
\affiliation[\twemoji{shamrock}]{School of Mathematics and Hamilton Mathematics Institute, Trinity College Dublin, 17 Westland Row, Dublin 2, Ireland}
\affiliation[\twemoji{croissant}]{Laboratoire de Physique \& Institut Philippe Meyer,  \'Ecole Normale Sup\'erieure, \\Universit\'e PSL, CNRS, Sorbonne Universit\'e, Universit\'e Paris Cit\'e, \\
24 rue Lhomond, F-75005, Paris, France}

\affiliation[\twemoji{evergreen tree}]{Leinweber Institute for Theoretical Physics, Stanford University, Stanford, CA 94305, USA}

\emailAdd{nejc.ceplak@ucd.ie}
\emailAdd{adolfo.holguin@phys.ens.psl.eu}
\emailAdd{kawaih@tcd.ie}
\emailAdd{enyaw@stanford.edu}

\abstract{We study heavy-heavy-light-light integrated correlators of giant graviton operators in $U(N)$ $\mathcal N=4$ supersymmetric Yang-Mills (SYM) theory. These correlators are known to have universal features which are independent of the choice of heavy operator at strong 't Hooft coupling to leading planar and, in some cases, to subplanar orders in the $1/N$ expansion. We provide an explanation for this surprising universal behavior and prove that the universality persists to finite $N$ for a single sphere and AdS giant as well as for two sphere giants. We also argue that this finite $N$ universality holds for generic configurations of heavy Schur polynomial operators with dimension $\Delta \sim N$ corresponding to finite number of D3 giant gravitons. This is done by mapping the problem to a complex matrix model. In the complex matrix model description, the universal behavior is identified with contributions arising from the edge of the eigenvalue distribution. We check our proposal by explicit computation of the finite $N$ integrated correlators in many examples.

}

\begin{document} 
\maketitle
\flushbottom

    
\section{Introduction}
Understanding quantum field theory at strong coupling remains a central challenge for theoretical physics. Tackling this issue has led to the development of many non-perturbative techniques in field theory with varying degrees of applicability, with planar $\mathcal{N}=4$ SYM serving as a benchmark example. While the spectral problem of the theory in the planar limit is solved \cite{Gromov:2009tv}, higher-point correlation functions and the spectral problem for heavy operators whose conformal dimensions, $\Delta$, scale with some power of the rank of the gauge group, $N$, remain an important challenge. Correlation functions involving operators with dimensions $\Delta\sim N^2$ are particularly important for probing quantum aspects of the AdS/CFT correspondence. Unfortunately, 
there are only a few methods for reliably computing such observables outside of protected operators, and even then the large-$N$ expansion is not sufficiently well understood.

A more promising target are correlators involving half-BPS operators or dimensions of order $N$ \cite{Corley:2001zk, Hashimoto:2000zp, Balasubramanian:2001nh}. These have a holographic description in terms of probe branes in AdS$_5\times S^5$ \cite{McGreevy:2000cw} and encode non-perturbative aspects of the dual string theory description.  One important class is correlation functions of two determinant operators and two chiral primaries, which describe the scattering of closed strings off maximal sphere giant gravitons. Such observables have been the subject of recent studies at weak \cite{Jiang:2019xdz, Caron-Huot:2023wdh, He:2026ios, Jiang:2023uut} and strong coupling \cite{Chen:2026ium}, and their inherent integrability \cite{Berenstein:2005vf} provides some hope that these heavy-heavy-light-light (HHLL) correlators could be determined at finite 't Hooft coupling $\lambda = \gym^2 N$, although generic giant graviton configurations are expected to be outside of the scope of integrability.

A related observable that is accessible to localisation is the integrated four-point correlator of two half-BPS operators and two chiral primaries in the stress-tensor multiplet. Many results exist for integrated correlators involving single-trace operators $\langle \cO_p \cO_p \cO_2 \cO_2\rangle$ 
\cite{Binder:2019jwn, Chester:2020dja, Chester_2021a, Chester_2021b, Dorigoni_2021a, Dorigoni_2021b, Dorigoni:2022cua}. Such observables provide nontrivial constraints on higher-derivative corrections to the type IIB supergravity effective action. More recently these results have been extended to giant graviton operators in the 't Hooft limit and at finite $N$, as well as to operators dual to a special class of bubbling geometries \cite{Brown:2024tru, Brown:2025huy, Brown:2026dhy, Paul:2023rka, Aprile:2026urq}.

One notable feature of integrated correlators involving giant gravitons is that their strong-coupling asymptotics share a tower of universal stringy corrections. Such terms are also known to appear in other integrated correlators in $\mathcal{N}=2$ theories \cite{DeLillo:2025stg}. This universal tower was first noticed at leading order in the 't Hooft expansion \cite{Brown:2025huy}, and found to persist at subleading order in the $1/N$ expansion for the maximal giant operator \cite{Brown:2026dhy}, although its origin is unclear from the analysis therein. Our goal in this note is to understand the origin of this universal behavior in (integrated) giant correlators, and to generalize it to generic families of integrated correlators involving multiple giants. 
We will show that for $n_{S}$ sphere and $n_{\text{AdS}}$ AdS giants whose
RR charges differ at large $N$, corresponding to branes at finite separation
in the bulk, the integrated correlator at strong coupling contains a universal tower, to all orders in $1/N$, of the schematic form
\begin{equation}\label{eq:multi-giants-universality}
    \mathcal{I}_{\mathcal{H}}(\lambda; N)\supset \sum_{g=0}^\infty \sum_{n=-g, \neq 0}^\infty\left[ \frac{\Tilde{N}^{2-2g}}{\tilde{\lambda}^{n+\frac{1}{2}}}- \frac{N^{2-2g}}{\lambda^{n+\frac{1}{2}}}\right]C_n^{(g)}
\end{equation}
where $\Tilde{N}= N+ (n_S-n_{\text{AdS}}), \tilde{\lambda}= \gym^2 \tilde{N}$, and the coefficients $C_n^{(g)}$ are independent of the precise details of the heavy operator.
A similar statement holds for non-generic operators such as those describing stacks of small numbers of branes, although the $1/N$ expansion depends on some details of the operator in those cases.
One interesting example we will consider is the heavy operator corresponding to a hook-shaped Young diagram. It has $n_S - n_{\text{AdS}} = 0$ so $\Tilde N = N$ and $\Tilde \lambda = \lambda$, and indeed it admits no universal term. 

One of the main obstacles to calculating integrated correlators of generic
heavy operators on $\mathbb{R}^4$ is that localisation is performed on $S^4$,
where the inserted operators are mixtures of $\mathbb{R}^4$ operators of
different dimensions. Isolating a given heavy operator therefore requires an orthogonalization over a large number of multi-trace operators,
which is computationally demanding for  at large $N$.
This was partially overcome in \cite{Brown:2024tru} by mapping the problem to the computation of certain protected three-point functions of multi-trace operators on the plane. A normal ordering prescription was introduced in \cite{Kazakov:2024ald} via an integral transform which expresses normal-ordered operators in the form of a Slater determinant. 

A related approach was considered in \cite{Anempodistov:2025maj} in which the normal ordering of operators was taken into account by lifting the Hermitian one-matrix model calculation for protected three-point functions to a complex matrix model. This approach has the advantage of treating all heavy operators in a democratic way, thus making the large-$N$ description of the correlator manifest for all heavy operators. Our approach will be to adapt the techniques developed in \cite{Anempodistov:2025maj} to the localisation calculation of integrated correlators involving giant gravitons. We will focus on the $U(N)$ gauge group, but the extension to other Lie groups such as $SU(N)$ should be straightforward by properly modifying the integration measure. In doing this we provide a streamlined approach to computing  $\langle \mathcal{H} \mathcal{H} \mathcal{O}_2 \mathcal{O}_2\rangle$ both in the large-$N$ limit and at finite $N$ for general heavy operators $\cH$ whose dimension grows as $\Delta_{\cH} \sim N$. A more in-depth study of these complex matrix models, in particular for those associated with integrated correlators for $\Delta_{\mathcal{H}}\sim N^2$ (which break the universal features) will be the subject of a companion paper.

\begin{figure}[t]
    \centering
    \begin{subfigure}[c]{0.4\textwidth}
    \includegraphics[width=\linewidth]{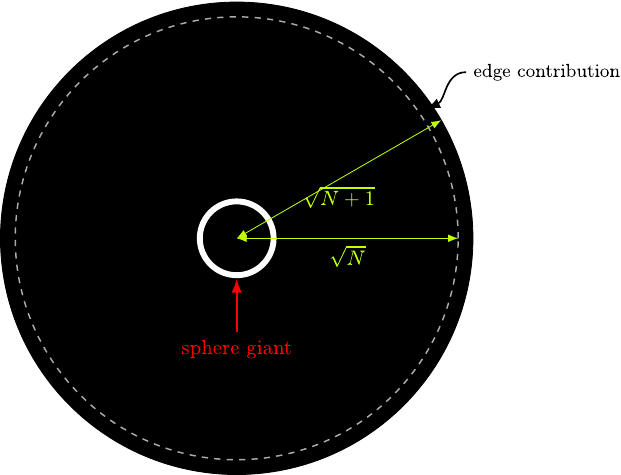}
    \caption{\label{fig:sphere-gg-distribution}}
    \end{subfigure}
    \begin{subfigure}[c]{0.4\textwidth}
    \includegraphics[width=\linewidth]{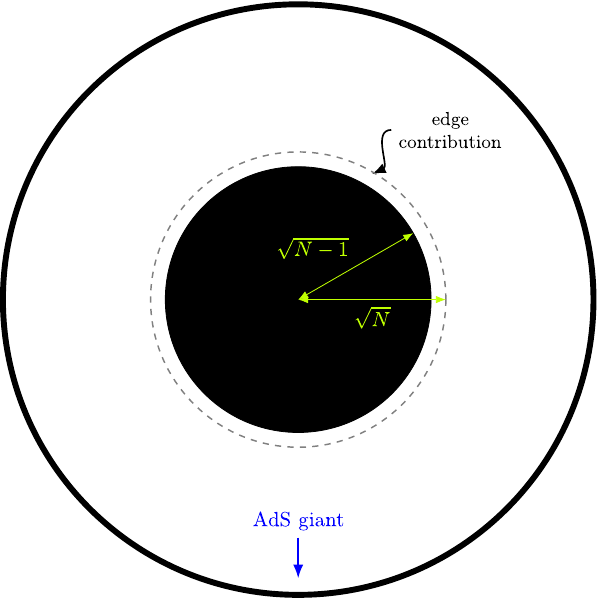}
    \caption{\label{fig:AdS-gg-distribution}}
    \end{subfigure}
    \caption{The eigenvalue distributions corresponding to the (a) single sphere giant and (b) single AdS giant states. A ring is subtracted or added to the vacuum distribution, which is a disk of radius $\sqrt{N}$. The disk changes its radius and gives the edge contribution. }
    \label{fig:gg-distribution}
\end{figure}

The complex matrix integrals can be computed using the eigenvalue density functions which are directly related to the fermion-droplet picture of the half-BPS states at large $N$~\cite{Berenstein:2004kk, Lin:2004nb}. 
For a single giant graviton, the density is obtained by the insertion of a ring inside or outside the Fermi surface accompanied by a shift of the Fermi surface by a unit level (\autoref{fig:gg-distribution}). 
We find that the contributions from the level shift at the edge are independent of the details of the heavy operator and lead to the universal terms \autoref{eq:multi-giants-universality} at large $N$.
More general cases involving a finite number of giants are also considered; the insertion of $n_S$ sphere and $n_{\text{AdS}}$ AdS giants induces a surface shift by $n_S - n_{\text{AdS}}$ levels, resulting in the same universal tower as long as the rings are separated and do not overlap at large $N$.

The class of the integrated correlators we are interested in for the $U(N)$ theory is $SL(2, \mathbb Z)$ modular invariant and admits a spectral decomposition in terms of the non-holomorphic Eisenstein series. 
This provides an exact expression of the correlator, including all Yang-Mills instanton sectors. 
Moreover, this spectral decomposition  provides both the weak and strong 't Hooft coupling expansion at large $N$, to all orders.
The resurgent structure of the strong-coupling expansion indicates the non-perturbative corrections, which correspond to the fundamental strings ending on the giant gravitons. 
We will describe their geometric interpretation in the free-fermion picture.

This paper is structured as follows. In \autoref{sec:review}, we review the half-BPS operators in $\mathcal N= 4$ SYM and the calculation of the integrated correlators using supersymmetric localisation. 
In \autoref{sec:complex-MM}, we review aspects of the complex matrix model and explain how the insertion of heavy operators can be understood as the modification of the integration kernel. In \autoref{sec:example-H}, we explicitly compute the maximal giant correlator at both large and finite $N$, reproducing the result of \cite{Brown:2026dhy}. We also list the results for other heavy operators at finite $N$ that will be useful for discussing the universality. 
In \autoref{sec:modular-completion}, we explicitly perform the modular completion of the correlator for a subdeterminant and demonstrate how to obtain the small-$\lambda$ expansion in the 't Hooft limit. 
In \autoref{sec:strong-coupling-universality}, we discuss the large-$\lambda$ expansion of the subdeterminant correlator and the appearance of the universality. We also discuss the non-perturbative corrections in this strong coupling expansion.  We conclude with a discussion in \autoref{sec:discussion}. 
\autoref{app:ginibre} includes detailed derivations of the eigenvalue densities for several classes of heavy operator insertions. 
\autoref{app:Overlaps} explains the technical details on how to extract the double-trace correlators using the generating functions of the moments and the Mellin transform. 
In \autoref{app: SU(N) maximal}, we demonstrate the way to obtain the correlators in $SU(N)$ theory from our $U(N)$ results.

\section{Review of giant operators and integrated correlators\label{sec:review}}
We begin by reviewing some facts about half-BPS operators, their descriptions as giant gravitons, and their integrated correlators. 
\subsection{Half-BPS Operators and Giants}
Half-BPS operators in $\mathcal{N}=4$ SYM can be described in terms of a complex scalar field $X(x, \Vec y)= \Vec y \cdot \Vec \phi(x)$, where the R-symmetry polarization $\Vec y$ is a null six-vector ($\Vec y \cdot \Vec y = 0$). 
Such operators are often called \textit{chiral primaries} since they are always the primary component of the short multiplet under the superconformal symmetry.
For our purposes we can choose $X= \Vec y \cdot \Vec \phi = \phi_5+ i \phi_6$. A general gauge invariant half-BPS operator is a linear combination of multi-trace operators constructed from this $X$:
\begin{equation}
     O_{\Vec p} = O_{[p_1, ..., p_m]} = \tr(X^{p_1}) \cdots \tr(X^{p_m}).
\end{equation}
An important property of these operators is that their two- and three-point functions are protected and can be determined at the free theory point. It is also well known that the multi-trace operators do not form an orthogonal basis of operators at finite $N$; for the $U(N)$ gauge theory a natural orthogonal basis of operators was introduced in \cite{Corley:2001zk}. The Schur polynomial operators are labelled by an irreducible representation $R$ of $U(N)$, or equivalently a Young diagram (YD) with $n_R$ boxes with at most $N$ rows:
\begin{equation}
   O_R= \frac{1}{n_R!}\sum_{\sigma \in S_{n_R}}\chi_R(\sigma) \Tr\left[X^{\otimes n_R}\, \sigma\right].
\end{equation}
The sum on the right-hand side is over permutations in $S_{n_R}$ weighted by the character in the irreducible representation of $S_{n_R}$ associated with the Young diagram of $R$. 

We will consider a subclass of these operators, associated with YDs built from an order-one number of long rows and/or long columns, each of length of order $N$.
We will also assume that the lengths of adjacent long rows, and of adjacent long columns, differ by an amount of order $N$.
Such operators are known to have a holographic description in terms of giant gravitons isolated from each other in AdS$_5\times S^5$, where every long column in the YD is associated with a sphere giant graviton and every long row corresponds to an AdS giant graviton \cite{Corley:2001zk}.

\begin{figure}[tbp]
\centering
\begin{tikzpicture}[
  line cap=round,
  line join=round,
  mapping/.style={
    -{Stealth[length=1.3mm,width=.9mm,fill=white]},
    line width=.5pt,
    densely dotted,
    preaction={draw=white,line width=1.05pt}
  }
]

\begin{scope}[x=.23cm,y=-.23cm]
  \draw[line width=.8pt]
    (0,0)--(16,0)--(16,1)--(11,1)
    --(11,2)--(3,2)--(3,6)--(2,6)
    --(2,10)--(1,10)--(1,14)--(0,14)
    --cycle;
\end{scope}

\begin{scope}[shift={(6.7,-1.61)}]
  \fill[black] (0,0) circle[radius=1.9524cm];
  \fill[white] (0,0) circle[radius=1.9348cm];
  \fill[black] (0,0) circle[radius=1.8448cm];
  \fill[white] (0,0) circle[radius=1.8263cm];
  \fill[black] (0,0) circle[radius=1.6705cm];

  \fill[white] (0,0) circle[radius=1.220cm];
  \fill[black] (0,0) circle[radius=1.180cm];

  \fill[white] (0,0) circle[radius=.990cm];
  \fill[black] (0,0) circle[radius=.950cm];

  \fill[white] (0,0) circle[radius=.760cm];
  \fill[black] (0,0) circle[radius=.720cm];

  \coordinate (rowone)   at (140:1.9436cm);
  \coordinate (rowtwo)   at (162:1.8356cm);
  \coordinate (colthree) at (195:1.200cm);
  \coordinate (coltwo)   at (225:.970cm);
  \coordinate (colone)   at (255:.740cm);
\end{scope}

\draw[mapping]
  (3.68,-.115) to[out=22,in=140] (rowone);
\draw[mapping]
  (2.53,-.345) to[out=-6,in=162] (rowtwo);
\draw[mapping]
  (.575,-1.38) to[out=0,in=195] (colthree);
\draw[mapping]
  (.345,-2.30) to[out=-5,in=225] (coltwo);
\draw[mapping]
  (.115,-3.22) to[out=-10,in=255] (colone);

\end{tikzpicture}
\caption{The schematic dictionary between a Young diagram with distant corners and a configuration of sphere and AdS giant gravitons. White rings are associated to fixed-charge configurations of sphere giant gravitons, and black rings with  to fixed-charge AdS giants. }
\label{fig:YD-vs-rings}
\end{figure}
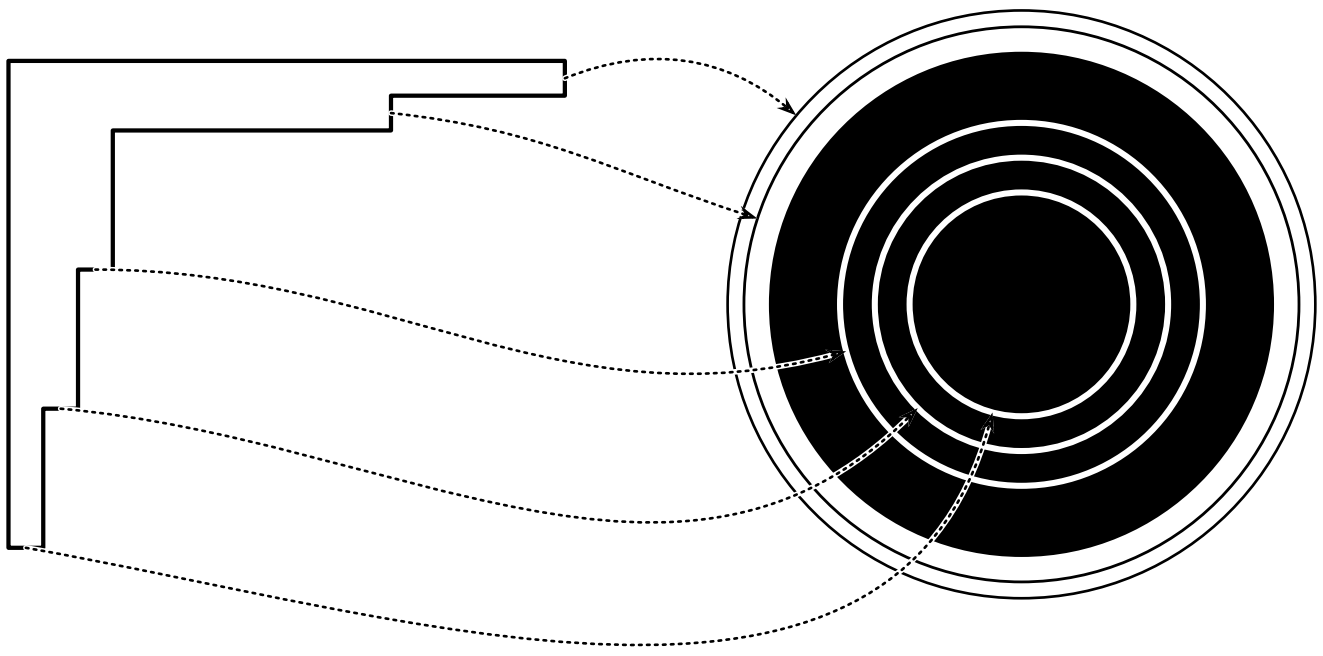


An alternative parametrization of the half-BPS Hilbert space is in terms of a distribution of $N$ fermions in a two-dimensional plane \cite{Berenstein:2004kk}.
This distribution can be straightforwardly translated into the geometric positions of the branes in AdS$_5\times S^5$ in the so-called Lin--Lunin--Maldacena (LLM) coordinates \cite{Lin:2004nb}. 
The Schur operators correspond to rotationally symmetric distributions on the plane, with the vacuum given by a circular droplet. 
The isolated giants relevant to our discussion introduce rings inside (sphere giants) and outside (AdS giants) of the fermion droplet (\autoref{fig:YD-vs-rings}). 
The ring radius is proportional to $\sqrt{N-L}$ for a sphere giant and to $\sqrt{N+L}$ for an AdS giant, where $L$ is the length of the corresponding column or row of the YD.
More complicated distributions correspond to coherent-state operators \cite{Berenstein:2022srd, Lin:2022wdr, Anempodistov:2025maj}. 
For instance an operator dual to multiple configurations of semi-classical sphere giants can be described by an operator of the form:
\begin{equation}\label{eq:det-coherent}
    O_{\{\xi_i\}}= \prod_{i=1}^k\; \det\left(X - \xi_i \mathbb{I}\right), 
\end{equation}
which creates $k$ holes within the fermion droplet at positions $\xi_i$. 
This operator can also be interpreted as a generating function of Schur polynomial operators with at most $k$ columns. The configurations of AdS giant gravitons and bound states of different kinds of giants are described by the coherent state operators introduced in \cite{Berenstein:2022srd, Lin:2022wdr, Holguin:2022zii}.

\subsection{Supersymmetric localisation and matrix model}
Supersymmetric localisation of $\mathcal N = 4$ SYM on $S^4$ reduces the partition function to a matrix integral over the Coulomb branch parameterized by the value of a scalar field~\cite{Pestun:2007rz}. 
Here, we consider its mass-deformed theory (i.e., $\mathcal N = 2^*$ SYM) and also turn on couplings with chiral operators with larger dimensions: 
\begin{equation}
    \begin{aligned}
        \mathcal Z(\tau, \tau_p; m)
    &= 
    \int_{\mathbb{R}^N} d \mu(a_i) \left|\exp(i\pi \tau \sum_i a_i^2 + i \sum_{p \geq 3} \pi^{\frac{p}{2}} \tau_p \sum_i a_i^p)\right|^2 \\ 
    & \hspace{2cm} \times \mathcal Z_{\text{1-loop}}(a_i; m)\, |\mathcal Z_{\text{inst}}(\tau,\tau_p, a; m)|^2
    \end{aligned}
\end{equation}
where $\tau = \frac{\theta}{2\pi} + i\frac{4\pi}{g_{\text{YM}}^2}$ is the complex Yang-Mills coupling and $\tau_p$ are the couplings with larger-dimensional operators. 
The one-loop determinant is given by
\begin{align}\label{eq:one-loop-det}
    \mathcal Z_{\text{1-loop}}(a_i; m)
    &= H(m)^{-N}\prod_{i\neq j}\frac{H(a_{ij})}{H(a_{ij} + m)}, 
\end{align}
where $a_{ij} = a_i - a_j$ and the function $H(z)$ is constructed from the Barnes G-function as $H(z) = e^{-(1 + \gamma)z^2} G(1 + iz) G(1 - iz)$ with the Euler constant $\gamma$.
The product of the Nekrasov partition function $\mathcal Z^{\text{inst}}(\tau,\{\tau_p\}, a; m)$~\cite{Nekrasov:2002qd} with its conjugate accounts for the contributions from the instantons and anti-instantons, and
$d\mu(a_i)$ is the integration measure
\begin{align}
    d\mu(a_i) =\prod_{i=1}^N da_i \,\prod_{i < j}a_{ij}^2
\end{align}
when $U(N)$ is the gauge group.%
\footnote{For $SU(N)$, the measure additionally contains the tracelessness constraint $\delta\left(\sum_i a_i\right)$.} 

To recover the $S^4$ partition function of $\mathcal N = 4$ SYM one sets the couplings $m$, $\tau_p = 0$ which simply gives a Gaussian Hermitian matrix model. 
The expectation value of a general function $f(a)$ in the Hermitian matrix model will be denoted as
\begin{align}\label{eq:Gaussian-MM}
    \expval*{f(a)}_{\text{MM}}
    &= 
    \frac{1}{\mathcal{Z}_a}\int d\mu(a_i) e^{-\frac{1}{2}\sum_i a_i^2} f(a_i)
\end{align}
with a rescaling of the Coulomb branch parameter  
\begin{align}\label{eq:Coulomb-branch-rescaling}
    a \rightarrow \frac{a}{\sqrt{4\pi \tau_2}}. 
\end{align}
Notice that our conventions differ from those in \cite{Brown:2024tru} by a factor of $1/2$ in the Gaussian term.

\subsection{Operators on $S^4$ vs. $\mathbb R^4$}
Since the localisation is performed on $S^4$ the integrated correlators obtained from the matrix integral correspond to the insertions of operators whose forms are in general distinct from those in $\mathbb R^4$. 
In particular, the dimensionful parameter $R$, the radius of $S^4$ (which we take to be one here), allows mixing of a general multi-trace chiral operator $ O_{\Vec p} $ with operators with lower dimensions~\cite{Gerchkovitz:2016gxx, Billo:2017glv}. 
Chiral primaries for the theory on $\mathbb R^4$ have no self-contractions, so the $\mathbb R^4$ correlators can be calculated using the operators obtained by normal ordering $S^4$ operators. 
This may be done using the Gram-Schmidt orthogonalization procedure. 
Namely, denoting the form of the multi-trace operators as $O_{\Vec p}$  and the normal-ordered operators by $\mathcal{O}_{\Vec p}$, an normal-ordered operator can be rewritten in terms of multi-trace expressions with Gram-Schmidt coefficients $u_{\Vec p, \Vec q}$ as 
\begin{align} 
    \mathcal O_{\Vec p}
    = \,\; \normord{ O_{\Vec p}}\,\; 
    = O_{\Vec p} + \sum_{\Vec q \, \, \vdash \, q < p} u_{\Vec p, \Vec q} \,\, O_{\Vec q}, 
\end{align} 
where $p \equiv \sum_i p_i$ and $\Vec q \vdash q$ denotes an integer partition of $q$. 
The decomposition coefficients are chosen so that $\mathcal O_{\Vec p}$ is orthogonal to all multi-trace expressions of lower dimension 
\begin{align}
    \expval*{\mathcal O_{\Vec p}\,  O_{\Vec r}}_{\text{MM}} = 0, \quad \forall \, \Vec r \, \vdash r \in \{0, 1, ..., p-1\}.
\end{align}
However, we will circumvent this explicit decomposition procedure by using the complex matrix integral method explained in \autoref{sec:complex-MM}. 

For later use, it is convenient to also write down the inverse Gram-Schmidt decomposition 
\begin{align}\label{eq:inverse-GS}
    O_{\Vec p}
    = \mathcal O_{\Vec p} + \sum_{\Vec q \,\, \vdash \, q < p} v_{\Vec p, \Vec q} \, \mathcal O_{\Vec q}. 
\end{align}
One can find a list of coefficients for some operators of low dimension at leading-order of the $1/N$ expansion in Appendix~B of~\cite{Brown:2024tru}\footnote{Note that the difference in normalization of the matrix integral \autoref{eq:Gaussian-MM} from  \cite{Brown:2024tru} and \cite{Brown:2025huy} results in our Gram-Schmidt coefficients having an extra $2^\ell$ factor. }.

\subsection{Integrated HHLL correlators}
Let us consider four-point functions involving the dimension-two chiral primary operator $\mathcal O_2$, which is the lowest component of the stress-energy tensor multiplet, and another local operator in $\mathcal N = 4$ SYM. 
The superconformal symmetry constrains the four-point functions of half-BPS operators to be of the form~\cite{Nirschl:2004pa} 
\begin{equation}\label{eq:4pt-decomp}
\begin{aligned}
    &\expval*{\mathcal  O_2(x_1, \Vec y_1)\mathcal  O_2(x_2, \Vec y_2) \mathcal  O_\Delta(x_3, \Vec y_3)  \mathcal O_\Delta(x_4, \Vec y_4)}\\
    &= 
    \frac{y_{12}^4 y_{34}^{2\Delta}}{x_{12}^4 x_{34}^{2\Delta}}\, 
    \left(\mathcal G_{\Delta, \text{free}}(U, V; \sigma, \mu) + \mathcal R(U, V; \sigma, \mu)\,
    \mathcal G_{\Delta}(U, V; \tau)\right). 
\end{aligned}
\end{equation}
where $U, V, \sigma, \mu$ are conformal and R-symmetry cross-ratios
\begin{align}
    U = \frac{x_{12}^2 x_{34}^2}{x_{13}^2 x_{24}^2}, \quad 
    V = \frac{x_{14}^2 x_{23}^2}{x_{13}^2 x_{24}^2}, \quad \sigma = \frac{y_{12}^2 y_{34}^2}{y_{13}^2 y_{24}^2}, \quad \mu = \frac{y_{14}^2 y_{23}^2}{y_{13}^2 y_{24}^2},
\end{align}
and $x_{ij} \equiv x_i - x_j$, $y_{ij} \equiv \Vec y_i \cdot \Vec y_j$. 
The function $\mathcal G_{\Delta, \text{free}}$ is coupling-independent so can be determined exactly in the free theory limit, and $\mathcal R$ is a universal factor determined by superconformal Ward identities.
In \cite{Binder:2019jwn} it was shown that when $\mathcal  O_\Delta$ is a dimension $\Delta$ single-trace chiral primary, the integral of $\mathcal G_{\Delta}$ over cross-ratios can be computed exactly by taking derivatives of the localised partition function with respect to the couplings.

We are focusing mainly on insertions of the half-BPS heavy operators $\mathcal O_{\Delta} =\mathcal O_{\mathcal H}$ with $\Delta \sim N$. 
A decomposition of the form \autoref{eq:4pt-decomp} still holds, and the integrated correlator constrains the nontrivial dynamical part $\mathcal{G}_{\mathcal H}(U, V; \tau, \{\tau_p\})$ as
\begin{align}
    \mathcal I_{\mathcal H}(\tau)
    = -\frac{2}{\pi}\int_0^\infty dr \, \int_0^\pi d\theta \, 
    \frac{r^3 \sin^2\theta}{U^2} \mathcal G_{\mathcal H}(U, V; \tau), 
\end{align}
where $U = 1- 2\,r\,\cos\theta + r^2$ and $V = r^2$. This integration measure preserves supersymmetry~\cite{Binder:2019jwn, Chester_2021b}. 
The integrated correlator $\mathcal I_{\mathcal H}(\tau)$ can be computed from the localized free energy as \cite{Binder:2019jwn}
\begin{align}
    \mathcal I_{\mathcal H}(\tau)
    = \frac{\del_m^2 \del_{\mathcal H} \del_{\mathcal H} \log \mathcal Z|_{m, \tau_p = 0}}{\del_{\mathcal H}\del_{\mathcal H} \log \mathcal Z|_{m, \tau_p = 0}}. 
\end{align}
The operation $\del_{\mathcal H}$ denotes the insertion of the heavy operator. 
As a derivative operator, in general it is quite complicated involving the linear combination of multiple derivatives by the higher-order couplings $\tau_p$. 
The linear combination has to be determined from the decomposition of $\mathcal H$ in terms of the multi-trace operators, which have to be further expanded with the Gram-Schmidt procedure in terms of the normal-ordered operators. 

Here, we briefly review the procedure introduced in \cite{Brown:2024tru} to bypass this complication, even though it is more limited than our complex matrix model approach (\autoref{sec:complex-MM}) since it relies on the OPE data of the heavy operators of interest. 
Instead of explicitly considering the heavy operator insertions to compute their contributions, one can regard them as a background for the expectation values of the normal-ordered operators. 
This allows us to use the results of the heavy-heavy-light three-point functions in $\mathbb R^4$ computed in~\cite{Jiang:2019xdz, Jiang:2019zig} as input data.

The detailed procedure is as follows. 
Focusing on the zero instanton sector and turning off the higher-order couplings $\tau_p$, the partition function after the rescaling~\autoref{eq:Coulomb-branch-rescaling} is 
\begin{equation}
    \mathcal Z(\gym; m)
    = 
    \int d a_i \,\mu(a_i) \,e^{-\frac{1}{2}\sum_i a_i^2}  \,\mathcal Z^{\text{1-loop}}(a_i; \gym, m) .
\end{equation}
Taking the second derivative with respect to the mass parameter therefore corresponds to an operator insertion
\begin{align}\label{eq:mass-sq-insertion}
    \del_m^2 \log \mathcal Z(\gym; m)|_{m = 0}
    = \expval*{\mathbf{M}_2(a, \gym)}_{\text{MM}}, 
\end{align}
where the operator $\mathbf{M}_2$ is ans infinite sum of $S^4$ double-trace operators $O_{[2\ell - j, j]} = \tr a^{2\ell - j} \tr a^j$, whose expansion coefficients can be computed from the $m^2$ term of $\log \mathcal Z^{\text{1-loop}}$ expanded around $m = 0$ at weak $\gym$. 
$\mathbf{M}_2$ can be further decomposed into $\mathbb R^4$ operators with the inverse Gram-Schmidt decomposition \autoref{eq:inverse-GS} as
\begin{align}
    \mathbf{M}_2(a, \gym) 
    &= 
    -2
    \sum_{\ell = 1}^\infty \sum_{j = 0}^{2\ell}
    (-1)^{\ell + j}\left(\frac{\gym^2}{16\pi^2}\right)^\ell \binom{2\ell}{j}
    (2\ell+ 1)\zeta(2\ell + 1)\nn 
    &\hspace{40mm}\times 
    \left(\mathcal O_{[2\ell - j, j]} + \sum_{\Vec p \,\, \vdash \, p \,<\, 2\ell}\!\! v_{[2\ell - j, j], \Vec p} \, \mathcal O_{\Vec p}\right). \label{eq:M2-normal-ordered} 
\end{align}


Now, inserting the normal-ordered heavy operators, the integrated correlator can be regarded as the connected part of the three-point function involving the mass deformation operator and the heavy operators  
\begin{align}
    \mathcal I_{\mathcal H}(\tau)
    = 
    \frac{\expval*{\mathcal H(a) \mathcal H(a) \mathbf{M}_2(a, \gym)}_{\text{MM}}}{\expval*{\mathcal H(a) \mathcal H(a)}_{\text{MM}}}
    - \expval*{\mathbf{M}_2(a, \gym)}_{\text{MM}}
    \equiv 
    \dexpval{\mathbf{M}_2(a, \gym)}_{\mathcal H}. 
\end{align}
We define $\dexpval[]{\mathcal O}_{\mathcal H}$ as the connected part of the matrix model expectation value of the normal-ordered operator $\mathcal O$ in the presence of the normal-ordered heavy operator $\mathcal H$. 
Substituting in the explicit expression of $\mathbf{M}_2$ in terms of the normal-ordered operators the HHLL integrated correlator can be expressed as an infinite sum of the three-point functions of the $\mathbb R^4$ chiral primaries with heavy operators:  
\begin{align}
    \mathcal I_{\mathcal H}(\tau)
    &= 
    -2
    \sum_{\ell = 1}^\infty \sum_{j = 0}^{2\ell}
    (-1)^{\ell + j}\left(\frac{\gym^2}{16\pi^2}\right)^\ell \binom{2\ell}{j}
    (2\ell+ 1)\zeta(2\ell + 1)\nn 
    &\hspace{40mm}\times 
    \left(\dexpval{\mathcal O_{[2\ell - j, j]}}_{\mathcal H} + \sum_{\Vec p \vdash p < 2\ell} v_{[2\ell - j, j], \Vec p} \dexpval{\mathcal O_{\Vec p}}_{\mathcal H}\right) \label{eq:weak-coupling-normal-ordered}. 
\end{align}

Since all of the three-point functions appearing in the infinite sum consist only of normal-ordered operators, the OPE data~\cite{Jiang:2019xdz, Jiang:2019zig, Yang:2021kot, Holguin:2022zii} from the calculations in $\mathbb R^4$ can directly be used. 

Although the procedure outlined above is algorithmic, implementing it to subleading orders in the $1/N$ expansion is rather cumbersome due to the explicit $N$ dependence of the basis change coefficients and the combinatorial difficulty of computing the protected OPE coefficients beyond the planar level.  
In the present paper, we will take an alternative approach to evaluate this function bypassing the Gram-Schmidt decomposition in the last line.

\subsection{Planar correlators involving general sphere and AdS giants} 
Here, we briefly review the planar limit results of~\cite{Brown:2025huy} for the integrated correlators involving sphere and AdS giant gravitons. 
Rewriting the weak-coupling expansion \autoref{eq:weak-coupling-normal-ordered} at the fixed 't Hooft coupling $\lambda = \gym^2 N$ and expanding the three-point functions, the integrated correlator admits the genus expansion 
\begin{align}\label{eq:HHLL-planar}
    \mathcal I_{\mathcal H}(\lambda; N) = 
    \sum_{g = 0}^\infty N^{1-g} \mathcal I^{(g)}_{\mathcal H}(\lambda), 
\end{align}
The leading planar part has contributions only from single-trace operators
\begin{align}
    \mathcal I^{(0)}_{\mathcal H} (\lambda)
    = -4 \sum_{\ell = 1}^\infty (-1)^\ell \zeta(2\ell + 1)\left(\frac{\lambda}{16\pi^2}\right)^\ell \sum_{p = 1}^\ell 2^p \binom{2\ell+1}{\ell+p+1}\binom {2\ell + 1}{\ell + p} \dexpval{\mathcal O_{[2p]}}^{(0)}_{\mathcal H}. 
\end{align}
The correlator $\dexpval{\mathcal O_{[2p]}}^{(0)}_{\mathcal H}$ involves only the normal-ordered operators and is therefore equal to the HHL three-point function in $\mathbb R^4$. 
It is calculated in~\cite{Yang:2021kot} for sphere giants with dimension $\Delta = \alpha N$ ($0< \alpha \leq 1$), 
\begin{align}
\dexpval{\mathcal O_{[2p]}}^{(0)}_{S}
   &= (-2)^{-p+1} \,_2F_1(-p, p, 1, 1-\alpha), 
\end{align}
and those for AdS giants with dimension $\Delta = \beta N$ ($\beta > 0$) are~\cite{Holguin:2022zii}
\begin{align}
    \dexpval{\mathcal O_{[2p]}}^{(0)}_{{\rm AdS}}
   &= -(-2)^{-p+1} \,_2F_1(-p, p, 1, 1+\beta). 
\end{align}
Notice the symmetry under $\alpha\leftrightarrow -\beta$ up to the overall minus sign. 
As was discussed in the previous section, the insertion of a sphere giant corresponds to the insertion of an empty ring inside of the vacuum disk while an AdS giant corresponds to a filled ring outside of the disk (see also \autoref{fig:gg-distribution}). 
This picture naively explains the symmetry as one case can be obtained from the analytic continuation of the other by moving the ring inside or outside across the vacuum edge and flipping the sign.

At least for the weak-coupling expansion, we can discuss them collectively using the parameter $\alpha \leq 1$ with $\alpha = -\beta < 0$ corresponding to AdS giants. 
The planar part \autoref{eq:HHLL-planar} can be split into the $\alpha$ dependent and independent parts as 
\begin{align}
    \mathcal I^{(0)}_{\mathcal H} (\lambda; \alpha) 
    &=
    \mathcal I^{(0)}_{\mathcal H; 0} (\lambda) 
    + 
    \mathcal I^{(0)}_{\mathcal H; 1} (\lambda; \alpha), 
    \\
    \mathcal I^{(0)}_{\mathcal H; 0} (\lambda)
    &\equiv  
    4\, \mathrm{sign}(\alpha)\sum_{\ell = 1}^\infty (-1)^{\ell + 1} \zeta(2\ell + 1)\left(\frac{\lambda}{16\pi^2}\right)^\ell 
    \binom{2\ell + 1}{\ell}^2 \label{eq:weak-coupling-0th}, 
    \\
    \mathcal I^{(0)}_{\mathcal H; 1} (\lambda; \alpha)
    &\equiv 
    4\, \mathrm{sign}(\alpha)\sum_{\ell = 1}^\infty (-1)^{\ell} \zeta(2\ell + 1)\left(\frac{\lambda}{16\pi^2}\right)^\ell \alpha^{2(\ell+1)}
    \binom{2\ell + 1}{\ell} \,_2F_1(\ell+1, \ell+2; 1;1-\alpha) \label{eq:weak-coupling-1st}. 
\end{align}
The radius of convergence of the expansion is 
\begin{align}
    |\lambda| = \min\left(\pi^2, \pi^2 \frac{4}{(1 + \sqrt{1-\alpha})^2}\right).
\end{align}
This finite as long as $\alpha$ is a finite value in $\mathcal O(1)$, and it allows us to analytically continue $\mathcal I^{(0)}_{\mathcal H} (\lambda) $ to the region outside of the radius of convergence. 
To do this, we represent $\mathcal I^{(0)}_{\mathcal H; 0} (\lambda)$ and $\mathcal I^{(0)}_{\mathcal H; 1} (\lambda; \alpha)$ using Mellin integrals. 
For sphere giants, 
\begin{align}
    \mathcal I^{(0)}_{S;0} (\lambda) 
    &= 
    \int_{\frac{1}{2}-i\infty}^{\frac{1}{2}+i\infty} \frac{ds}{2\pi i}
    \frac{4\pi \zeta(2s+1)}{\sin(\pi s)} \binom{2s+1}{s}^2 \left(\frac{\lambda}{16\pi^2}\right)^s\label{eq:sphere-giants-mellin-0}, \\
    \mathcal I^{(0)}_{S;1} (\lambda; \alpha) 
    &= 
    -\int_{\frac{1}{2}-i\infty}^{\frac{1}{2}+i\infty} \frac{ds}{2\pi i}
    \frac{4\pi \zeta(2s+1)}{\sin(\pi s)}\alpha^{2(s+1)}\binom{2s+1}{s}\,_2F_1(s+1,s+2;1;1-\alpha)\left(\frac{\lambda}{16\pi^2}\right)^s \label{eq:sphere-giants-mellin-1}. 
\end{align}
Here, the binomials are understood as their analytic continuation to the whole $s \in \mathbb C$ space via gamma functions. 
As long as $\lambda$ is within the radius of convergence, these integrals are equivalent to those on a closed contour in the right half-plane $\Re(s)>1/2$ that surrounds the poles $s \in \mathbb N$ of $1/\sin(\pi s)$. 
They reproduce the infinite sums \autoref{eq:weak-coupling-0th} and \autoref{eq:weak-coupling-1st}. 
Despite the symmetry of the weak-coupling expansions of $\mathcal I^{(0)}_{\mathcal H} (\lambda)$ for sphere and AdS giants, $\mathcal I^{(0)}_{\mathcal H_\text{AdS};1} (\lambda; \beta)$ cannot be expressed in the integral form as \autoref{eq:sphere-giants-mellin-1} with $\alpha < 0$ since the integration contour would hit
a branch cut of $\,_2F_1(s+1,s+2;1;1-\alpha)$. 
One should go back to the weak-coupling expansion and use the identity for the hypergeometric function
\begin{align}
\beta^{2(\ell+1)}\,_2F_1(\ell+1, \ell+2;1;1+\beta) = 
     (\ell + 1)(1 + \beta)^\ell\,_2F_1\left(-\ell, -\ell, 2; \frac{1}{1+\beta}\right)
\end{align}
for a positive integer $\ell$. 
The well-defined Mellin integral expressions of $\mathcal I^{(0)}_{\mathcal H; 0} (\lambda)$ and $\mathcal I^{(0)}_{\mathcal H; 1} (\lambda; \alpha)$ for the AdS giants are therefore
\begin{align}
    \mathcal I^{(0)}_{\text{AdS}; 0} (\lambda)
    &= -\mathcal I^{(0)}_{S; 0} (\lambda), \label{eq:AdS-giants-mellin-0th}\\
    \mathcal I^{(0)}_{\text{AdS}; 1} (\lambda, \beta)
    &= 
    \int_{\frac{1}{2}-i\infty}^{\frac{1}{2}+i\infty} \frac{ds}{2\pi i}
    \frac{4\pi \zeta(2s+1)}{\sin(\pi s)}
    \binom{2s+1}{s} (s+1)\nn 
    &\hspace{2cm} \times (1+\beta)^s\,_2F_1\left(-s,-s;2;\frac{1}{1+\beta}\right)\left(\frac{\lambda}{16\pi^2}\right)^s.
    \label{eq:AdS-giants-mellin-1st}
\end{align}
In contrast to \autoref{eq:sphere-giants-mellin-1}, the integral \autoref{eq:AdS-giants-mellin-1st} is ill-defined for sphere giants with $\beta < 0$. 

The analytic continuation to the strong-coupling regime $\lambda \gg 1$ is achieved by closing the contour to the left instead. 
This is equivalent to replacing the Mellin space variable with $s\rightarrow 1-s$ but keeping the integration contour on the right. 
The Mellin integrals for sphere giants can be rewritten with this change of variable as
\begin{align}
    \mathcal I^{(0)}_{S;0} (\lambda) 
    &= 
    -\int_{\frac{1}{2}-i\infty}^{\frac{1}{2}+i\infty} \frac{ds}{2\pi i}
    \frac{8\pi^{s - \frac{3}{2}}(2s-3)\xi(2s-2)\tan(\pi s) \Gamma(s-2)^2}{\Gamma(s - \frac{3}{2})}\lambda^{1-s},\\
    \mathcal I^{(0)}_{S;1} (\lambda; \alpha) 
    &= 
    \int_{\frac{1}{2}-i\infty}^{\frac{1}{2}+i\infty} \frac{ds}{2\pi i} 4^s \pi^{s-1}(2s-3)\xi(2s-2)\Gamma(s-2)\,_2F_1(s-2, s-1; 1;1-\alpha)\lambda^{1-s}, 
\end{align}
where $\xi(s) \equiv \pi^{-s/2}\Gamma(s/2)\zeta(s)$. 
For AdS giants, 
\begin{align}
    \mathcal I^{(0)}_{\text{AdS};0} (\lambda) 
    &= 
    -\mathcal I^{(0)}_{S;0} (\lambda) , \\
    \mathcal I^{(0)}_{\text{AdS};1} (\lambda; \beta)
    &= 
    -\int_{\frac{1}{2}-i\infty}^{\frac{1}{2}+i\infty} \frac{ds}{2\pi i} 4^s \pi^{s-1}(2s-3)\xi(2s-2)\Gamma(s-1)(1+\beta)^{1-s} \nn 
    &\hspace{2cm}\times \,_2F_1\left(s-1, s-1; 2; \frac{1}{1+\beta}\right) \lambda^{1-s}. 
\end{align}
Closing the contours to the right, the $\alpha$ or $\beta$ independent part $\mathcal I^{(0)}_{S/\text{AdS};0} (\lambda)$ has contributions from infinitely many poles at $s = m + 1/2, \, m = 2, 3, ...$ due to $\tan(\pi s)$ besides the poles at $s = 1,2$ due to the gamma function. 
On the other hand, the $\alpha$ or $\beta$ dependent part has a finite number of poles at $s = 1,2$ for the sphere giant and at $s = 1$ for the AdS giant. 
Evaluating the contour integrals, the strong-coupling expansions of the HHLL integrated correlators involving giant gravitons are 
\begin{align}
    \mathcal I^{(0)}_{S} (\lambda; \alpha) 
    &= 2\alpha - \frac{4\pi^2}{3\lambda} - \mathcal I^{(0)}_{\text{univ}}(\lambda), 
    \\
    \mathcal I^{(0)}_{\text{AdS}} (\lambda; \beta) 
    &= 2\log(1+\beta) - \frac{4\pi^2}{3\lambda} + \mathcal I^{(0)}_{\text{univ}}(\lambda), 
\end{align}
where 
\begin{align}
    \mathcal I^{(0)}_{\text{univ}}(\lambda)
    &= 
    \sum_{n = 1}^\infty
    \frac{16 n \zeta(2n+1)\Gamma(n - \frac{1}{2})^2\Gamma(n + \frac{1}{2})}{\pi^{3/2}\Gamma(n)\lambda^{\frac{1}{2}+n}}
\end{align}
is an infinite sum due to the poles at $s = m + 1/2$ which, as we mentioned earlier, is independent of the data of the heavy operator $\alpha$ or $\beta$ and universal (up to the overall sign) for sphere and AdS giants. 
The leading-order terms $\sim \lambda^0$ can be understood the supergravity contribution to the scattering of gravitons off the giant, whereas the higher-order terms can be interpreted as $\alpha'$ corrections.

It is an interesting observation that the subleading corrections $-\frac{4\pi^2}{3\lambda}$ have the same sign for both sphere and AdS giants, whereas the higher-order corrections have opposite signs which suggests that these terms have separate origins. Indeed we will see that this is the case and that the half-integer tower can be naturally separated for all giant integrated correlators.

\section{Complex matrix models for integrated correlators\label{sec:complex-MM}}
\label{sec:CMM}
\subsection{Basics of complex matrix models}
Before discussing the computations relevant for integrated correlators we recall some basic facts about complex matrix models and Ginibre ensembles. We refer the reader to \cite{Byun2023} for an introduction to the subject. The example relevant to us will be the Gaussian unitary ensemble and related determinantal ensembles. The partition function for the Gaussian model is:
\begin{equation}
    \mathcal{Z}_{Z,\bar{Z}}= \int \prod_{i,j }dZ_{ij} d\bar{Z}_{ji}\, e^{-\tr [Z\bar{Z}]}.
\end{equation}
Unlike Hermitian matrices, complex matrices are not diagonalizable by unitary transformations. Instead it will be useful to perform the Schur decomposition:
\begin{equation}
    Z= U(z+ T)U^\dagger,
\end{equation}
where $z$ is a diagonal matrix, $T$ is strictly upper triangular, and $U$ is unitary. Under this change of variables the integration measure becomes
\begin{equation}\label{eq:complex-MM-measure}
    dZd\bar{Z}\propto dU\, \prod_{i<j} dT_{ij}d\bar{T}_{ji}\, \prod_{i=1}^N dz_i d\bar{z}_i \, |\Delta(z)|^2.
\end{equation}
Upper triangularity of $T$ guarantees that expectation values of products of holomorphic and anti-holomorphic traces reduce to integrals over the eigenvalues $z_i$. For our purposes we will also need to consider traces of non-holomorphic expressions for which the integrals over $T$ and $\bar{T}$ are non-trivial, but after this integration step the resulting integrals are also integrals over eigenvalues. 

Once the expressions are reduced to integrals over the eigenvalues $z_i$, a useful function that will be used throughout is the vacuum kernel
\begin{equation}
    K_N(z,w) =\frac{1}{\pi} e^{-\frac{1}{2}(|z|^2+|w|^2)} \sum_{j=0}^{N-1} \frac{(z\bar{w})^{j}}{j!}= \sum_{n=0}^{N-1} \phi_n(z)\overline{\phi_n(w)},
\end{equation}
which is a sum over orthonormal functions $\phi_n(z)$. Orthonormality of the functions $\phi_n$ also implies the sewing rules for the kernel:
\begin{equation}
    K_N(z,w)= \int dz' d\bar z' \; K_N(z,z') K_N(z',w).
\end{equation}
One of the fundamental results for the Ginibre ensemble is that the integration measure for the eigenvalues can be expressed as a determinant of kernels
\begin{equation}
    \frac{1}{\mathcal{Z}_{Z\bar{Z}}} \prod_{j=1}^N \, e^{-|z_j|^2}\times \big|\Delta(z)\big|^2\propto \det_{l,k} K_N(z_l, z_k).
\end{equation}
This is analogous to the solution of Hermitian one-matrix models in terms of orthogonal polynomials.  Ensembles for which the partition function can be reduced to a determinant of kernel functions are often called determinantal processes. The eigenvalue distribution function will also be useful for computations:
\begin{equation}
   \rho_N(z,\bar{z})= K_N(z,z).
\end{equation}

Expectation values in the Gaussian (vacuum) ensemble are defined as follows:
\begin{equation}
\begin{aligned}
     \big\langle f(z_j)\big\rangle_{0}&=\frac{1}{\mathcal{Z}_{Z,\bar{Z}}}\int \prod_{k=1}^N dz_k d\bar{z}_k\,e^{-|z_k|^2} |\Delta(z)|^2\, f(z_j). 
\end{aligned}
\end{equation}
We will also need expectation values in the presence of heavy operator insertions: 
\begin{align}
     \big\langle f(z_j)\big\rangle_{\mathcal{H}}&=\frac{1}{\mathsf{N}_\mathcal{H}}\int \prod_{k=1}^N dz_k d\bar{z}_k\,e^{-|z_k|^2} |\Delta(z)|^2\,\times |O_{\mathcal H}(z)|^2 \, f(z_j) \\
     \mathsf{N}_\mathcal{H}&=\int \prod_{k=1}^N dz_k d\bar{z}_k\, e^{-|z_k|^2}|\Delta(z)|^2\,\times |O_{\mathcal H}(z)|^2, \label{eq:heavy-insertion-normalization}
\end{align}
where $O_{\mathcal H}(z)$ is simply the Schur polynomial corresponding to the inserted heavy operator, e.g. $\mathcal O_{\mathcal D_N}(z) = \det(z) = \prod_k z_k$ for the maximal determinant, and their associated kernels and density functions which we will denote as $K^{\mathcal{H}}_N(z,w)$ and $\rho_N^{\mathcal{H}}(z)$. More details on the computation of these densities for some operators are presented in \autoref{app:ginibre}.

\subsection{Mapping to complex matrix models}
Now we will show how to map the calculation of the perturbative integrated HHLL correlator to a complex matrix model.
Following \cite{Kazakov:2024ald,Anempodistov:2025maj} the normal-ordered version of a general multi-trace operator on the plane is given by the following integral transform: 
\begin{equation}\label{eq:normal-ordered-multitrace}
    \mathcal{T}_{\vec{p}}\,(X) = \;\normord{T_{\vec{p}}(X)}\;=\frac{1}{\mathcal{Z}_M} \int dM e^{-\frac{1}{2}\tr[M^2]}\, \prod_{i=1}^m \tr\big[(X+iM)^{p_{i}}\big].
\end{equation}
As shown in \cite{Anempodistov:2025maj} the two-point function of two normal-ordered operators in the Gaussian Hermitian matrix model can be rewritten as a complex matrix model : 
\begin{equation}
    \big\langle \mathcal{O}_i \mathcal{O}_j\big\rangle_{\text{MM}}=\frac{1}{\mathcal{Z}_{Z,\Bar{Z}}}\int dZ d\Bar{Z}\, e^{-\tr[Z\Bar{Z}]}\, O_i(Z)\, O_{j}(\Bar{Z}).
\end{equation} 
In the equation above the LHS is a correlator in the Hermitian matrix model while the RHS is a complex matrix model correlator.
If $O_i$ and $O_j$ are orthogonal operators in the plane, then it follows that $\mathcal{O}_i$ and $ \mathcal{O}_j$ are orthogonal in the Gaussian matrix model. The correlators contributing to \autoref{eq:mass-sq-insertion} from the Gaussian matrix model are of the form 
\begin{equation}
\begin{aligned}
  \bigg\langle \mathcal{H} \mathcal{H}\, \tr[a^{2\ell-j}]\,\tr[a^j]\bigg\rangle_{\text{MM}}
  =\frac{1}{\mathcal{Z}_{Z,\bar{Z}}}
  \int dZ d\bar{Z}\,e^{-\tr [Z\bar{Z}]} |O_{\mathcal H}(Z)|^2 \, \mathcal{T}_{[2\ell-j, j]}(Z+\bar{Z}). 
\end{aligned}
\end{equation}
Here, $O_{\mathcal H}(Z)$ denotes the Schur polynomial of the matrix $Z$. 
It is worth emphasizing that the operator $\mathcal{T}_{[l,k]}(Z+\bar{Z})$ is the normal-ordered version (\autoref{eq:normal-ordered-multitrace}) of the double-trace operator $T_{[l,k]}(Z+\bar{Z})$ but at the wrong "radius", so its correlators
with the heavy operators are not proportional to the protected OPE coefficients unlike the approach taken in \cite{Brown:2024tru}.

So far this rewriting of the matrix model correlators is as complicated as the original Hermitian matrix model. 
 One remarkable property of these correlators is that the integration over upper- and lower-triangular matrices $T$, $T^\dagger$ in \autoref{eq:complex-MM-measure} exactly compensates for the integrations over the off-diagonal entries of $M$. For any multi-trace function $F$ we have: 
\begin{equation}
\begin{aligned}
 \bigg\langle \normord{F(Z+\bar{Z})}\bigg\rangle_{ T\,T^\dagger} &=\frac{1}{\mathcal Z_{TT^\dagger}\mathcal Z_M} \int dT^\dagger dT  \int dM \, e^{-\frac{1}{2}\tr [M^2]-  \tr [T^\dagger T]} \,F(z+\bar{z}+ T + T^\dagger+ i M)\\
  &=\frac{1}{\mathcal Z_m^N} \int \prod_{k=1}^N dm_k\, e^{-\frac{1}{2}m_k^2} \, F(z+\bar{z}+i m), 
\end{aligned}  
\end{equation}
where $\mathcal Z_m = \int dm \, e^{-\frac{1}{2}m^2} = \sqrt{2\pi}$. 
The remaining  integral is over a diagonal matrix $m = \text{diag}\left(m_1, m_2, \dots, m_N\right)$ with real entries.
In the case of double-trace operators these integrals can be written explicitly in terms of Hermite polynomials $H_n(x)$:
\begin{equation}
\begin{aligned}
\bigg\langle\mathcal{T}_{[2\ell-j,j]}(Z+\bar{Z})\bigg\rangle_{ T\,T^\dagger}&= \sum_{i=1}^N \psi_{2\ell}(z_i+\bar{z}_i)+ \sum_{i\neq i'} \psi_{2\ell-j}(z_i+\bar{z}_i)\psi_{j}(z_{i'}+\bar{z}_{i'})\\
 \psi_{\ell}(x)&= \frac{1}{\mathcal{Z}_m}\int dm\, e^{-\frac{1}{2}m^2} \, (x+i m)^\ell = 2^{-\frac{\ell}{2}}\,H_\ell( x/\sqrt{2}).
\end{aligned}
\end{equation}
So the matrix model correlators appearing in the perturbative series of the integrated correlator are expressible in terms of expectation values in terms of expectation values of eigenvalues for the complex matrix $Z$:
\begin{equation}
\begin{aligned}
& \dexpval{\tr[a^{2\ell-j}]\,\tr[a^j]}_{\mathcal{H}}= \sum_{k=1}^N\left[\big\langle \psi_{2\ell}(z_k+\bar{z}_k)\big\rangle_{\mathcal{H}}- \big\langle \psi_{2\ell}(z_k+\bar{z}_k)\big\rangle_{0}\right]\\
&+\sum_{k\neq k'}^N\left[\big\langle \psi_{2\ell-j} (z_k+\bar{z}_k)\psi_{j} (z_{k'}+\bar{z}_{k'})\big\rangle_{\mathcal{H}}- \big\langle \psi_{2\ell-j} (z_k+\bar{z}_k)\psi_{j} (z_{k'}+\bar{z}_{k'})\big\rangle_{0}\right].  \label{eq:conn_corr}
\end{aligned}
\end{equation}
  The advantage of this formulation is that connected correlator only depends on the difference of eigenvalue correlator in the two ensembles. It is convenient to introduce the following quantities: 
\begin{equation}
\begin{aligned}
 \mu_n &= \int dz d\bar z\, \rho_N(z) \,\psi_n(z+\bar{z}), \quad
      \Delta^{ \mathcal{H}}_{n}= \int dz d\bar z\, \bigg[\rho_{N}^{\mathcal{H}}(z)-\rho_{N}(z)\bigg]\, \psi_{n}(z+\bar{z})\\
      \delta \mathcal{K}_{n,m}^{ \mathcal{H}}&= \int dz_1 d\bar z_1 dz_2 d\bar z_2\, \bigg[|K^{\mathcal{H}}_{N}(z_1,z_2)|^2-|K_{N}(z_1,z_2)|^2\bigg]\, \psi_{n}(z_1+\bar{z}_1)\psi_{m}(z_2+\bar{z}_2). 
\end{aligned}
\end{equation}
Using these, we can define the following combination
\begin{equation}\label{eq:Corrnm}
\begin{aligned}
\begin{aligned}
  & \text{Corr}_{n,m}(\mathcal{H})= \Delta^{\mathcal{H}}_n\,\mu_m+ \Delta^{\mathcal{H}}_m \,\mu_n + \Delta^{\mathcal{H}}_n \,\Delta^{\mathcal{H}}_m +\Delta^{\mathcal{H}}_{n+m}- \delta \mathcal{K}^{\mathcal{H}}_{n,m},
\end{aligned}
\end{aligned}
\end{equation}
which can be shown to be equal to the relevant connected correlators \autoref{eq:conn_corr} for $n = 2\ell - j$, $m = j$. Then the integrated correlator in the zero instanton sector may be expressed as 
\begin{equation}\label{eq:pert-correlator}
     \mathcal I_{\mathcal H}(\tau)
    = 
    -2
    \sum_{\ell = 1}^\infty (-1)^\ell \left(\frac{\gym^2}{16\pi^2}\right)^\ell 
    (2\ell+ 1)\zeta(2\ell + 1)\sum_{j = 0}^{2\ell}
    (-1)^{j }\,\binom{2\ell}{j}
   \text{Corr}_{2\ell -j,j}(\mathcal{H}).
\end{equation}
Notice that the inner sum over $j$ has the structure of a binomial convolution if the dependence on $n,m$ in $\text{Corr}_{n,m}(\mathcal{H})$ factorizes. It turns out that we can always write $\delta \mathcal{K}_{n,m}$ as a sum of factorized pieces, so that the inner sums may be performed using generating functions. The details of this can be found in \autoref{app:Overlaps}. The infinite sum over $\ell$ can then be obtained from a particular integral transform of the generating functions for the sums over $j$. These generating functions will turn out to be closely related to the spectral densities of the integrated correlator. 

\subsection{Some comments on the large $N$ limit}
As a check of the formula \autoref{eq:pert-correlator} we will first consider its 't Hooft limit. We will be focusing on the case where the operator $\mathcal{H}$ describes a generic configuration of an finite ($\mathcal O(1)$) number of giant gravitons. By counting powers of $N$ in \autoref{eq:Corrnm} the first two terms, $\Delta^{\mathcal{H}}_n \mu_m, \Delta^{\mathcal{H}}_m \mu_n$ are dominant and scale as $N^{\frac{n+m}{2}+1}$, while the third term scales as $N^{\frac{n+m}{2}}$. This is because the leading term in $\psi_n(x)$ is $x^n$ and the eigenvalues scale as $\sqrt{N}$ in the large $N$ limit. The integration in $\mu_n$ gives an additional factor of $N$ due to the area of the vacuum disk (or at finite $N$ we have a sum of $N$ terms). 
On the other hand the integration in the difference of moments $\Delta^\mathcal{H}_n$ involves and an order-one number of terms, or in other words due to the area of the rings or holes (and particles) growing as $\mathcal O(1)$.   
For a similar reason the third term $ \Delta^{\mathcal{H}}_n \Delta^{\mathcal{H}}_m $ is subleading by a factor of $1/N$ relative to the first two terms. The fourth term will be irrelevant for the integrated correlator since it leads to coefficients that only depend on $\ell$ which cancel in the convolution sum above. By usual large $N$ factorization arguments the last term is suppressed by $1/N^2$ relative to the leading term since it is the connected contribution to the correlator. At leading order in $N$ the exact form of $\psi_n(x)$ is not important since the leading contribution comes from the highest power of $x$, so at large $N$
\begin{equation}
    \psi_n(z+\bar{z})= (z+\bar{z})^n + \dots\,,
\end{equation}
where the terms in ``$\dots$'' only contribute to subleading orders in the $1/N$ expansion since they have lower powers of $z$.

In the large $N$ limit the vacuum density $\rho_N(z)$ can be replaced by its continuum limit which is a uniform distribution of a disk of area $N$. 
\begin{equation}
    \rho_{\infty}(z, \bar{z}) = \frac{N}{\pi} \theta(1-|z|),
\end{equation}
here $\theta(x)$ is the Heaviside function. The terms involving differences of densities need to be treated with care since the deviation of $\rho^{\mathcal{H}}_{\infty}$ is of order $1/N$ relative to the vacuum density.

\subsection{Alternative splitting of perturbative coefficients}
\begin{figure}[tbp]
    \centering

    \begin{subfigure}{0.4\textwidth}
        \centering
        \includegraphics[width=\linewidth]{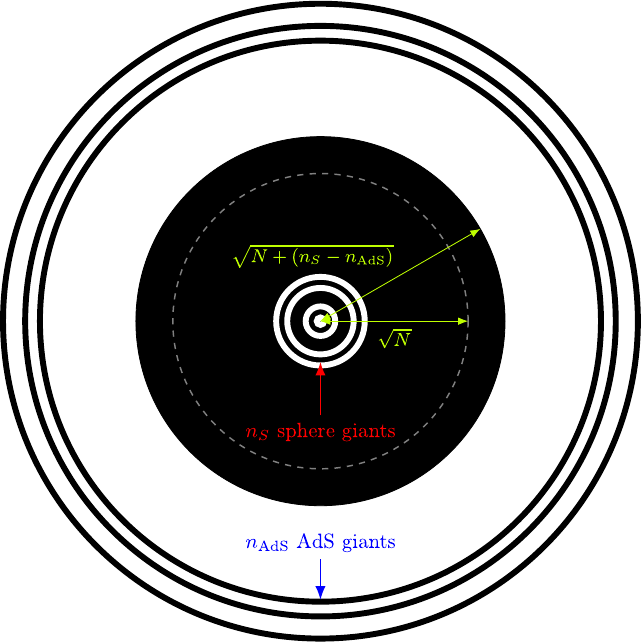}
       
        \caption{\label{fig:rings}}
    \end{subfigure}
    \hfill
    \begin{subfigure}{0.4\textwidth}
        \centering
        \includegraphics[width=\linewidth]{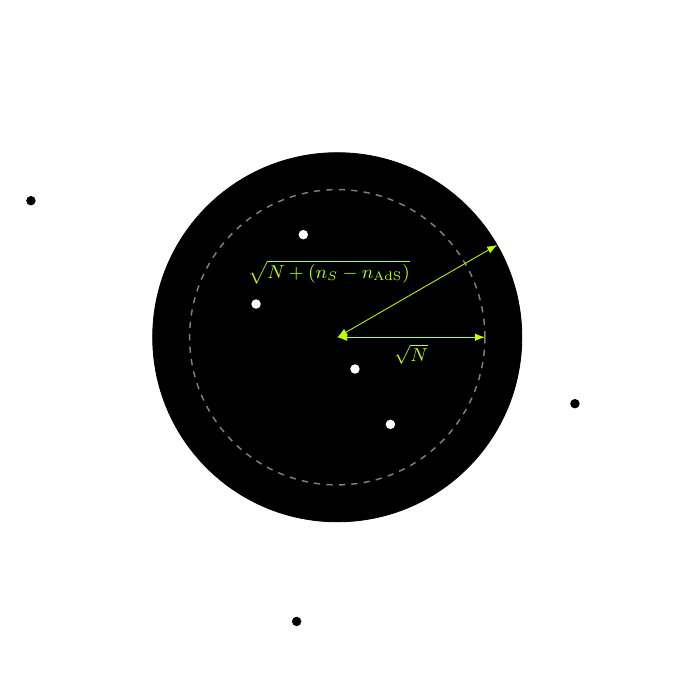}
        
        \caption{\label{fig:holes}}
    \end{subfigure}

    \caption{The eigenvalue distributions corresponding to two states with the $n_S$ sphere and $n_{\text{AdS}}$ AdS giants. The radially symmetric rings in (a) correspond to a single Schur polynomial, while the insertion of holes and particles corresponds to a coherent state of giants. In both cases the fermi surface is shifted by $\nu = n_S - n_{\text{AdS}}$ levels, while the Fermi surface of the original vacuum is shown as a dotted line. The contribution from such a shift corresponds to the edge term $\mathcal E^{\nu}_n$ in \autoref{eq:connected-corr-edge-bulk}, while the remaining contributions from the (a) rings or (b) holes enter into the bulk term $\mathcal B^{\mathcal H}_n$. }
    \label{fig:ring-hole-comparison}
\end{figure}

A more uniform decomposition of the perturbative coefficients in the large $N$ limit may be found as follows. For the operators we consider the large $N$ distribution of eigenvalues will generically correspond to a disk of some radius $\sqrt{\frac{\tilde{N}}{\pi}}$ with an area $n_S$ taken out of it and area $n_{AdS}$ added outside the disk. The numbers $n_S$ and $n_{AdS}$ should be of order one and they correspond to the number of sphere and AdS giants in the background. Then the area of the new disk is $\tilde{{N}}= N+ \nu$ with $\nu \equiv n_S - n_{\text{AdS}}$ (\autoref{fig:ring-hole-comparison}).  

An alternative decomposition of the connected correlator can then  be obtained by adding and subtracting the contribution from a vacuum distribution with a shifted value of the area, for example:
\begin{align}\label{eq:connected-corr-edge-bulk}
  \Delta^{ \mathcal{H}}_{n} &= \mathcal{E}_n^{(\nu)}+ \mathcal{B}_n^{\mathcal{H}}\\
  &\equiv  \int dz d\bar z\bigg[\rho_{N+\nu}(z)-\rho_{N}(z)\bigg]\, \psi_{n}(z+\bar{z})+\int dz d\bar z\, \bigg[\rho_{N}^{\mathcal{H}}(z)-\rho_{N+\nu}(z)\bigg]\psi_{n}(z+\bar{z}).
\end{align}
We can also obtain a similar decomposition for the connected complex matrix model correlators $\delta\mathcal{K}^{\mathcal{H}}_{n,m}$. Importantly the first term $\mathcal{E}_n^{(\nu)}$ only depends on the operator $\mathcal{H}$ through the integer $\nu$. More precisely the term $\mathcal{E}_n^{(\nu)}$ isolates the contribution of the edge of the eigenvalue distribution of $\rho^{\mathcal{H}}$, while the remaining term isolates the contributions from the branes.

\section{Some examples of heavy operators \label{sec:example-H}}
\subsection{Maximal sphere giant}
The first example of the heavy operator $\mathcal H$ we consider is the determinant operator, which corresponds to a Young diagram with a single column. 
The (sub)determiant operators are defined as 
\begin{align}
 \mathcal{D}_k \equiv \frac{1}{k!}\epsilon_{i_i...i_kl_1...l_{N-k}}\epsilon^{j_i...j_kl_1...l_{N-k}}X^{i_1}_{j_1}\cdots X^{i_k}_{j_k}
\end{align}
where $k = N$ case is the maximal determinant $\mathcal D_N = \det X$. 
The insertion of a pair of determinant operators $\mathcal D_N$ is the simplest case and both of the large $N$ (at the planar and subplanar levels)~\cite{Brown:2024tru} and finite $N$~\cite{Brown:2026dhy} correlators have been explored in the literature. 
It corresponds to inserting $|\!\det Z|^2$ in the complex matrix model, of which we demonstrate the match with the existing results. 

\subsubsection*{Large $N$}
Using large $N$ factorization of the eigenvalue ensembles the leading contributions can be expressed as
\begin{equation}
 \text{Corr}_{2\ell-j,j}(\mathcal D_N)=  \Delta^{\mathcal D_N}_{2\ell -j} \mu_j + \mu_{2\ell -j} \Delta^{\mathcal D_N}_j+ (\text{subleading in }1/N). 
\end{equation}
To compute $\Delta^{\mathcal D_N}_k$ we need to be very careful about the cases where $j=0$ or $j=2\ell$ for which the operator becomes single trace. 
The finite $N$ density corresponding to this insertion is given by 
\begin{equation}
    \rho_N^{\mathcal D_N}= \frac{1}{\pi}e^{-|z|^2}\sum_{k=1}^N \frac{|z|^{2k}}{k!}= \rho_{N+1}(z)- \frac{1}{\pi}e^{-|z|^2}.
\end{equation}
By rotational symmetry we must have that $j$ is even for the moments to be non-zero in this case. For $k\neq0$, the moment $\Delta^{\mathcal D_N}_k$ is computed from the difference of densities $\delta\rho_N(z)=\rho^{\mathcal H}_N(z)- \rho_N(z)$. This distribution is only supported at the edge of the disk distribution and at the position of the hole which is $z=0$.  For the edge contribution the density is 
\begin{equation}
\delta\rho_N^{\text{edge}}=\frac{1}{\pi} e^{-|z|^2} \times \frac{|z|^{2 N}}{N!}
\end{equation}
and the integration over $z$ can be done by a saddle-point approximation. The integral is dominated at $|z|= \sqrt{N}$ which is the position of the edge. This gives 
\begin{equation}
   \mathcal{E}_k^{(\nu=1)}= N^{k/2} \binom{k}{k/2}\sim N^{k/2}.
\end{equation}
Notice that the $N$ scaling is not $N^{k/2+1}$ because the density shift at the edge $\delta\rho_N^{\text{edge}}$ contributes in an order one when evaluated at the saddle point. The other contribution comes from the hole inside the droplet:
\begin{equation}
\delta\rho_N^{\text{hole}}=-\frac{1}{\pi} e^{- |z|^2}
\end{equation}
which a Gaussian centered at $|z|=0$ (once we rescale the distribution) and gives
\begin{equation}
\mathcal{B}^{\mathcal D_N}_k= -\binom{k}{k/2} 
    \left(\frac{k}{2}\right)!\sim N^0
\end{equation}
so for $k\neq0$ the leading contribution to $\Delta^{\mathcal D_N}_k$ comes from the edge of the distribution. 
\begin{equation}
    \Delta^{\mathcal D_N}_k=\mathcal{E}_k^{(\nu =1)}+ \mathcal{B}^{\mathcal D_N}_k\simeq \mathcal{E}_k^{(\nu =1)}\sim N^{k/2}.
\end{equation}
For $k=0$ the edge and hole terms are of the same order, but clearly $\Delta^{\mathcal D_N}_0= 0$ since it measures the difference in areas of the distributions. 
Notice that we cannot extrapolate $\Delta^{\mathcal D_N}_k\simeq \mathcal{E}_k^{(\nu =1)}$ to $k = 0$ since now the orders of $\mathcal{E}_0^{(\nu =1)} = 1$ and $ \mathcal{B}^{\mathcal D_N}_0 = -1$ compete with each other and their exact sum gives $\Delta^{\mathcal D_N}_0 = 0$. 
Also we know that $\mu_0= N$. For $j=0$ we should get the contributions (notice that $\binom{2L}{0}=\binom{2L}{2L}=1 $):
\begin{equation}
\texttt{$j=0$ and $j=2L$ terms}=   2 N \Delta^{\mathcal D_N}_{2\ell}. 
\end{equation}
The moments of the vacuum are given by Catalan numbers in the leading order approximation $\mu_{2k} \sim N^{k+1} C_{k}$.
Substituting these expressions back into the master formula and performing the sums over $j$ gives the leading planar expression:
\begin{equation}
\begin{aligned}
  \sum_{j = 0}^{2\ell}
    (-1)^j\,\binom{2\ell}{j}
   \text{Corr}_{2\ell -j,j}(\mathcal D_N)
 &\sim \sum_{j=0}^{2\ell} (-1)^j\binom{2\ell}{j}\left( \mathcal{E}_{2\ell-j}^{(\nu=1)} \mu_j + \mu_{2\ell -j} \mathcal{E}_{j}^{(\nu=1)}\right)
    -2\mu_{2\ell} \\
  &=  2\,N^{\ell+1}\left[(2\ell+1)C_{\ell}^2- C_{\ell}\right]
\end{aligned}
\end{equation}
Plugging this into \autoref{eq:pert-correlator}, the powers of $N$ combine to make up the 't Hooft coupling. 
Using the definition of the Catalan numbers
\begin{equation}
    (2\ell +1) C_{\ell}= \binom{2\ell+1}{\ell}
\end{equation}
and substituting into \autoref{eq:pert-correlator} we find perfect agreement with the results of \cite{Brown:2024tru} (see equation (5.9) therein).
\subsubsection*{Finite $N$}
At finite $N$ the perturbative coefficients have a natural splitting in terms of connected and disconnected correlators in the complex matrix model. As discussed previously the disconnected contributions depend on the moments $\Delta^\mathcal{H}_n$ and $\mu_n$.  The perturbative expansion of the integrated correlator is a binomial convolution term-by-term so it will be convenient to introduce the following generating functions for the case of the maximal giant graviton:
\begin{equation}\label{eq:AB_max}
\begin{aligned}
A_{\mathcal D_N}(t) &=  \sum_{n=0}^\infty \frac{t^n}{n!} \Delta^{\mathcal D_N}_n=e^{t^2/2}\bigl[L_N(-t^2) - 1\bigr]\\
B(t) &= \sum_{n=0}^\infty \frac{t^n}{n!} \mu_n=e^{t^2/2}\,L_{N-1}^{(1)}(-t^2)\\
C_{\mathcal D_N}^{\rm disc}(t)&= 2 A_{\mathcal D_N}(t) B(t) + A_{\mathcal D_N}(t)^2, \\
\end{aligned}
\end{equation}
where $L^{(\alpha)}_p(x)$ are the associated Laguerre polynomials. 
The terms in the perturbative expansion are obtained by taking the Mellin transform in the variable $x=-t^2$ of the function $C_{\mathcal D_N}^{\rm disc}(t)$. For more details about binomial convolutions see \autoref{app: Binomial convolution}. The integral transform that is relevant for us is
\begin{align}
    \cF^{\rm disc}_{\mathcal{H}}(s) \equiv   \frac{1}{\Gamma(s)}\int_0^{\infty}\, dx\, x^{s-1}\, 
    C^{\text{disc}}_{\mathcal{H}}(x)\,,
\end{align}
where $C^{\text{disc}}_{\mathcal{H}}(x)$ is the generating function \autoref{eq:AB_max} for a general heavy operator. 
The spectral density function $\cF^{\rm disc}_{\mathcal{H}}(s)$ contains all of the information about $\sum_{j = 0}^{2\ell}
    (-1)^{j }\,\binom{2\ell}{j}
   \text{Corr}_{2\ell -j,j}(\mathcal{H})$ for all $\ell \in \mathbb N$ as it is evaluated at $s = -\ell$. 

The transform of the disconnected part for the maximal giant is given by:
\begin{equation} \mathcal{F}_{\mathcal D_N}^{\rm disc}(s)=\Fhyp{-N}{s-1}{2-s}{1}{1}{1}- 2\binom{N-s+1}{1-s}+1,
\end{equation}
and the binomial coefficients are understood via their analytic continuations using gamma functions. We can similarly define a spectral density $\mathcal{F}_{\mathcal D_N}^{\rm conn}(s)$ for the connected contributions to the complex matrix model calculation from their generating function
\begin{align}
    \cF^{\rm conn}_{\mathcal D_N}(s) \equiv   \frac{1}{\Gamma(s)}\int_0^{\infty}\, dx\, x^{s-1}\, 
    C^{\text{conn}}_{\mathcal D_N}(x)\,.
\end{align}
The explicit form of $C^{\text{conn}}_{\mathcal D_N}(x)$ is rather complicated but its general form can be found in the appendix. After performing the integral transform one can check that the connected contributions are related to the disconnected ones via the reflection:
\begin{equation}
     \cF^{\rm conn}_{\mathcal{H}}(s) =  \cF^{\rm disc}_{\mathcal{H}}(1-s) .
\end{equation}
In particular we find that this analytic continuation appears to hold for generic Schur polynomial operators $\mathcal{H}$.
The relation of the spectral densities to the perturbative expansion of the integrated correlator is as follows:
\begin{align}
    \sum_{j = 0}^{2\ell}
    (-1)^{j }\,\binom{2\ell}{j}
   \text{Corr}_{2\ell -j,j}(\mathcal D_N)= \frac{(2\ell)!}{\ell!}\left[\mathcal{F}_{\mathcal D_N}^{\rm disc}(-\ell)-\mathcal{F}_{\mathcal D_N}^{\rm conn}(-\ell)\right].
\end{align}
For reasons that will become clear it is instructive to write the total spectral density in terms of the function 
\begin{align}
\label{eq:EdgeFunction}
    \mathcal F^{\rm edge}_{N}(s) &\equiv  -2(2s-1)N\,\Fhyp{1-N}{1-s}{s}{2}{2}{1},
\end{align}
and the remaining binomial coefficients. The density $\mathcal F^{\rm edge}_N(s)$  is obtained by collecting the terms in the complex matrix model computation which isolate the contributions from the edge of the shifted eigenvalue distribution.
The overall spectral density is 
\begin{equation}\label{eq:maximal-finite-N}
\begin{aligned}
\mathcal{F}_{\mathcal D_N}(s)
 &= \mathcal{F}^{\rm edge}_{N}(s) + \mathcal{F}^{\rm bulk}_{\mathcal D_N}(s), \quad 
 \mathcal{F}^{\rm bulk}_{\mathcal D_N}(s) \equiv -2\bigg[\binom{N-s+1}{1-s}-\binom{N+s}{s}\bigg].
\end{aligned}
\end{equation}
This density reproduces the results for the $U(N)$ correlator reported in \cite{Brown:2026dhy}.
\subsection{Non-maximal sphere giant}
The kernel associated to a subdeterminant operator is:
\begin{equation}  
\begin{aligned}
    K^{\mathcal D_\Delta}_{N}(z,w)&= K_{N+1}(z,w)- \frac{1}{\pi}e^{-\frac{1}{2}(|z|^2+ |w|^2)}\frac{(z\bar w)^M}{M!}
\end{aligned}
\end{equation}
where $M\leq N$. The relation between the operator dimension and $M$ is $N-M=\Delta$. 
This formula is exact because it is a linear combination of kernels for disks.
We also introduce the normalized order-one dimension $\alpha \equiv \Delta/N$ which is the parameter enters into the large $N$ calculations.

As with the maximal giant case we may split the difference of moments into terms which come from the edge of the eigenvalue distribution and those that come from the hole in the distribution:
\begin{equation}
    \Delta_{k}^{\mathcal D_\Delta}= \mathcal{E}_k^{(\nu=1)} + \mathcal{B}_k^{\mathcal D_\Delta}
\end{equation}

In this case the term that depends on $M$ is of the same form as the edge contribution:
\begin{equation}
\begin{aligned}  &\sum_{j = 0}^{2\ell}
    (-1)^j\,\binom{2\ell}{j}
   \text{Corr}_{2\ell -j,j}(\mathcal D_\Delta)\\
&= \sum_{j=0}^{2\ell} (-1)^j\binom{2\ell}{j}(\mathcal{E}_{2\ell-j}^{(\nu=1)} \mu_j + \mu_{2\ell -j} \mathcal{E}_j^{(\nu=1)})
    +\sum_{j=0}^{2\ell} (-1)^j\binom{2\ell}{j}(\mathcal{B}_{2\ell -j}^{\mathcal D_\Delta} \mu_j + \mu_{2\ell -j} \mathcal{B}_{j}^{\mathcal D_\Delta})
\end{aligned}
\end{equation}
The edge terms at the planar level were already computed in the maximal giant case:
\begin{equation}
   \sum_{j=0}^{2\ell} (-1)^j\binom{2\ell}{j}(\mathcal{E}_{2\ell-j}^{(\nu=1)} \mu_j + \mu_{2\ell -j} \mathcal{E}_j^{(\nu=1)}) \sim   2\,N^{\ell+1}\left[(2\ell+1)C_{\ell}^2\right] 
\end{equation}
while the new terms sum to
\begin{equation}
\begin{aligned}
   &\sum_{j=0}^{2\ell} (-1)^j\binom{2\ell}{j}(\mathcal{B}_{2\ell -j}^{\mathcal D_\Delta} \mu_j + \mu_{2\ell -j} \mathcal{B}_{j}^{\mathcal D_\Delta})
  \sim -2N^{\ell+1} \frac{\alpha^{2(\ell+1)}}{\ell+1} \binom{2\ell}{\ell} \,_2 F_1(\ell+1, \ell+2, 1; 1-\alpha)   
\end{aligned}
\end{equation}
This again matches exactly with the answer in \cite{Brown:2025huy}.  

\subsubsection*{Finite $N$}
The calculations for the non-maximal sphere giant are analogous and most of the terms can be recycled from the maximal case. 
The spectral density in the non-maximal sphere giant case takes the form:
\begin{equation}\label{eq: FS_total}
\begin{aligned}
 \mathcal{F}_{\mathcal D_\Delta}(s)&=\mathcal{F}^{\rm edge}_{N}(s)+ \mathcal{F}^{\rm bulk}_{\mathcal D_\Delta}(s), 
   \\
 \mathcal{F}^{\rm bulk}_{\mathcal D_\Delta}(s)&\equiv 
-2\left[\binom{N+1-s}{N}\;
\Fhyp{\Delta - N}{s}{s-1}{s-N-1}{1}{1}
- (s\leftrightarrow 1-s)\right]
\end{aligned}
\end{equation}
The term from the edge contribution $\mathcal{F}^{\rm edge}_{N}$ in \autoref{eq: FS_total} is the same as the one for the maximal case above and independent of the dimension $\Delta$.  All of the dependence in the operator appears in the bulk contribution $\mathcal{F}^{\rm bulk}_{\mathcal D_\Delta}(s)$, which reduces to the hole contribution for the maximal case \autoref{eq:maximal-finite-N} when $\Delta = N$. 

\subsection{AdS giant}
The operators describing AdS giant gravitons with fixed charge are Schur polynomials of fully symmetric representations. 
In other words, they are labelled with a Young diagram with a single row of length $\Delta$.
The calculation of the integrated correlator at leading order in the 't Hooft expansion is analogous to that of the non-maximal sphere giant, and we will not reproduce it here.

At finite $N$ a similar calculation to the non-maximal sphere giant gives:
\begin{equation}\label{eq: FAdS_total}
\begin{aligned}
 \mathcal{F}_{\text{AdS}_\Delta}(s)
  &= -\mathcal F^{\rm edge}_{N-1}(s) + \mathcal F^{\rm bulk}_{\text{AdS}_\Delta}(s)\\
 \mathcal F^{\rm bulk}_{\text{AdS}_\Delta}(s)&= \;2
\left[\binom{N-1-s}{N-2}
\Fhyp{-N-\Delta+1}{s}{s-1}{s-N+1}{1}{1}
-
(s\leftrightarrow 1-s)\right]
\end{aligned}
\end{equation}
The form is very similar to the subdeterminant spectral density \autoref{eq: FS_total}. The ``particle-hole'' symmetry between them becomes manifest in terms of the Fermi sea variables. 
Note in particular that the edge contribution is the same as for the sphere giant but with the opposite overall sign and the shift $N \rightarrow N-1$. 
This change of variable corresponds to removing the top occupied level from the vacuum, which fills the lowest $N$ eigenvalues, instead of adding one on top of the Fermi surface as in the sphere giant case. 
The terms in the second line are related to those in the subdeterminant case by the following substitution and changing the overall sign
\begin{equation}
\begin{aligned}
    N&\rightarrow N-2\\
    \Delta_S&\rightarrow -(\Delta_{\rm AdS}+1).
\end{aligned}
\end{equation}
It is important to emphasize that the spectral density is particle-hole symmetric in the sense of Young diagram transposition~\cite{Chen:2026zzk}. 
It would be interesting to understand why the particle-hole duality is not clearly manifest in the integrated correlator.

\subsection{Bound states of sphere giants}
\begin{figure}[tbp]
    \centering
    \begin{tikzpicture}[scale=0.55]
        \foreach \x in {0,...,6}
            \draw[line width=0.7pt]
                (0,-\x) rectangle ++(1,-1);

        \foreach \y in {0,...,4}
            \draw[line width=0.7pt]
                (1,-\y) rectangle ++(1,-1);
    \end{tikzpicture}
    \caption{The Young diagram with $L_1=7$ boxes in
    the first column and $L_2=5$ boxes in the second column. It corresponds to the insertion of two sphere giant gravitons. 
   }
    \label{fig:two-sphere-young-diagram}
\end{figure}
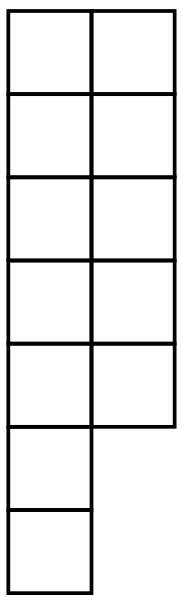

Another interesting class of operators we can consider is those associated with Young diagrams with two columns with heights $L_1\geq L_2 \geq 2$ (\autoref{fig:two-sphere-young-diagram}). 
The case $L_1= L_2=1$ reduces to a single row which we already considered. The energy levels removed from the Fermi sea are $n_1=N-L_1$ and $n_2= N+1-L_2$. The spectral density in this case can be written as:
\begin{align}\label{eq:sd-two-sphere-giants}
\mathcal F_{N,L_1,L_2}^{\rm 2col}(s) &= \mathcal F^{\rm univ}_{N, 2}(s) 
+ \mathcal F^{\rm bulk}_{N,L_1,L_2}(s), 
\end{align}
where 
\begin{align}
\mathcal F^{\rm univ}_{N, 2}(s) &= \binom{N-s}{N-1}
\left[
{}_3F_2\left(
\begin{matrix}-N,s,s-1\\1,s-N\end{matrix};1\right)
+
{}_3F_2\left(
\begin{matrix}-N-1,s,s-1\\1,s-N\end{matrix};1\right)
\right]
\nonumber\\
&+
\binom{N+2-s}{N+1}
\left[
{}_3F_2\left(
\begin{matrix}-N,s,s-1\\1,s-N-2\end{matrix};1\right)
+
{}_3F_2\left(
\begin{matrix}-N-1,s,s-1\\1,s-N-2\end{matrix};1\right)\right]\nn 
&- (s \leftrightarrow 1-s), 
\\
\mathcal F^{\rm bulk}_{N,L_1,L_2}(s) &= 
-2\binom{N+2-s}{N+1}
\left[{}_3F_2\left(
\begin{matrix}-n_1,s,s-1\\1,s-N-2\end{matrix};1\right)
+ {}_3F_2\left(
\begin{matrix}-n_2,s,s-1\\1,s-N-2\end{matrix};1\right)\right] \nn 
&+
2\binom{n_2-s}{n_2}
{}_3F_2\left(
\begin{matrix}-n_1,s,s\\1,s-n_2\end{matrix};1\right)
- (s \leftrightarrow 1-s). 
\end{align}
Note that the $\mathcal F^{\rm univ}_{N,2}(s)$ part is independent of the heavy operator data $L_1, L_2$ and is exactly equal to $\mathcal F^{\rm edge}_N(s) + \mathcal F^{\rm edge}_{N+1}(s)$. 
This makes sense since the two empty rings are inserted inside of the eigenvalue disk and push its radius from $\sqrt{N}$ to $\sqrt{N+2}$. 
Therefore, the $L_1, L_2$-independent part is exactly the edge contribution due to the change of the Fermi surface by two levels.

\subsection{Hook-shaped Young diagram}
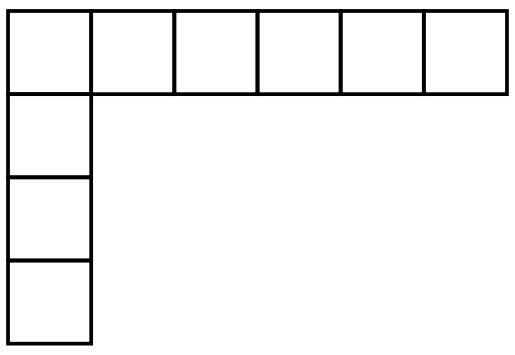
\begin{figure}[tbp]
    \centering
    \begin{tikzpicture}[scale=0.55]
        \foreach \x in {0,...,5}
            \draw[line width=0.7pt]
                (\x,0) rectangle ++(1,-1);

        \foreach \y in {1,...,3}
            \draw[line width=0.7pt]
                (0,-\y) rectangle ++(1,-1);
    \end{tikzpicture}
    \caption{Hook-shaped Young diagram with $M_1=4$ boxes in
    the first column and $M_2=6$ boxes in the first row.
   }
    \label{fig:hook-young-diagram}
\end{figure}

Finally we will consider an operator describing a bound state of a sphere giant and an AdS giant. 
The operator is associated with a Young diagram with a hook shape with $M_1$ boxes in the first column and $M_2$ boxes in the first row (\autoref{fig:hook-young-diagram}) . 
This operator introduces a single ring inside of the vacuum disk at radius $ \sqrt{N - M_1} \equiv \sqrt{n_1}$ and another ring outside of the disk at $\sqrt{N +M_2 - 1} \equiv \sqrt{n_2}$. 
The corresponding spectral density $\mathcal F^{\rm hook}_{N, M_1, M_2}$ is given in terms of the seed function:
\begin{equation}\label{eq:hookf}
\begin{aligned}
\mathcal F^{\rm hook}_{N, M_1, M_2} =&-\,2\,\binom{n_2-s}{n_2}\Fhyp{-n_1}{s}{s}{1}{s-n_2}{1}\\
&+2\binom{N-s}{N-1}\!\left[\Fhyp{-n_2}{s}{s-1}{1}{s-N}{1}-\Fhyp{-n_1}{s}{s-1}{1}{s-N}{1}\right] - (s\leftrightarrow 1-s).
\end{aligned}
\end{equation}
As a sanity check, if we take $M_2$ to be one, this spectral density is expected to match with that for a single sphere giant. 
Indeed, the contribution in the first term of the second line of \autoref{eq:hookf}, which only depends on $n_2$, coincides with the edge mode $\mathcal F^{\rm edge}_N(s)$ for a single sphere giant, and the rest coincides with the dimension-dependent part of the sphere giant spectral density $\mathcal F^{\rm bulk}_{\mathcal D_\Delta}(s)$. 
It also matches with the single AdS giant case in a similar manner when $M_1 = 1$.  

\section{Modular completion\label{sec:modular-completion}}
Various pieces of evidence have been discovered that $\mathcal N = 4$ SYM enjoys S-duality. 
With a simply-laced gauge algebra, the theory is self-dual (up to the global structure of the gauge group) under the modular transformation $SL(2, \mathbb Z)$ of the complexified gauge coupling 
\begin{align}
    \tau = \tau_1 + i \tau_2 = \frac{\theta}{2\pi} + i \frac{4\pi}{\gym^2}. 
\end{align}
Since superconformal primaries are not charged under the bonus $U(1)_Y$ symmetry, their correlators are modular invariant~\cite{Intriligator:1998ig}. 
Here, we take advantage of the spectral theory of modular-invariant functions. 

In particular, it allows us to fully determine the contributions from the nonzero-instanton sectors from the low instanton number ($k = 0, 1$) sectors~\cite{Collier:2022emf}. 
We can assume that any modular-invariant observable $f(\tau)$ is square integrable over the fundamental domain 
\begin{align}
    \mathfrak{F} \equiv \mathbb{H}/SL(2, \mathbb{Z}) = \left\{\tau = \tau_1 + i \tau_2 
     :\,-1/2 \leq \tau_1 \leq 1/2, |\tau| > 1 \right\}\,
\end{align}
since at the cusp $\tau_2 \rightarrow \infty$, i.e. in the free theory limit, the physical $f(\tau)$ must remain finite. 
A square-integrable modular-invariant function admits the Roelcke-Selberg spectral decomposition with respect to the eigenfunctions of the hyperbolic Laplacian $\Delta_\tau \equiv -\tau_2^2 (\del_{\tau_1}^2 + \del_{\tau_2}^2)$~\cite{Collier:2022emf, Paul:2022piq}
\begin{align}
\label{eq:GenModDec}
    \mathcal{I}_{\mathcal H}(\tau) =  \overline{\, \mathcal I_{\mathcal H}}+ \int_{\text{Re}(s)=\frac{1}{2}}\, \frac{ds}{2\pi i}  \,g_{\mathcal{H}}(s)\, E^*(s;\tau) + \sum_{n=1}^{\infty} \,f_{\cH,n}\,\phi_n(\tau). 
\end{align}
The Fourier expansion of $\mathcal{I}_{\mathcal H}(\tau)$ in $\tau_1$ corresponds to decomposition into sectors with distinct instanton number $k$, weighted by $e^{-2\pi |k| \tau_2}$. 

The first term is the constant part of the decomposition and is equal to the integral of $\mathcal{I}_{\mathcal H}$ over $\tau \in \mathfrak F$ with the hyperbolic measure and moreover $\lim_{s \rightarrow 1} g_{\cH}(s)$. 

The last contribution with the infinite sum is due to the eigenfunctions with a discrete spectrum, which is expressed in the basis of the Maass cusp forms $\phi_n(\tau)$. 
For the HHLL integrated correlators of interest, we assume that the Maass cusp form part vanishes, i.e. $f_{\mathcal H, n} = 0 \; \forall n$. 
This assumption is expected to hold for integrated correlators of half-BPS operators \cite{Dorigoni_2021b}, and has been checked for the maximal giant case \cite{Brown:2026dhy}. We have also checked it with several heavy operators by explicitly computing the one-instanton contributions with finite $N$ for various values of $N$.

The second term in the decomposition is the part with the continuous Laplacian spectrum, which can be written as a decomposition in the basis of the completed non-holomorphic Eisenstein series 
\begin{align}
    E^*(s;\tau) = \xi(2s) E(s; \tau)
\end{align}
where $E(s; \tau)$ is the meromorphic continuation of the real-analytic Eisenstein series $E(s; \tau) = \sum_{\gamma \in \Gamma_\infty \backslash SL(2, \mathbb Z)} \Im(\gamma \tau)^s$. 
Note that $E^*(s;\tau)$ admits the reflection symmetry $E^*(s;\tau) = E^*(1-s;\tau)$ and the Fourier decomposition 
\begin{align}
    E^*(s;\tau) = \xi(2s)\tau_2^s + \xi(2s-1)\tau_2^{1-s}
    + \sum_{k \neq 0} e^{2\pi i k \tau_1} 2\sqrt{\tau_2}|k|^{s-1/2}\sigma_{1-2s}(k) K_{s-1/2}(2\pi |k| \tau_2), 
\end{align}
where $K_\nu(x)$ is the modified Bessel function of the second kind and $\sigma_{n}(k)$ is the divisor function. 
In the weak-coupling limit $\gym \ll 1$ with fixed $N$, which leads to $\tau_2 \gg 1$, we can deform the contour to $\Re s < 1/2$ and $\Re s > 1/2$ respectively for the $\tau_2^s$ part and the $\tau_2^{1-s}$ part of the zero mode, while the nonzero modes are exponentially suppressed. 
Due to the reflection symmetry of the spectral overlap $g_{\mathcal H}(s) = g_{\mathcal H}(1-s)$, the two parts of the zero mode contribution from the Mellin integral with the proper contour deformations are equivalent 
\begin{align}
     \int_{\mathrm{Re}(s) < \frac12} \frac{ds}{2\pi\,i} g_{\mathcal H}(s) \xi(2s)\,\tau_2^{s}
     = \int_{\mathrm{Re}(s) > \frac12} \frac{ds}{2\pi\,i} g_{\mathcal H}(s) \xi(2s-1)\,\tau_2^{1-s}. 
\end{align}
This is indeed the consequence of modular invariance, dualizing the weak-coupling expansion and the strong-coupling expansion at fixed $N$ under the $S$ transformation $\tau \rightarrow -1/\tau$. 
Therefore, the perturbative weak-coupling expansion can be exactly reconstructed from the residues of the spectral overlap at nonpositive integers. 
We can split the overlap into a part with poles at integer $s$ giving this perturbative contribution and the remaining non-perturbative contribution as~\cite{Collier:2022emf}
\begin{align}\label{eq:overlap-pert-vs-nonpert}
    g_{\cH}(s) = \frac{\pi}{\sin(\pi s)}\, s (1-s)\,    g_{\cH}^{(\rm P)}(s) + g_{\cH}^{(\rm NP)}(s). 
\end{align}
The perturbative part $g_{\cH}^{(\rm P)}(s)$ can be constructed from the spectral densities that we computed in the last section as 
\begin{align}
    \label{eq:MaximalGeneratingFunction}
g_{\cH}^{(\rm P)}(s) = \frac{(2s-1)}{\,s\,(1-s)}\, \mathcal{F}_{ \cH}(s). 
\end{align}

The non-perturbative part is zero if the resulting asymptotic weak-coupling expansion is Borel summable; otherwise nonzero encoding the instanton-anti-instanton effects and can be computed with the resurgence procedure.
For the correlators we consider here we will assume $g_{\cH}^{(\rm NP)}(s) = 0$. This has been established for integrated correlators of this type, and checked by explicit calculations in instanton sectors.

\subsection{Case study: sphere giant at finite $N$}
The spectral overlap for the subdeterminant operator with dimension $\Delta$ is 
\begin{align}
    g_{\mathcal D_\Delta}(s) = \frac{\pi}{\sin(\pi s)} (2s-1)\mathcal F_{\mathcal D_\Delta}(s), 
\end{align}
where $\mathcal F_{\mathcal D_\Delta}(s)$ is given by \autoref{eq: FS_total}. 
Note that $\mathcal F_{\mathcal D_\Delta}(s)$ has zeros at $s = 0, 1$, so the constant term takes a finite value 
\begin{align}
    \overline{\mathcal I_{\mathcal D_\Delta}} = \lim_{s \rightarrow 1}
    g_{\mathcal D_\Delta}(s)
    = 2(\Delta - H_\Delta), 
\end{align}
where $H_\Delta$ is the $\Delta$-th harmonic number. 

As mentioned earlier, the weak-coupling expansion can be recovered by contour deformation of the Mellin integral: 
\begin{align}
    \mathcal I_{\mathcal D_\Delta}|_{\text{weak}}
    &= \overline{\mathcal I_{\mathcal D_\Delta}} + 2\int_{\mathrm{Re}(s) = \frac12} \frac{ds}{2\pi\,i} \frac{\pi}{\sin(\pi s)} (2s-1) \mathcal F_{\mathcal D_\Delta}(s) \xi(2s)\,\tau_2^{s}, 
\end{align}
The integrand of the second term has poles at $s \in \mathbb Z_{\leq 0}$.
$\xi(s)$ is regular except at $s = 0, 1$, and the residue at of $\xi(2s)$ at $s= 0$ is 
\begin{align}\label{eq:complete-zeta-residue}
    \mathrm{Res}_{s=0} \xi(2s) = -\frac{1}{2}. 
\end{align}
The remaining part of the integrand contributes as $2\overline{\mathcal I_{\mathcal D_\Delta}} = 2\lim_{s \rightarrow 1} g_{\mathcal D_\Delta}(s)$, so the contribution from this pole exactly cancels the constant part. 
Therefore, the weak-coupling perturbative expansion starts from the linear order as 
\begin{align}\label{eq:weak-coupling-finite-N}
    \cI_{\mathcal D_\Delta}(\tau_2,N) &= \frac{6 \zeta(3)}{\pi }\,(N+1)(\Delta-1) \tau_2^{-1}\nn 
    &- \frac{15\,\zeta(5)}{2\pi^2}(N+1)\left(1- \delta_{\Delta,1}\right)\left(N +(4N+1)(\Delta-1)- (\Delta-1)^2\right) \tau_2^{-2} + \mathcal O(\tau_2^{-3})\,
\end{align}
for $N > 1$. 
Restoring the $N$- and $\lambda$-dependence with $\tau_2 = 4\pi N/\lambda$ and taking the large $N$ limit, we indeed recover the planar weak-coupling result obtained in \cite{Brown:2025huy}.

\subsubsection*{'t Hooft limit and weak $\lambda$ expansion}
Let us now show how to obtain the weak-$\lambda$ expansion at large $N$ from \autoref{eq:GenModDec} using the genus expansion of the spectral density function. 
It matches with the weak Yang-Mills coupling expansion \autoref{eq:weak-coupling-finite-N} at large $N$. 
To take the large $N$ limit of the spectral densities we need some useful properties of hypergeometric functions. 
It will be convenient to separate the edge contribution of the spectral density into two parts 
\begin{align}
    \mathcal{F}_N^{\text{edge}}(s)
    = F_{N+1}^{\text{edge}}(s) - F_{N}^{\text{edge}}(s), 
\end{align}
where $F_{N}^{\text{edge}}(s) = N(N-1)(1-2s)\,{}_3F_2\!\left(
\begin{matrix}
2-N,\,s,\,1-s\\
2,\,3
\end{matrix};1
\right)$ admits the asymptotic expansion in large $N$
\begin{align}\label{eq:spectral-density-genus-exp}
F_{N}^{\text{edge}}(s) &\sim \sum_{g=0}^\infty f^{\text{edge}}_{2g}(s) N^{2-2g -s} -(s\leftrightarrow 1-s), 
\end{align}
where the genus expansion coefficient is 
\begin{align}\label{eq:edge-genus-coefs}
f^{\text{edge}}_{2g}(s) &= \frac{2(2s-1) \tan(\pi s)}{\pi\,\Gamma(3-s)}  \frac{(-1)^g}{12^{g}\,g!}\frac{ \Gamma(s+2g-1)  \Gamma(s+g+1)}{ \Gamma(2s+2g+1)}  P_{2g}(s). 
\end{align}
This can be computed using Watson's lemma on the integral expression of $_3F_2$ in terms of $_2F_1$. 
Here $P_{2g}(s)$ are simple monic polynomials in $s$ of degree $2g$, the first few of which are given by
\begin{align}
    P_0(s)&=1\\
    P_2(s)&=(s-2)(s+5) \\
    P_4(s)&=\frac{1}{5}(s-2)(s+3)(5s^2+37s-12)\\
    & \vdots  \nonumber
\end{align}
To obtain the actual $1/N$ expansion we should expand $(N+1)^{2-2g -s}-N^{2-2g -s}$, but the form of the expansion above will be useful later.  
Importantly, in the large $N$ expansion the prefactor $\frac{(1-2s) \tan(\pi s)}{\,\Gamma(3-s)}$ has simple poles at $s=n+\frac{1}{2}$ with $n\in \mathbb Z$ except $s = 1/2$. The reflected terms $s\rightarrow 1-s$ give the same contribution as the unreflected terms due to the symmetries of $E^*(s)$ so we need keep track only of the former. 
Now we will consider the 't Hooft limit of the edge contribution to the integrated correlator. For this it will be useful to introduce the renormalized 't Hooft couplings $\lambda_\nu= \gym^2 (N+ \nu)$ and $\lambda_0=\lambda=\gym^2 N$. The scaling regimes we are interested in are $\gym\rightarrow0, N\rightarrow\infty$ with $\lambda_\nu$ fixed. In this regime one has to be careful about the integration contour used at a fixed genus $g$, since the spectral representation of the correlator mixes different orders in the $1/N$ expansion for fixed $\lambda$. 

To illustrate how this works, consider the genus expansion coefficient of the spectral overlap
\begin{align}\label{eq:spectral-overlap-genus-coef}
    g^{\text{edge}}_{2g}(s) &\equiv \frac{\pi(2s-1)}{\sin(\pi s)} f^{\text{edge}}_{2g}(s) 
    \propto\, \frac{(2s-1)^2}{\Gamma(3-s)\cos (\pi s)}\frac{\Gamma(s+2g-1)}{\Gamma\left(s+g+\frac{1}{2}\right)}
\end{align}
up to some entire factor. 
Plugging the genus expansion of each of the edge contributions $F_{N}^{\text{edge}}(s)$ and $F_{N+1}^{\text{edge}}(s)$ into the zero-mode part of the spectral decomposition \autoref{eq:GenModDec}, we can obtain the genus expansion of the edge contribution part of the integrated correlator
\begin{align}
    \mathcal I_{\mathcal D_\Delta}^{\rm edge}
    = \sum_{g = 0}^\infty (N+1)^{2-2g} I^{\rm edge}_{2g, \nu = 1} - N^{2-2g} I^{\rm edge}_{2g, \nu = 0}. 
\end{align}
where one might naively expect the expansion coefficients $I^{\rm edge}_{2g, \nu}$ to be of the form
\begin{align}\label{eq:genus-coef-naive}
   &\int_{\text{Re}(s)=\frac{1}{2}}\frac{ds}{2\pi i}\,  g^{\text{edge}}_{2g}(s) \xi(2s) \left(\frac{\lambda_\nu}{4\pi}\right)^{-s}
    + \int_{\text{Re}(s)=\frac{1}{2}}\frac{ds}{2\pi i}\, (N+\nu)^{1-2s} g^{\text{edge}}_{2g}(s) \xi(2s-1) \left(\frac{\lambda_\nu}{4\pi}\right)^{s-1}\nn 
    &+ (s \leftrightarrow 1-s) 
\end{align}
plus the contribution from the constant part of the modular decomposition, but this cannot be correct since the second integral would lead to contributions at different genera. 
The way to obtain the consistent coefficients is as follows. 

\begin{figure}[t]
    \centering
    \begin{subfigure}[c]{0.4\textwidth}
    \begin{tikzpicture}[scale=0.5]
        \draw[->] (-6.5, 0) -- (6.5,0); 
        \draw[->] (0, -5.5) -- (0, 5.5); 
        \draw[] (6.5, 4) -- (5.5, 4) -- node[right] {$s$} (5.5, 5);
        \def\g{2} 
        \foreach \m in {0,...,3} \draw[fill = red] ({1-2*\g - \m}, 0) circle (0.1); 
        \foreach \m in {0,1,3,4,5,6,7} \draw[fill = blue] ({0.5-\g + \m}, 0) circle (0.1);
        \draw[very thick] (0.5, -5) -- (0.5, 5);  
        \draw[very thick, ->] (0.5, -3)--(0.5, -2.9); 
        \draw[very thick, ->] (0.5, 2.9)--(0.5, 3); 
        \node[] at (0.5, 0) [above right] {\hspace{-2pt}\footnotesize $\frac{1}{2}$};  
        \draw[very thick] (0.5, 5) arc(90:270:7 and 5);
    \end{tikzpicture}
    \caption{\label{fig:genus-poles-original-contour}} 
    \end{subfigure}
    \hspace{3em}
    \begin{subfigure}[c]{0.4\textwidth}
    \begin{tikzpicture}[scale=0.5]
        \draw[->] (-6.5, 0) -- (6.5,0); 
        \draw[->] (0, -5.5) -- (0, 5.5); 
        \draw[] (6.5, 4) -- (5.5, 4) -- node[right] {$s$} (5.5, 5);
        \def\g{2}
        \foreach \m in {0,...,3} \draw[fill = red] ({1-2*\g - \m}, 0) circle (0.1); 
        \foreach \m in {0,1,3,4,5,6,7} \draw[fill = blue] ({0.5-\g + \m}, 0) circle (0.1);
        \draw[very thick] (-2.25, -5) -- (-2.25, 5);  
        \draw[very thick, ->] (-2.25, -3)--(-2.25, -2.9); 
        \draw[very thick, ->] (-2.25, 2.9)--(-2.25, 3); 
        \draw[very thick] (-2.25, 5) arc(90:270:4.2 and 5);
    \end{tikzpicture}
    \caption{\label{fig:genus-poles-deformed-contour}} 
    \end{subfigure}
    \caption{The distribution of the poles of the function $g^{\text{edge}}_{2g}(s)$ on the complex $s$-plane for $g = 2$. The red dots denote the negative integer "weak-coupling" poles $s = 1-2g-m$, while the blue dots denote the half-integer "strong-coupling" poles $s = \frac{1}{2}-g+m$. (a) If we try to close the original integration contour $\Re s = 1/2$ to the left, it would extract not only the negative integer residues but also the half-integer residues which should not appear in the weak $\lambda$ expansion. (b) To account for this, one can instead consider the contour between the smallest half-integer pole and the largest integer pole. Once it is closed, it correctly takes only the weak-coupling (red) poles into account. }
    \label{fig:genus-poles}
\end{figure}
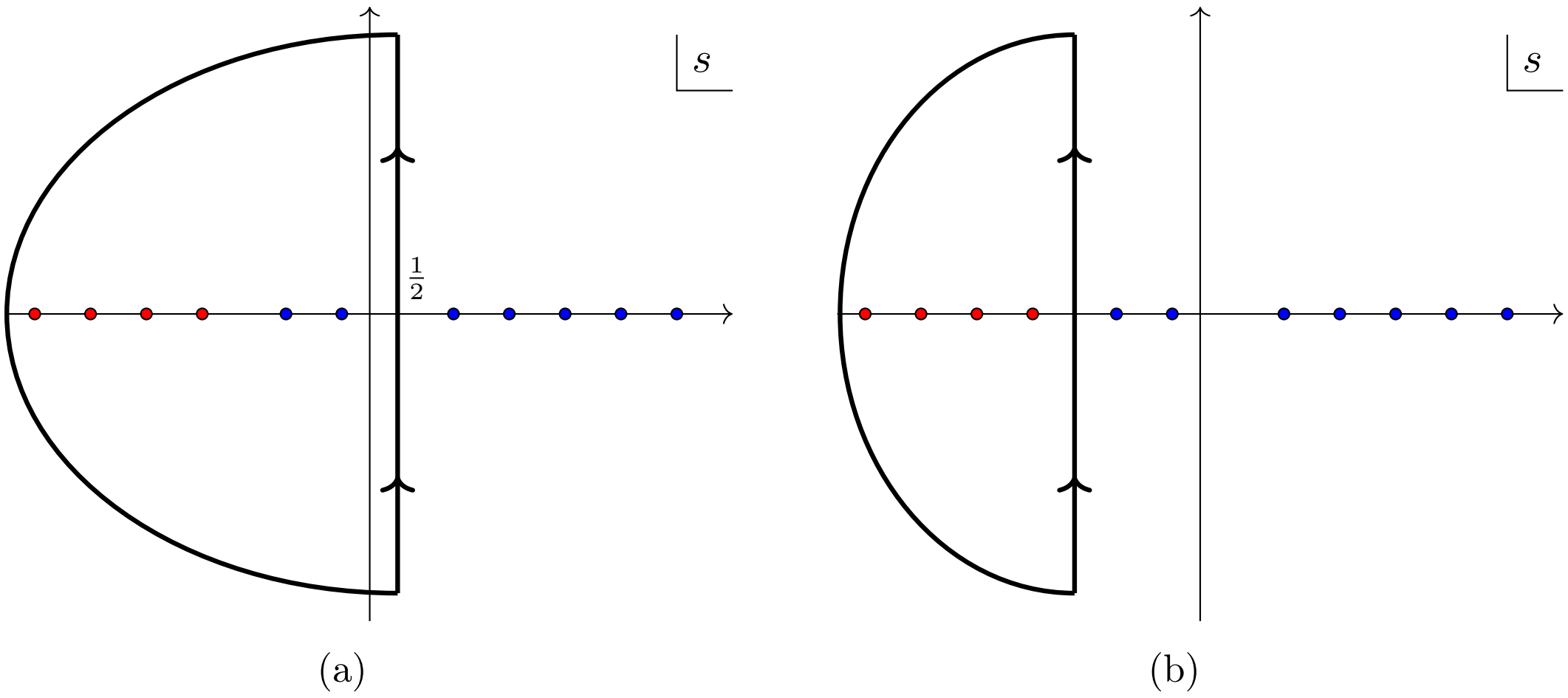

The function $g^{\text{edge}}_{2g}(s)$ has poles at $s=1-2g-m$ for non-negative integers $m$, and at the half-integer values $s= \frac{1}{2}-g+ m$ for non-negative integers $m$ except for $s=1/2$ (\autoref{fig:genus-poles}). 
The first integral can be evaluated by closing the contour to the left while the second should be evaluated by closing the contour to the right. 

The first integral leads to a consistent expansion in integer powers of $\lambda$ except for a finite number of half-integer poles in the range $\frac{1}{2}-g\leq\frac{1}{2}-g+m<\frac{1}{2} $ (\autoref{fig:genus-poles-original-contour}). 
This separates the poles into two classes at each genus, the "weak coupling" poles at $s=1-2g, 1-2g-1, \dots$, and the rest which we may think of as the poles responsible for the strong 't Hooft coupling expansion.
On the other hand, the second integral extracts residues at $s = 1$ and half integers. 

A non-trivial consequence of modular invariance is that the half-integer poles which need to be removed from the first term to obtain a consistent weak coupling expansion are exactly canceled by poles of the second integral of $I^{\rm edge}_{2g, \nu}$ at different $g$. A simple way of justifying this is that half-integer poles result in terms with half-integer powers of $N$, whereas the finite $N$ integrated correlator clearly does not have such a dependence at large $N$ as we saw earlier. 
This was discussed at length in \cite{Brown:2024tru} and we refer the reader there for more details. 
In order to obtain a correct weak $\lambda$ expansion at fixed genus $g$, we can simply deform the contour of the first term in \autoref{eq:genus-coef-naive} so that it separates the weak and strong coupling poles and omit the second integral. 
The deformed contour, which we call $\mathcal C_g$ (and the reflected contour $\mathcal C_g'$ used for the reflected $(s\leftrightarrow 1-s)$ part), is taken to separate all negative integers from the poles in the range $\frac{1}{2}-g\leq\frac{1}{2}-g+m<\frac{1}{2} $ (\autoref{fig:genus-poles-deformed-contour}), and the appropriate expansion coefficient is 
\begin{align}
    \label{eq:correlator-genus-coef}
    I^{\rm edge}_{2g, \nu} = \int_{\mathcal C_g}\frac{ds}{2\pi i}\,  g^{\text{edge}}_{2g}(s) \xi(2s) \left(\frac{\lambda_\nu}{4\pi}\right)^{-s}+ \int_{\mathcal C_g'}\frac{ds}{2\pi i}\, g^{\text{edge}}_{2g}(1-s) \xi(2s-1) \left(\frac{\lambda_\nu}{4\pi}\right)^{s-1}.
\end{align}

Furthermore, $\mathcal C_g$ also needs to exclude the poles at $s=0, 1$ in the same manner since the weak-coupling expansion starts at the linear order. 
To justify this, these poles require special attention since they need to combine with the constant part $\overline{\, \mathcal I_{\mathcal D_\Delta}}$ in the spectral decomposition to cancel out. 
For the first integral of \autoref{eq:correlator-genus-coef}, both of the functions $\xi(2s)$ and $g^{\text{edge}}_0(s)$ have a simple pole at $s= 0$, and the residue of the integrand there is 
\begin{align}\label{eq:gedge-g0-residue-s0}
    \Res_{s=0} \left[g^{\text{edge}}_0(s) \xi(2s) \left(\frac{\lambda_\nu}{4 \pi}\right)^{-s}\right] =  -\frac{3}{4} - \gamma + \frac{1}{2}\log(\frac{16 \pi^2}{\lambda_\nu}). 
\end{align}
The second part of \autoref{eq:correlator-genus-coef} has the same contribution due to the residue at $s = 1$. 
The whole planar level contribution to $\mathcal I_{\mathcal D_\Delta}^{\rm edge}$ combining the $\nu = 0$ and $\nu = 1$ levels together with the $s\leftrightarrow 1-s$ contribution is 
\begin{align}\label{eq:edge-planar}
    \mathcal I_{\mathcal D_\Delta}^{\rm edge} \sim N\left(-4-4\gamma - 2\log(\frac{\lambda_0}{16\pi^2})\right) + \mathcal O(N^0).  
\end{align}
We will now demonstrate that the bulk contribution as well as the constant term in the spectral decomposition cancel this at the planar level. 

The bulk contribution admits the genus expansion 
\begin{align}\label{eq:sphere-giant-bulk-genus}
    \mathcal F^{\rm bulk}_{\mathcal D_\Delta}(s)
    &\sim 
    -\frac{2}{\Gamma(2-s)}\sum_{g=0}^\infty (N+1)^{1-2g-s} \, f^{\rm bulk}_{\mathcal D_\Delta, 2g}(s;\tilde{\alpha})
    - (s \leftrightarrow 1-s), 
\end{align}
where $\tilde{\alpha}\equiv \frac{\Delta+\frac{1}{2}}{N+1}$. 
Here we could perform the usual $1/N$ expansion, but expansion in $1/(N+1)$ is more natural given that the size of the droplet is changed with the insertion of the subdeterminant operator. The first couple of functions are:
\begin{align}
   f^{\rm bulk}_{\mathcal D_\Delta, 0}(s;\tilde{\alpha})&=\, {}_2F_1(s,s-1;1;1-\tilde{\alpha})\\
   f^{\rm bulk}_{\mathcal D_\Delta, 2}(s;\tilde{\alpha})&=\frac{1}{12}\left[\left((1-\tilde{\alpha})(s-1)-\frac{1}{2}\right)\partial_{\tilde{\alpha}}^2- (s^2-1)\partial_{\tilde{\alpha}}\right] f^{\rm bulk}_{\mathcal D_\Delta, 0}(s;\tilde{\alpha}). 
\end{align}
As we have done for the edge contributions, plugging this into the zero-mode of the spectral decomposition provides the genus expansion of the bulk contribution part of the integrated correlator
\begin{align}\label{eq:sphere-giant-Ibulk-genus}
    \mathcal I_{\mathcal D_\Delta}^{\rm bulk}
    &= \sum_{g = 0}^\infty (N+1)^{1-2g} I^{\rm bulk}_{\mathcal D_\Delta, 2g}, 
\end{align}
where 
\begin{align}
    I^{\rm bulk}_{\mathcal D_\Delta, 2g} &= \int_{\text{Re}(s)=\frac{1}{2}}\frac{ds}{2\pi i}\,  g^{\text{bulk}}_{2g}(s) \xi(2s) \left(\frac{\lambda_1}{4\pi}\right)^{-s}+ \int_{\text{Re}(s)=\frac{1}{2}}\frac{ds}{2\pi i}\, g^{\text{bulk}}_{2g}(1-s) \xi(2s-1) \left(\frac{\lambda_1}{4\pi}\right)^{s-1}, \\
    g^{\text{bulk}}_{2g}(s) &= -\frac{2\pi(2s-1)}{\sin(\pi s)\Gamma(2-s)} f^{\rm bulk}_{\mathcal D_\Delta, 2g}(s;\tilde{\alpha}). 
\end{align}
The function $f^{\rm bulk}_{\mathcal D_\Delta, 0}(s;\tilde{\alpha})$ is entire in the complex $s$ plane. 
Therefore, the planar term of $\mathcal f^{\rm bulk}_{\mathcal D_\Delta}(s)$ has poles at $s = ..., -2, -1, 0, 1$ due to $\sin(\pi s)$ and the gamma function prefactor in \autoref{eq:sphere-giant-bulk-genus}. 
Deforming the contours of these Mellin integrals as before, the first term for $g = 0$ is exactly the residue of the integrand at $s = 0$, while the second term extracts the residue at $s = 1$. 
The planar level contribution to $\mathcal I_{\mathcal D_\Delta}^{\rm bulk}$ is thus 
\begin{align}
    \mathcal I_{\mathcal D_\Delta}^{\rm bulk} \sim N \left(4 + 4\gamma - 2\alpha + 2\log(\frac{\lambda_0}{16\pi^2})\right) + \mathcal O(N^0). 
\end{align}
This cancels the edge contribution \autoref{eq:edge-planar} except $-2\alpha N = -2\Delta$, which is canceled by the planar term of the constant part $\overline{\mathcal I_{\mathcal D_\Delta}} \sim 2\Delta$. 

Although we will not explicitly demonstrate it here, the contributions from these poles beyond the planar level also cancel out with each other, once the $g \neq 0$ terms in the expansion of the spectral density are also carefully taken into account. 
Combining all of the contributions together reproduces the weak $\lambda$ expansion as we expected. 
To summarize, in order to obtain the correct genus expansion coefficients, one can simply choose the contours that exclude the $s=0, 1$ poles as well as the half-integer poles and omit the constant part in the modular decomposition.

\section{Strong Coupling Universality\label{sec:strong-coupling-universality}} 
\subsection*{Sphere giant}
Now we can discuss the strong 't Hooft coupling asymptotics.

For the edge term, we need to close the contour of the Mellin integrals in \autoref{eq:correlator-genus-coef} to the other side of the complex plane, namely to the right for the first term and to the left for the second term, while keeping the straight line part so that it separates the half-integer and $s = 0, 1$ poles that it needs to pick from the other integer poles, which are already taken into account in the weak-coupling expansion. 
Therefore, the contour closed to the right picks up the strong coupling poles at $s = \frac{1}{2} - g + m$ with $m =0,1, ...$ except $s = 1/2$ of \autoref{eq:spectral-overlap-genus-coef} and leads to an infinite tower of terms with half-integer powers of $\lambda$, besides the $s=0,1$ poles which potentially give a constant and log dependence. 

Let us compute the planar and subplanar terms of the sphere giant correlator at strong $\lambda$. 
We need to look at only the leading term $g^{\rm edge}_{0}(s)$ in the overlap, whose contributions can be evaluated from the residues at $s = 0, 1$ and the half-integer poles at $s = 1/2 + m$ with $m \in \mathbb N$. 
The value of the residue at $s = 0$ has already been computed in \autoref{eq:gedge-g0-residue-s0}, but with the opposite sign since the closed contour here has the opposite orientation. 
Combining this with the other residues and recovering the $s \leftrightarrow 1-s$ reflected part which gives the same contribution, 
\begin{align}
    I^{\rm edge}_{0, \nu} 
    &= 
    \frac{3}{2} + 2\gamma + \log(\frac{\lambda_\nu}{16 \pi^2})
    + \frac{4\pi^2}{3\lambda_\nu}
    - 
    \sum_{m = 1}^\infty \frac{16 m \Gamma(-\frac{1}{2} + m)^2\Gamma(\frac{1}{2} + m)\zeta(1+2m)}{\pi^{3/2}(\frac{3}{2}-m)\Gamma(m)\lambda_\nu^{\frac{1}{2}+m}}. 
\end{align}
This leads to the 't Hooft expansion at strong (unrenormalized) 't Hooft coupling $\lambda = \gym^2 N$ as 
\begin{align}
    \mathcal I_{\mathcal D_\Delta}^{\rm edge}
    &= 
    N\left(4+4\gamma + \frac{4\pi^2}{3\lambda} + 2\log(\frac{\lambda}{16\pi^2})
    - \sum_{m = 1}^\infty \frac{16 m \Gamma(-\frac{1}{2} + m)^2\Gamma(\frac{1}{2} + m)\zeta(1+2m)}{\pi^{3/2}\Gamma(m)\lambda^{\frac{1}{2}+m}}\right) \nn 
    &+ 
    3+2\gamma + \log(\frac{\lambda}{16\pi^2})
    + \sum_{m = 1}^\infty \frac{8 m \Gamma(-\frac{1}{2} + m)\Gamma(\frac{1}{2} + m)^2\zeta(1+2m)}{\pi^{3/2}\Gamma(m)\lambda^{\frac{1}{2}+m}}
    + \mathcal O(1/N). 
\end{align}
Note that the infinite sum in the planar term is exactly the universal contribution $\mathcal I^{(0)}_{\text{univ}}(\lambda)$.

The fact that the individual genus expansion coefficients $f^{\rm bulk}_{\mathcal D_\Delta, 2g}$ of the bulk contribution \autoref{eq:sphere-giant-bulk-genus} do not have poles in $s$ can be understood because the expansion arises from acting on $f^{\rm bulk}_{\mathcal D_\Delta, 0}$ with differential operators in $\tilde{\alpha}$ with polynomial coefficients, and so the large $N$ asymptotics are regular in the $s$ plane to all orders in $1/N$. This means that the only factors with poles that are not coming the Eisenstein series  are $\frac{\pi}{\sin (\pi s) \Gamma(2-s)} $ at all orders in $g$. The poles of these factors are at $s=1-k$ for non-negative integer $k$, but some of these poles might be canceled by the functions $f^{\rm bulk}_{\mathcal D_\Delta, 2g}$. In particular this term does not lead to any poles on the right side of $\mathcal{C}_g$ except for those at $s=0,1$, and so the bulk term does not lead to a tower of corrections in the strong 't Hooft coupling expansion at any order in the genus expansion. 
Evaluating the residues at $s = 0, 1$ and repackaging the genus expansion of the bulk part \autoref{eq:sphere-giant-Ibulk-genus} in terms of the unrenormalized $N$ and $\lambda$, 
\begin{align}
    \mathcal I_{\mathcal D_\Delta}^{\rm bulk}
    &= 
    N\left(-4 -4\gamma + 2\alpha - 2\log(\frac{\lambda}{16\pi^2}) - \frac{8\pi^2}{3\lambda}\right)
    - 5 - 4\gamma - 2\log(\frac{\lambda}{16\pi^2}) + \mathcal O(1/N). 
\end{align}

The combination of these edge and bulk contributions perfectly agrees with the strong-coupling expansion result in the planar and subplanar levels obtained in~\cite{Brown:2024tru} for the maximal giant when $\alpha = 1$ and the planar result obtained in~\cite{Brown:2025huy} for subdeterminants. 
Therefore, we have identified the origin of the universality of the infinite sum $\mathcal I^{(0)}_{\text{univ}}(\lambda)$ as the edge term contribution, which is blind to the details of the inserted heavy operator. 
Moreover, it gives evidence that the universality holds for higher genera, since the half-integer poles only appear in the edge contribution for all orders in its genus expansion.

\subsection*{AdS giant}

For the AdS giant graviton the spectral density can be split into the edge contribution and a contribution depending on the operator dimension as in the sphere giant case. The edge contribution is the same up to a minus sign and a shift of $N\rightarrow N-1$ as seen in its spectral density \autoref{eq: FAdS_total}.  

The operator-dependent bulk term that is relevant for the 't Hooft limit has the following large $N$ asymptotics:
\begin{align}
    \mathcal F^{\rm bulk}_{\text{AdS}_\Delta}(s)
    &\sim \frac{2}{\Gamma(1-s)}\sum_{g=0}^\infty (N-1)^{1-2g-s} f^{\rm bulk}_{\text{AdS}, 2g}(s; \tilde{\beta}) - (s\leftrightarrow 1-s), 
\end{align}
for which we again introduced the renormalized dimension $\tilde{\beta}=\frac{\Delta+\frac{1}{2}}{N-1}$. Here the expansion parameter is $N-1$ which is related to the size of the droplet with one eigenvalue removed. The genus expansion coefficients in this case are given by:
\begin{align}
    f_{\text{AdS}, 0}^{\rm bulk}(s;\tilde{\beta})&= (1+\tilde{\beta})^{-s} \,{}_2F_1\left(s,s;2;\frac{1}{1+\tilde{\beta}}\right)\\
     f_{\text{AdS}, 2}^{\rm bulk}(s;\tilde{\beta})&=\frac{1}{12}\left[\left((1+\tilde{\beta})(s-1)-\frac{1}{2}\right)\partial_{\tilde{\beta}}^2+ (s^2-1)\partial_{\tilde{\beta}}\right] f_{\text{AdS}, 0}^{\rm bulk}(s;\tilde{\beta}).
\end{align}
The bulk contribution is regular except at $s = 0,1$ inside of the contour. 
Therefore, for similar reasons as the sphere giant case, the strong 't Hooft coupling expansion contains an infinite tower of corrections due to the edge contribution with half-integer powers of $\lambda$.  
In the planar limit, the renormalization of the RR charge to $N-1$ is negligible, which explains the universality of the contribution $\mathcal I^{(0)}_{\text{univ}}$ for single sphere and AdS giants discovered in \cite{Brown:2025huy}. 

\subsubsection*{Two sphere giants}
Now consider the case of a Young diagram with two columns describing two sphere giant gravitons. 
As seen in \autoref{eq:sd-two-sphere-giants}, the spectral density in this case also has terms which are independent of the choice of operator in this class. They are equal to the sum of two single sphere giant edge terms with neighboring values of $N$:
\begin{equation}
    \mathcal F^{\rm univ}_{N, 2}(s)=\mathcal{F}_{N}^{\text{edge}}(s)+ \mathcal{F}_{N+1}^{\text{edge}}(s).
\end{equation}
From the form of the large $N$ asymptotics of $\mathcal{F}_{N}^{\text{edge}}(s)$ we can see that the sum above telescopes in the large $N$ limit resulting in the asymptotic series:
\begin{align}\label{eq:two-sphere-telescoping}
     \mathcal F^{\rm univ}_{N, 2}(s)
     &\sim \sum_{g=0}^\infty f^{\rm edge}_{2g} \left((N+2)^{2-2g-s} - N^{2-2g-s}\right) - (s \leftrightarrow 1-s), 
\end{align}
where the expansion coefficients $f^{\rm edge}_{2g}$ are defined as \autoref{eq:edge-genus-coefs}. 
This means that both weak- and strong-coupling expansions of these terms are the same as the edge contributions for a single sphere giant once the 't Hooft coupling is properly renormalized. 

The remaining non-universal terms in $\mathcal F^{\rm bulk}_{N,L_1,L_2}(s)$ for the two-column YD Schur operator come in two types of hypergeometric functions; one is similar to the single sphere giant case with parameters $n_1=N-L_1$ and $n_2= N+1-L_2$
\begin{align}
     \binom{N+2-s}{N+1}\,{}_3F_2\left(\begin{matrix}-n_i,s,s-1\\1,s-N-2\end{matrix};1\right)
     &\sim \frac{(N+2)^{-s}}{\Gamma(2-s)}\sum_{g=0}^\infty (N+2)^{1-2g} \, f^{\rm bulk}_{\mathcal D_\Delta, 2g}(s;\tilde{\alpha}_i), 
\end{align}
where the renormalized dimensions take the shift in the value of $N$ into account: 
\begin{align}
    \tilde{\alpha}_1= \frac{(L_1+1)+\frac{1}{2}}{N+2}, \quad\tilde{\alpha}_2= \frac{L_2+\frac{1}{2}}{N+2}. 
\end{align}
The other term depends on both of the lengths of the columns:
\begin{align}\label{eq:two-sphere-ring-ring}
    \binom{n_2-s}{n_2}
\Fhyp{-n_1}{s}{s}{1}{s-n_2}{1}
&\sim \frac{(1-\tilde{\alpha}_2)^{-s}}{\Gamma(1-s)}\sum_{g=0}^\infty (N+2)^{-2g-s}\, (1-\tilde{\alpha}_2)^{-2g} \, G_{2g}\left(s; \frac{1-\tilde{\alpha}_1}{1-\tilde{\alpha}_2}\right).
\end{align}
The explicit forms of these $G_{2g}(s;x)$ functions are
\begin{align}
    G_0(s; x)&= {}_2F_1(s,s;1;x)\\
    G_2(s; x)&= \frac{1}{24}\left[\left((2s-1)x-1\right)\partial_x^2+\left(2s(s+1)-\left(x+1\right)\right)\partial_x-s\right] G_0(s; x).
\end{align}
The functions $G_{2g}(s;x)$ are regular in $s$ for $x\neq 1$, i.e. when the heights of the columns are separated at order $N$, or holographically the giants are separated by a finite distance.
When $x=1$ the functions $G_{2g}(s;x)$ can develop additional half-integer poles but we will not consider these cases here. 
Such poles can be interpreted as the extra massless string excitations ending on the two coincident giant gravitons, whose effective world-volume theory promotes from two decoupled $U(1)$ theories to a $U(2)$ theory. 
These off-diagonal open string excitations can still be separated from the ground state giant contributions at large $N$ since they are subleading in $1/N$ as one can see in \autoref{eq:two-sphere-ring-ring}.   

The analytic structures of these contributions indicate that, as long as the two giants are separated, the half-integer poles due to the edge contribution again contribute independently of the heavy operator data. 
Now, each pole gives two contributions of the same form but opposite sign with renormalized 't Hooft couplings $\lambda_{\nu} = \gym^2 (N+\nu), \; \nu = 0, 2$ due to the telescoping \autoref{eq:two-sphere-telescoping}, leading to the first and simplest check of our statement regarding the universality \autoref{eq:multi-giants-universality}. 

\subsection*{General bound state of giants}
Now let us discuss the case of a generic bound state of an order-one number of sphere and AdS giants. In such cases we will find that there is a set of terms in the spectral density of the integrated correlator which is independent of most of the details of the operator, except for the integer $\nu= n_S- n_{AdS}$ which counts the difference between the number sphere and AdS giants. This term is universal to all operators for a fixed $\nu$. 
This number is related to the renormalized size of the droplet $\tilde{N}= N+\nu$.
Namely, this term is in the form 
\begin{equation}
    \mathcal{F}^{\text{univ}}_{N,\nu}(s)=
    \begin{cases}
    \sum_{n=0}^{\nu-1}\mathcal{F}_{N+n}^{\text{edge}}(s) & \nu \geq 0 \\
    \sum_{n=1}^{|\nu|}\mathcal{F}_{N-n}^{\text{edge}}(s) & \nu < 0 
    \end{cases}. 
\end{equation}
When we replace this function by its large $N$ asymptotics we find that the sum telescopes leaving the following universal expansion: 
\begin{align}
     \mathcal F^{\rm univ}_{N, \nu}(s)
     &\sim \sum_{g=0}^\infty f^{\rm edge}_{2g} \left((N+\nu)^{2-2g-s} - N^{2-2g-s}\right) - (s \leftrightarrow 1-s). 
\end{align}

We expect that the remaining non-universal contributions only lead to terms that are regular in $s$ except at $s = 0, 1$ in the large $N$ expansion for cases describing widely separated giants just as the earlier $\nu = 2$ case. This is clear for states created by Schur polynomial operators, because the whole integrated correlator can be extracted from products of moments in the complex matrix ensembles. This means that in general the various terms can be separated into terms that depend purely on the shifted edge of the distribution ("edge-edge"), terms that mix the positions of the edge and the giant ("edge-hole" or "edge-eigenvalue"), and terms mixing two giants ("hole-hole", "eigenvalue-eigenvalue", or "hole-eigenvalue"). The "edge-edge" contributions are responsible for the universal parts of the correlator, while the remaining terms are of the same schematic form as those that appear in the examples we have studied above. A similar decomposition can be made for states describing eigenvalues and holes with fixed positions on the 2d plane at leading order in the $1/N$ expansion, but in such cases there does not seem to be a simple relation between the analytic continuation of the disconnected  and connected generating functions. Nevertheless it seems unlikely to find additional poles in the spectral densities for general configurations of giants, with the exceptions being cases where two eigenvalues (or holes) collide, or an eigenvalue approaches the edge of the distribution. 

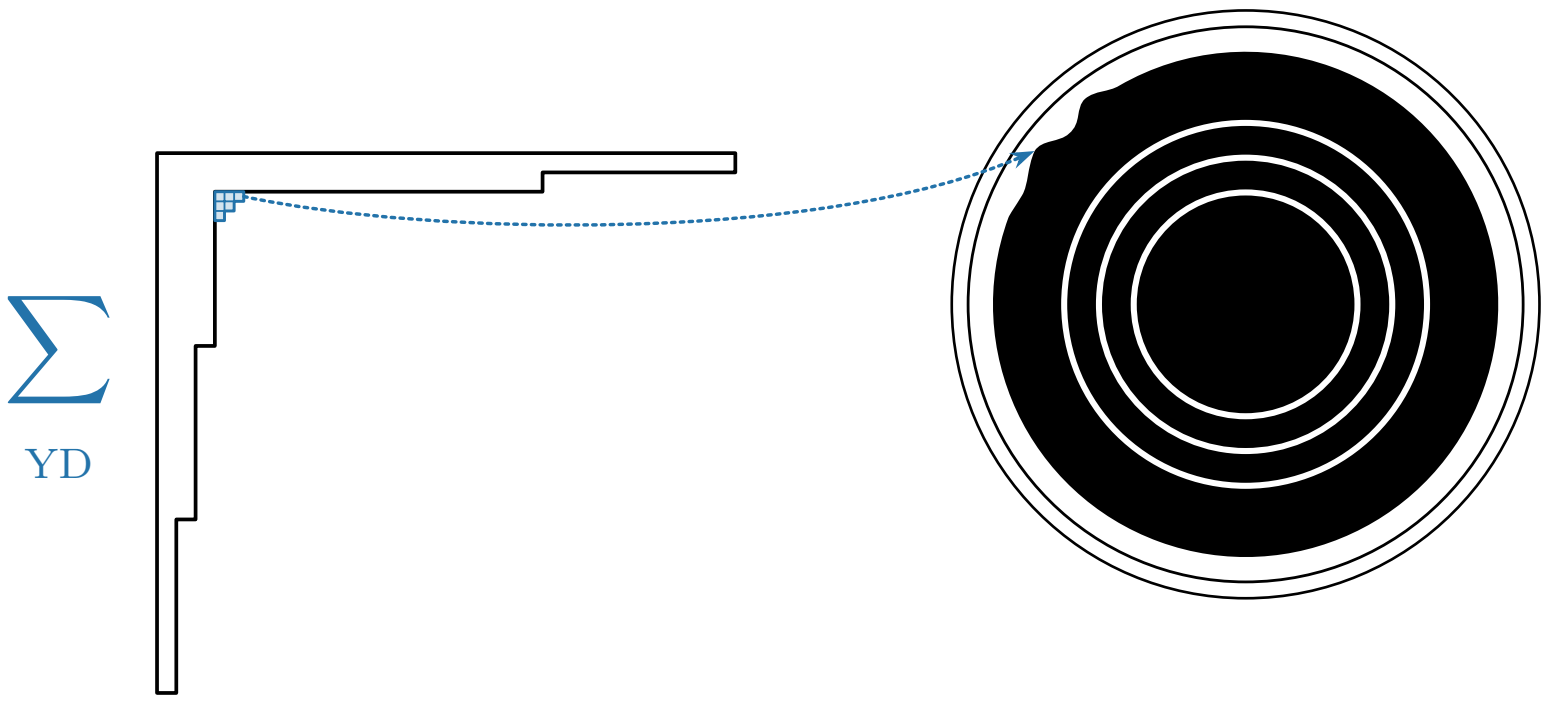
\begin{figure}[tbp]
\centering
\begingroup
\definecolor{excitation}{RGB}{35,115,170}

\begin{tikzpicture}[line cap=round,line join=round]

\node[text=excitation,font=\Large]
  at (-.65,-1.95) {$\displaystyle\sum$};
\node[text=excitation,font=\scriptsize]
  at (-.65,-2.70) {YD};

\begin{scope}[
  shift={(0,-.65)},
  scale=.75,
  x=.17cm,
  y=-.17cm
]
  \draw[line width=.7pt]
    (0,0)--(30,0)--(30,1)--(20,1)
    --(20,2)--(3,2)--(3,10)--(2,10)
    --(2,19)--(1,19)--(1,28)--(0,28)
    --cycle;

  \begin{scope}[shift={(3,2)},xscale=.5,yscale=.5]
    \fill[excitation!20]
      (0,0)--(3,0)--(3,1)--(2,1)
      --(2,2)--(1,2)--(1,3)--(0,3)--cycle;

    \draw[excitation,line width=.55pt]
      (0,0)--(3,0)--(3,1)--(2,1)
      --(2,2)--(1,2)--(1,3)--(0,3)--cycle;

    \draw[excitation,line width=.35pt]
      (1,0)--(1,2)
      (2,0)--(2,1)
      (0,1)--(2,1)
      (0,2)--(1,2);

    \coordinate (boxes) at (3,.5);
  \end{scope}
\end{scope}

\begin{scope}[shift={(7.2,-1.65)}]
  \fill[black] (0,0) circle[radius=1.9524cm];
  \fill[white] (0,0) circle[radius=1.9348cm];
  \fill[black] (0,0) circle[radius=1.8448cm];
  \fill[white] (0,0) circle[radius=1.8263cm];

  \fill[black]
    (160:1.6705cm)
    arc[start angle=160,end angle=480,radius=1.6705cm]
    .. controls (123:1.6705cm) and (125:1.730cm)
       .. (128:1.725cm)
    .. controls (131:1.720cm) and (132:1.615cm)
       .. (136:1.625cm)
    .. controls (139:1.630cm) and (141:1.735cm)
       .. (144:1.725cm)
    .. controls (148:1.705cm) and (151:1.640cm)
       .. (154:1.645cm)
    .. controls (157:1.655cm) and (159:1.6705cm)
       .. (160:1.6705cm)
    --cycle;

  \fill[white] (0,0) circle[radius=1.220cm];
  \fill[black] (0,0) circle[radius=1.180cm];

  \fill[white] (0,0) circle[radius=.990cm];
  \fill[black] (0,0) circle[radius=.950cm];

  \fill[white] (0,0) circle[radius=.760cm];
  \fill[black] (0,0) circle[radius=.720cm];

  \coordinate (ripple) at (144:1.725cm);
\end{scope}

\draw[
  draw=excitation,
  line width=.65pt,
  densely dotted,
  -{Stealth[length=1.6mm,width=1.1mm]}
]
  (boxes)
  .. controls (1.8,-1.20) and (4.4,-1.25) ..
  (ripple);

\end{tikzpicture}
\endgroup
 \caption{ Small modifications localized to the "elbow" of the YD may be used to create ripples on the surface of the eigenvalue droplet. Their dual descriptions are graviton modes corresponding to area preserving diffeomorphisms of the LLM plane.  }
\label{fig:except_elbow}
\end{figure}

One exceptional case is when the YD associated with the operator is hook-shaped with a small modification added to the elbow corner; see \autoref{fig:except_elbow}. Intuitively modifications of this type should be understood as adding KK-modes on top of the background including the giants. In the large $N$ limit the contributions from these modifications can be separated from the contributions of the giants and we expect these to agree with the light-light-light-light (LLLL) integrated correlator with a shifted value of $N$.  

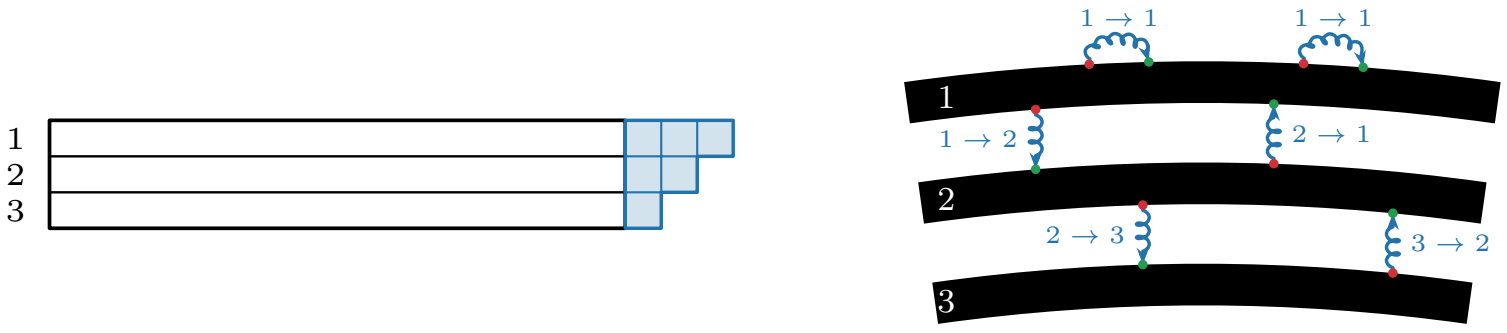
\begin{figure}[tbp]
\centering
\begingroup
\definecolor{excitation}{RGB}{35,115,170}
\definecolor{sourcecolor}{RGB}{205,50,55}
\definecolor{targetcolor}{RGB}{35,155,80}

\begin{tikzpicture}[
  line cap=round,
  line join=round,
  spring/.style={
    draw=excitation,
    line width=.65pt,
    -{Stealth[length=1.1mm,width=.8mm]},
    decorate,
    decoration={
      coil,
      aspect=.6,
      segment length=2.5pt,
      amplitude=1.2pt,
      pre length=1pt,
      post length=2pt
    }
  },
  string label/.style={
    font=\tiny,
    text=excitation,
    fill=none,
    inner sep=1pt
  }
]

\begin{scope}[
  shift={(0,-1.1)},
  scale=1.4,
  x=.17cm,
  y=-.17cm
]
  \draw[line width=.7pt]
    (0,0) rectangle (16,3);

  \draw[line width=.45pt]
    (0,1)--(16,1)
    (0,2)--(16,2);

  \node[font=\tiny,anchor=east,inner sep=1pt]
    at (-.5,.5) {$1$};
  \node[font=\tiny,anchor=east,inner sep=1pt]
    at (-.5,1.5) {$2$};
  \node[font=\tiny,anchor=east,inner sep=1pt]
    at (-.5,2.5) {$3$};

  \fill[excitation!20]
    (16,0)--(19,0)--(19,1)--(18,1)
    --(18,2)--(17,2)--(17,3)--(16,3)--cycle;

  \draw[excitation,line width=.65pt]
    (16,0)--(19,0)--(19,1)--(18,1)
    --(18,2)--(17,2)--(17,3)--(16,3)--cycle;

  \draw[excitation,line width=.4pt]
    (17,0)--(17,2)
    (18,0)--(18,1)
    (16,1)--(18,1)
    (16,2)--(17,2);
\end{scope}

\begin{scope}[
  shift={(2.34875,-.473125)},
  scale=.7875,
  transform shape
]
  \begin{scope}[shift={(6.7,-18.3)}]

    \foreach \rout/\rin in {
      18/17.65,
      17.15/16.80,
      16.30/15.95
    }{
      \fill[black]
        (82:\rout cm)
        arc[start angle=82,end angle=98,radius=\rout cm]
        --(98:\rin cm)
        arc[start angle=98,end angle=82,radius=\rin cm]
        --cycle;
    }

    \node[text=white,font=\scriptsize]
      at (-2.15,{sqrt(17.825*17.825-2.15*2.15)}) {$1$};
    \node[text=white,font=\scriptsize]
      at (-2.15,{sqrt(16.975*16.975-2.15*2.15)}) {$2$};
    \node[text=white,font=\scriptsize]
      at (-2.15,{sqrt(16.125*16.125-2.15*2.15)}) {$3$};

    \coordinate (s12)
      at (-1.4,{sqrt(17.65*17.65-1.4*1.4)});
    \coordinate (t12)
      at (-1.4,{sqrt(17.15*17.15-1.4*1.4)});

    \coordinate (s21)
      at (.6,{sqrt(17.15*17.15-.6*.6)});
    \coordinate (t21)
      at (.6,{sqrt(17.65*17.65-.6*.6)});

    \coordinate (s23)
      at (-.5,{sqrt(16.80*16.80-.5*.5)});
    \coordinate (t23)
      at (-.5,{sqrt(16.30*16.30-.5*.5)});

    \coordinate (s32)
      at (1.6,{sqrt(16.30*16.30-1.6*1.6)});
    \coordinate (t32)
      at (1.6,{sqrt(16.80*16.80-1.6*1.6)});

    \coordinate (s11a)
      at (-.95,{sqrt(18*18-.95*.95)});
    \coordinate (t11a)
      at (-.45,{sqrt(18*18-.45*.45)});

    \coordinate (s11b)
      at (.85,{sqrt(18*18-.85*.85)});
    \coordinate (t11b)
      at (1.35,{sqrt(18*18-1.35*1.35)});

    \draw[spring] (s12)--(t12)
      node[string label,pos=.5,left=3pt] {$1\to2$};

    \draw[spring] (s21)--(t21)
      node[string label,pos=.5,right=3pt] {$2\to1$};

    \draw[spring] (s23)--(t23)
      node[string label,pos=.5,left=3pt] {$2\to3$};

    \draw[spring] (s32)--(t32)
      node[string label,pos=.5,right=3pt] {$3\to2$};

    \draw[spring]
      (s11a)
      .. controls (-.95,18.24) and (-.45,18.24) ..
      (t11a);

    \draw[spring]
      (s11b)
      .. controls (.85,18.24) and (1.35,18.24) ..
      (t11b);

    \node[string label] at (-.70,18.36) {$1\to1$};
    \node[string label] at (1.10,18.36) {$1\to1$};

    \foreach \p in {s12,s21,s23,s32,s11a,s11b}{
      \fill[sourcecolor] (\p) circle[radius=.04cm];
    }
    \foreach \p in {t12,t21,t23,t32,t11a,t11b}{
      \fill[targetcolor] (\p) circle[radius=.04cm];
    }
  \end{scope}
\end{scope}

\end{tikzpicture}
\endgroup
\caption{Schematic representation of a small YD modification to a
stack of three AdS giants and a Gauss graph representing the open
string excitations.}
\label{fig:gauss-graph-springs}
\end{figure}

Another class of exceptional cases occurs when either multiple rows or multiple columns have the same length or lengths differing by less than order $N$ (\autoref{fig:gauss-graph-springs}). 
In this case the operator describes a stack of giants with open-string excitations. 
At large $N$ one should still be able to separate the contributions from the ground state of the stack of coincident giants from the open-string contributions. 
We leave the study of such correlators for future work. 
\subsection{Non-perturbative effects }
We now discuss a couple of qualitative features of the non-perturbative effects for the integrated correlator of giant graviton operators. These effects were studied using resurgence techniques in the cases of sphere and AdS giants. Since we have a modular invariant representation for the correlator we can use this to determine the non-perturbative effects from a given spectral density. We will be mainly interested in the exponential scaling behavior of each instanton contribution at leading order in the large $N$ expansion. From the analysis in the previous subsection we know that the spectral density can be decomposed into simpler blocks most of which were already analyzed in \cite{Brown:2024tru, Brown:2025huy, Brown:2026dhy}.

\begin{figure}[tbp]
\centering
\begingroup
\definecolor{instantstokes}{RGB}{26,112,202}

\makebox[0pt][l]{%
\hspace*{-1.925cm}
\begin{tikzpicture}[
  x=1.75cm,y=1.75cm,
  exponential/.style={anchor=west,inner sep=0pt,font=\Large},
  path line/.style={line width=2.1pt,line cap=round,line join=round}
]
  \path[use as bounding box] (-1.10,-1.08) rectangle (3.84,1.10);
  \fill[black] (0,0) circle[radius=1];

  \coordinate (left endpoint) at (198:1);
  \coordinate (right endpoint) at (18:1);
  \draw[path line,instantstokes] (left endpoint) -- (right endpoint);

  \node[exponential,text=instantstokes] at (1.61,0) {$\pm\,\mathrm{i}\,e^{-2\sqrt{\lambda}}$};
\end{tikzpicture}%
}

\endgroup
\caption{Edge--edge contribution. The exponent of the non-perturbative correction can be interpreted as the diameter of the disk (normalized by $1/\sqrt{N}$). }
\label{fig:edge-edge-nonpert}
\end{figure}
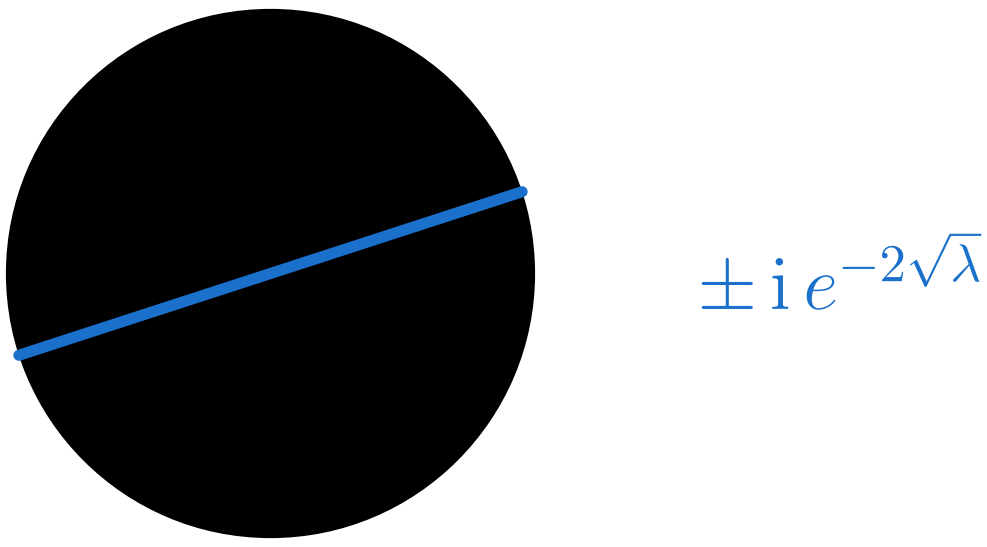

From these results we may readily conclude that the universal terms lead to purely imaginary non-perturbative corrections related to the ambiguities in resummation prescriptions. These terms are unphysical in the sense that they exactly cancel the ambiguous terms that appear due to the non-Borel-summability of the asymptotic strong 't Hooft coupling expansion. These terms scale as
\begin{equation}
    \mathcal{I}^{(0)}_{\text{univ},(p,0)}(\lambda)\sim
   0 \pm i\ e^{-2p  \sqrt{\lambda}}.
\end{equation}
The factor $p$ in the exponent is the instanton number, which can be understood as the number of fundamental (i.e. $(p, q) = (p,0)$) strings. 
In the fermion distribution picture, the exponent corresponds to the normalized diameter of the disk (\autoref{fig:edge-edge-nonpert}). 

Let us now turn to the non-perturbative part of the bulk contributions. 
As a demonstration, here we consider the coherent states of giant gravitons in the form such as \autoref{eq:det-coherent} that create holes or particles and their Euclidean geometric relations in the two-dimensional LLM plane, instead of a finite set of giants which create rings. 
For the distributions with rings, one can simply replace the distance between hole/particle positions with the distance between rings, in other words the difference between their radii, in the following discussions.

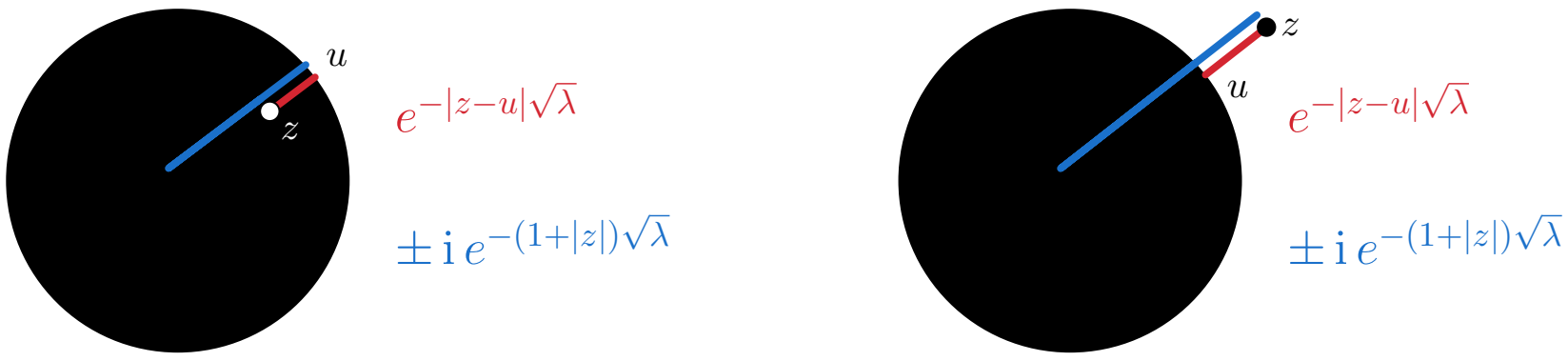
\begin{figure}[tbp]
\centering
\begingroup
\definecolor{instantreal}{RGB}{212,38,49}
\definecolor{instantstokes}{RGB}{26,112,202}
\captionsetup[subfigure]{font=small,skip=4pt,justification=raggedright,singlelinecheck=false}

\begin{subfigure}[t]{.39\linewidth}
\centering
\captionsetup{margin={.10\linewidth,0pt}}
\resizebox{\linewidth}{!}{%
\begin{tikzpicture}[
  x=1.75cm,y=1.75cm,
  exponential/.style={anchor=west,inner sep=0pt,font=\Large},
  endpoint label/.style={inner sep=1pt,font=\normalsize},
  sphere giant/.style={circle,fill=white,draw=black,line width=.55pt,
                       minimum size=5.6pt,inner sep=0pt},
  path line/.style={line width=2.1pt,line cap=round,line join=round}
]
  \path[use as bounding box] (-1.10,-1.08) rectangle (3.84,1.10);
  \begin{scope}[shift={(.35,0)}]
    \fill[black] (0,0) circle[radius=1];

    \def\rayangle{37}
    \def\giantradius{.67}
    \coordinate (giant point) at (\rayangle:\giantradius);
    \coordinate (edge point) at (\rayangle:1);
    \draw[path line,instantstokes,shift={(\rayangle+90:.09)}]
      (\rayangle:\giantradius) -- (0,0) -- (\rayangle:1);
    \draw[path line,instantreal] (giant point) -- (edge point);
    \node[sphere giant] at (giant point) {};
    \node[endpoint label,text=white,below right=2pt] at (giant point) {$z$};
    \node[endpoint label,above right=2pt] at (edge point) {$u$};
  \end{scope}

  \node[exponential,text=instantreal] at (1.61,.43) {$e^{-\lvert z-u\rvert\sqrt{\lambda}}$};
  \node[exponential,text=instantstokes] at (1.61,-.35) {$\pm\,\mathrm{i}\,e^{-(1+\lvert z\rvert)\sqrt{\lambda}}$};
\end{tikzpicture}%
}
\caption{Edge--sphere giant.}
\end{subfigure}%
\hspace{.02\linewidth}%
\begin{subfigure}[t]{.39\linewidth}
\centering
\captionsetup{margin={.10\linewidth,0pt}}
\resizebox{\linewidth}{!}{%
\begin{tikzpicture}[
  x=1.75cm,y=1.75cm,
  exponential/.style={anchor=west,inner sep=0pt,font=\Large},
  endpoint label/.style={inner sep=1pt,font=\normalsize},
  ads giant/.style={circle,fill=black,minimum size=5.6pt,inner sep=0pt},
  path line/.style={line width=2.1pt,line cap=round,line join=round}
]
  \path[use as bounding box] (-1.10,-1.08) rectangle (3.84,1.10);
  \begin{scope}[shift={(.35,0)}]
    \fill[black] (0,0) circle[radius=1];

    \def\rayangle{38}
    \def\giantradius{1.45}
    \coordinate (edge point) at (\rayangle:1);
    \coordinate (giant point) at (\rayangle:\giantradius);
    \draw[path line,instantstokes,shift={(\rayangle+90:.09)}]
      (\rayangle:1) -- (0,0) -- (\rayangle:\giantradius);
    \draw[path line,instantreal] (edge point) -- (giant point);
    \node[ads giant] at (giant point) {};
    \node[endpoint label,right=5pt,yshift=-4pt] at (edge point) {$u$};
    \node[endpoint label,right=3pt] at (giant point) {$z$};
  \end{scope}

  \node[exponential,text=instantreal] at (1.61,.43) {$e^{-\lvert z-u\rvert\sqrt{\lambda}}$};
  \node[exponential,text=instantstokes] at (1.61,-.35) {$\pm\,\mathrm{i}\,e^{-(1+\lvert z\rvert)\sqrt{\lambda}}$};
\end{tikzpicture}%
}
\caption{Edge--AdS giant.}
\end{subfigure}%

\endgroup
\caption{Edge--giant contributions. $z = r e^{i\theta}$ is the position of the hole or the particle and $u = e^{i\theta}$ is the closest point on the edge from the hole/particle. The red line indicates the distance that enters the real part of the non-perturbative correction, while the blue enters the imaginary part. 
}
\label{fig:nonpert-edge-giant}
\end{figure}

The "edge-giant" terms in the spectral density have non-vanishing real exponentially suppressed terms in addition to imaginary terms 
\begin{equation}
     \mathcal{I}^{(0)}_{\text{edge-giant},(p,0)}(\lambda)|_{\mathbb{R}}\sim e^{-p \sqrt{\lambda}|1-r_i|},
\end{equation}
where $r_i$ is the normalized radial coordinate position of the brane in the 2d LLM plane in which the droplet is located. 
The quantity $|1-r_i|$ in the exponential can be interpreted as the geodesic distance from the giant to the edge of the droplet (\autoref{fig:nonpert-edge-giant}).  For completeness we also describe the imaginary part of these contributions, which scale as
\begin{equation}
     \mathcal{I}^{(0)}_{\text{edge-giant},(p,0)}(\lambda)|_{\mathbb{I}}\sim  \pm i\, e^{-p \sqrt{\lambda}|1+r_i|}.
\end{equation}

\begin{figure}[tbp]
\centering
\begingroup
\definecolor{instantreal}{RGB}{212,38,49}
\definecolor{instantstokes}{RGB}{26,112,202}
\captionsetup[subfigure]{font=small,skip=4pt,justification=raggedright,singlelinecheck=false}

\begin{subfigure}[t]{.31\linewidth}
\centering
\captionsetup{margin={.10\linewidth,0pt}}
\resizebox{\linewidth}{!}{%
\begin{tikzpicture}[
  x=1.75cm,y=1.75cm,
  exponential/.style={anchor=west,inner sep=0pt,font=\Large},
  endpoint label/.style={inner sep=1pt,font=\normalsize},
  sphere giant/.style={circle,fill=white,draw=black,line width=.55pt,
                       minimum size=5.6pt,inner sep=0pt},
  path line/.style={line width=2.1pt,line cap=round,line join=round}
]
  \path[use as bounding box] (-1.10,-1.08) rectangle (3.84,1.10);
  \begin{scope}[shift={(.20,0)}]
    \fill[black] (0,0) circle[radius=1];

    \coordinate (left endpoint) at (145:.59);
    \coordinate (right endpoint) at (43:.82);
    \draw[path line,instantstokes] (left endpoint) -- (0,0) -- (right endpoint);
    \draw[path line,instantreal] (left endpoint) -- (right endpoint);
    \node[sphere giant] at (left endpoint) {};
    \node[sphere giant] at (right endpoint) {};
    \node[endpoint label,text=white,below left=2pt] at (left endpoint) {$z_1$};
    \node[endpoint label,text=white,below right=2pt] at (right endpoint) {$z_2$};
  \end{scope}

  \node[exponential,text=instantreal] at (1.61,.43) {$e^{-\lvert z_2-z_1\rvert\sqrt{\lambda}}$};
  \node[exponential,text=instantstokes] at (1.61,-.35) {$\pm\,\mathrm{i}\,e^{-(\lvert z_1\rvert+\lvert z_2\rvert)\sqrt{\lambda}}$};
\end{tikzpicture}%
}
\caption{Sphere--sphere.}
\end{subfigure}%
\hspace{.03\linewidth}%
\begin{subfigure}[t]{.31\linewidth}
\centering
\captionsetup{margin={.10\linewidth,0pt}}
\resizebox{\linewidth}{!}{%
\begin{tikzpicture}[
  x=1.75cm,y=1.75cm,
  exponential/.style={anchor=west,inner sep=0pt,font=\Large},
  endpoint label/.style={inner sep=1pt,font=\normalsize},
  sphere giant/.style={circle,fill=white,draw=black,line width=.55pt,
                       minimum size=5.6pt,inner sep=0pt},
  ads giant/.style={circle,fill=black,minimum size=5.6pt,inner sep=0pt},
  path line/.style={line width=2.1pt,line cap=round,line join=round}
]
  \path[use as bounding box] (-1.10,-1.08) rectangle (3.84,1.10);
  \begin{scope}[shift={(.20,0)}]
    \fill[black] (0,0) circle[radius=1];

    \coordinate (left endpoint) at (145:.66);
    \coordinate (right endpoint) at (37:1.48);
    \draw[path line,instantstokes] (left endpoint) -- (0,0) -- (right endpoint);
    \draw[path line,instantreal] (left endpoint) -- (right endpoint);
    \node[sphere giant] at (left endpoint) {};
    \node[ads giant] at (right endpoint) {};
    \node[endpoint label,text=white,below left=2pt] at (left endpoint) {$z_1$};
    \node[endpoint label,above left=1pt] at (right endpoint) {$z_2$};
  \end{scope}

  \node[exponential,text=instantreal] at (1.61,.43) {$e^{-\lvert z_2-z_1\rvert\sqrt{\lambda}}$};
  \node[exponential,text=instantstokes] at (1.61,-.35) {$\pm\,\mathrm{i}\,e^{-(\lvert z_1\rvert+\lvert z_2\rvert)\sqrt{\lambda}}$};
\end{tikzpicture}%
}
\caption{Sphere--AdS.}
\end{subfigure}%
\hspace{.03\linewidth}%
\begin{subfigure}[t]{.31\linewidth}
\centering
\captionsetup{margin={.10\linewidth,0pt}}
\resizebox{\linewidth}{!}{%
\begin{tikzpicture}[
  x=1.75cm,y=1.75cm,
  exponential/.style={anchor=west,inner sep=0pt,font=\Large},
  endpoint label/.style={inner sep=1pt,font=\normalsize},
  ads giant/.style={circle,fill=black,minimum size=5.6pt,inner sep=0pt},
  path line/.style={line width=2.1pt,line cap=round,line join=round}
]
  \path[use as bounding box] (-1.10,-1.08) rectangle (3.84,1.10);
  \begin{scope}[shift={(.20,0)}]
    \fill[black] (0,0) circle[radius=1];

    \coordinate (left endpoint) at (34:1.30);
    \coordinate (right endpoint) at (-28:1.52);
    \draw[path line,instantstokes] (left endpoint) -- (0,0) -- (right endpoint);
    \draw[path line,instantreal] (left endpoint) -- (right endpoint);
    \node[ads giant] at (left endpoint) {};
    \node[ads giant] at (right endpoint) {};
    \node[endpoint label,above=3pt] at (left endpoint) {$z_1$};
    \node[endpoint label,below=3pt] at (right endpoint) {$z_2$};
  \end{scope}

  \node[exponential,text=instantreal] at (1.61,.43) {$e^{-\lvert z_2-z_1\rvert\sqrt{\lambda}}$};
  \node[exponential,text=instantstokes] at (1.61,-.35) {$\pm\,\mathrm{i}\,e^{-(\lvert z_1\rvert+\lvert z_2\rvert)\sqrt{\lambda}}$};
\end{tikzpicture}%
}
\caption{AdS--AdS, exterior chord.}
\end{subfigure}%

\endgroup
\caption{Giant--giant contributions.}
\label{fig:nonpert-giant-giant}
\end{figure}
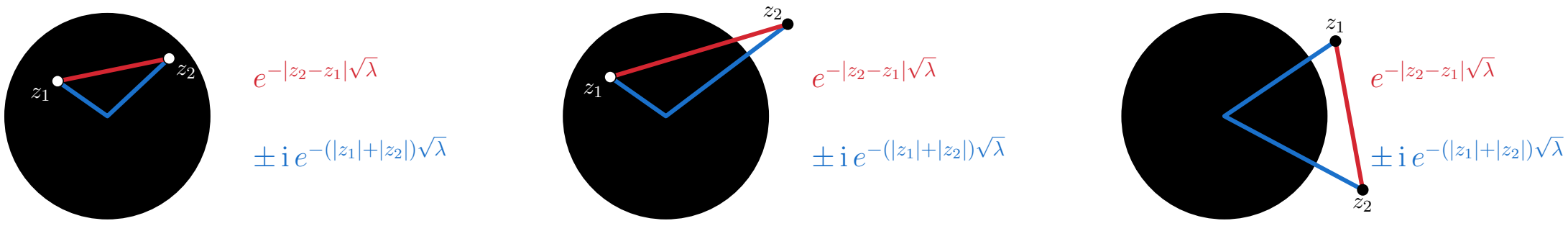

Finally "giant-giant" terms in the spectral density also have non-vanishing real non perturbative contributions of the form\footnote{Here, we explicitly write its $1/N$ dependence relative to the planar $\mathcal I^{(0)}$ terms. }:
\begin{align}
     \mathcal{I}^{(1)}_{\text{giant-giant}, (p,0)}(\lambda)|_{\mathbb{R}}&\sim \frac{1}{N}e^{-p \sqrt{\lambda}|z_i-z_j|},\\
       \mathcal{I}^{(1)}_{\text{giant-giant}, (p,0)}(\lambda)|_{\mathbb{I}}&\sim \pm i\,\frac{1}{N}e^{-p \sqrt{\lambda}\left(|z_i|+|z_j|\right)},
\end{align}
where now $|z_i-z_j|$ is the geodesic distance between the two giants (\autoref{fig:nonpert-giant-giant}). 

 Interestingly these contributions are suppressed by a factor of $1/N$ relative to the previous two types of terms. As emphasized in \cite{Brown:2025huy} these terms are reminiscent of $(p,q)$-string instantons stretching between giants. The exponent in the "edge-giant" terms can be interpreted as string instantons which end on the giant and cap off either at the north pole of the sphere or the center of AdS. Their $N$ scaling suggest that the "edge-giant" terms are due to an instanton with a disk topology, while the "giant-giant" terms come from instantons with cylinder topologies whose two ends are on the separate giants (\autoref{fig:llm-worldsheet-topologies}). These are all reminiscent of the finite-energy open giant magnon string solutions constructed in \cite{Berenstein:2020grg,Berenstein:2020jen, Berenstein:2022cju}, see also \cite{Hofman:2006xt, Berenstein:2013eya}. 
\usetikzlibrary{calc,intersections,shapes.geometric}

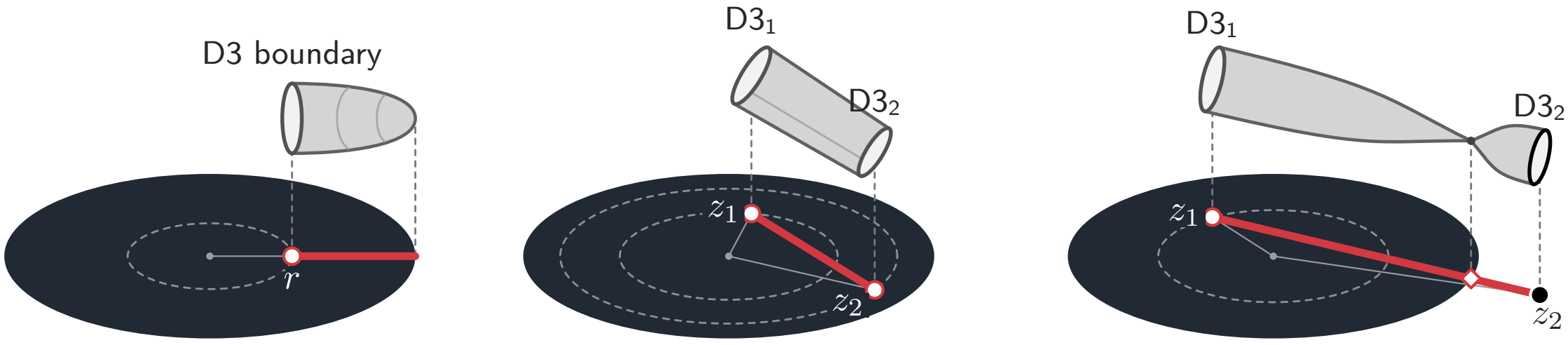
\begin{figure}[tbp]
\centering
\begingroup

\def\LLMCartoonCaptionA{Disk}
\def\LLMCartoonCaptionB{Sphere--sphere cylinder}
\def\LLMCartoonCaptionC{Sphere--AdS cylinder}

\definecolor{llmcartoondroplet}{RGB}{32,41,52}
\definecolor{llmcartoonprojection}{RGB}{211,57,64}

\newcommand{\LLMCartoondroplet}{%
  \fill[llmcartoondroplet] (0,0) ellipse (2 and .80);
  \fill[white!55!llmcartoondroplet] (0,0) circle[radius=1pt];
}

\newcommand{\LLMCartoonpoint}[3]{%
  \coordinate (#1) at ({2*(#2)*cos(#3)},{.80*(#2)*sin(#3)});
}

\newcommand{\LLMCartoonorbit}[2]{%
  \draw[#2] (0,0) ellipse [x radius={2*(#1)*1cm},y radius={.80*(#1)*1cm}];
}

\newcommand{\LLMCartoonRimEdges}[2]{%
  \coordinate (#1-top) at ($(#1)!.32cm!90:(#2)$);
  \coordinate (#1-bottom) at ($(#1)!.32cm!-90:(#2)$);
  \coordinate (#2-top) at ($(#2)!.27cm!-90:(#1)$);
  \coordinate (#2-bottom) at ($(#2)!.27cm!90:(#1)$);
}

\resizebox{\linewidth}{!}{%
\begin{tikzpicture}[
  x=1cm,y=1cm,line cap=round,line join=round,
  orbit/.style={white!48!llmcartoondroplet,dash pattern=on 1.7pt off 1.7pt,line width=.55pt},
  spoke/.style={black!40,line width=.42pt},
  segment/.style={llmcartoonprojection,line width=2.15pt},
  lift guide/.style={black!53,dash pattern=on 1.5pt off 1.6pt,line width=.55pt},
  sheet/.style={draw=black!62,fill=black!17,line width=.90pt},
  sheet line/.style={black!34,line width=.55pt},
  rim/.style={draw=black!68,fill=black!5,line width=1.05pt},
  lift rim/.style={rim,ellipse,inner sep=0pt,outer sep=0pt,sloped},
  point/.style={circle,inner sep=0pt,minimum size=4.6pt,fill=white,
    draw=llmcartoonprojection,line width=.8pt},
  ads point/.style={point,fill=black,draw=white,minimum size=5.2pt},
  edge point/.style={diamond,inner sep=0pt,minimum size=5.5pt,fill=white,
    draw=llmcartoonprojection,line width=.8pt},
  brane label/.style={font=\normalfont\sffamily\footnotesize,inner sep=1pt,text=black!85},
  inside label/.style={font=\small,text=white,fill=llmcartoondroplet,inner xsep=1.2pt,inner ysep=.4pt},
  panel caption/.style={anchor=north,align=center,text width=4.45cm,font=\small},
  outside label/.style={font=\small,text=black!85,fill=white,inner xsep=1.2pt,inner ysep=.4pt}
]
  \begin{scope}
    \LLMCartoondroplet
    \LLMCartoonorbit{.40}{orbit}
    \draw[spoke] (0,0) -- (.80,0);
    \draw[lift guide] (.80,0) -- (.80,1.34);
    \draw[lift guide] (2,0) -- (2,1.34);
    \draw[segment] (.80,0) -- (2,0);
    \node[point] at (.80,0) {};
    \node[inside label] at (.80,-.24) {$r$};

    \path[sheet]
      (.80,1.68) .. controls (1.34,1.68) and (2,1.60) .. (2,1.34)
      .. controls (2,1.08) and (1.34,1.00) .. (.80,1.00) -- cycle;
    \draw[sheet line]
      (1.35,1.635) .. controls (1.20,1.54) and (1.20,1.14) .. (1.35,1.045);
    \draw[sheet line]
      (1.70,1.564) .. controls (1.60,1.48) and (1.60,1.20) .. (1.70,1.116);
    \draw[rim] (.80,1.34) ellipse (.095 and .34);
    \node[brane label,anchor=south] at (.80,1.77) {D3 boundary};
  \end{scope}

  \begin{scope}[xshift=5.05cm]
    \LLMCartoondroplet
    \LLMCartoonorbit{.53}{orbit}
    \LLMCartoonorbit{.82}{orbit}
    \LLMCartoonpoint{sphere-one}{.53}{78}
    \LLMCartoonpoint{sphere-two}{.82}{-30}
    \coordinate (sphere-lift-one) at ($(sphere-one)+(0,1.34)$);
    \coordinate (sphere-lift-two) at ($(sphere-two)+(0,1.34)$);
    \draw[spoke] (0,0) -- (sphere-one) (0,0) -- (sphere-two);
    \draw[lift guide] (sphere-one) -- (sphere-lift-one)
                      (sphere-two) -- (sphere-lift-two);
    \draw[segment] (sphere-one) -- (sphere-two);
    \node[point] at (sphere-one) {};
    \node[point] at (sphere-two) {};
    \node[inside label] at ($(sphere-one)+(-.27,.02)$) {$z_1$};
    \node[inside label] at ($(sphere-two)+(-.26,-.15)$) {$z_2$};

    \LLMCartoonRimEdges{sphere-lift-one}{sphere-lift-two}
    \path[sheet] (sphere-lift-one-top) -- (sphere-lift-two-top)
      -- (sphere-lift-two-bottom) -- (sphere-lift-one-bottom) -- cycle;
    \draw[sheet line] ($(sphere-lift-one)!.14cm!-90:(sphere-lift-two)$)
      -- ($(sphere-lift-two)!.12cm!90:(sphere-lift-one)$);
    \path (sphere-lift-one) --
      node[lift rim,pos=0,minimum width=1.88mm,minimum height=6.4mm] {}
      node[lift rim,pos=1,minimum width=1.64mm,minimum height=5.4mm] {}
      (sphere-lift-two);
    \node[brane label,anchor=south] at ($(sphere-lift-one)+(0,.37)$)
      {D3\textsubscript{1}};
    \node[brane label,anchor=south] at ($(sphere-lift-two)+(0,.32)$)
      {D3\textsubscript{2}};
  \end{scope}

  \begin{scope}[xshift=10.35cm]
    \LLMCartoondroplet
    \LLMCartoonorbit{.56}{orbit}
    \LLMCartoonpoint{mixed-one}{.56}{122}
    \LLMCartoonpoint{mixed-two}{1.38}{-20}
    \path[name path=droplet-edge] (0,0) ellipse (2 and .80);
    \path[name path=mixed-chord] (mixed-one) -- (mixed-two);
    \path[name intersections={of=droplet-edge and mixed-chord,by=mixed-crossing}];
    \coordinate (mixed-lift-one) at ($(mixed-one)+(0,1.34)$);
    \coordinate (mixed-lift-two) at ($(mixed-two)+(0,1.34)$);
    \coordinate (mixed-lift-node) at ($(mixed-crossing)+(0,1.34)$);
    \draw[spoke] (0,0) -- (mixed-one) (0,0) -- (mixed-two);
    \draw[lift guide] (mixed-one) -- (mixed-lift-one)
                      (mixed-crossing) -- (mixed-lift-node)
                      (mixed-two) -- (mixed-lift-two);
    \draw[segment] (mixed-one) -- (mixed-two);
    \node[point] at (mixed-one) {};
    \node[edge point] at (mixed-crossing) {};
    \node[ads point] at (mixed-two) {};
    \node[inside label] at ($(mixed-one)+(-.27,.02)$) {$z_1$};
    \node[outside label] at ($(mixed-two)+(.08,-.23)$) {$z_2$};

    \LLMCartoonRimEdges{mixed-lift-one}{mixed-lift-two}
    \coordinate (mixed-left-shoulder) at ($(mixed-lift-one)!.66!(mixed-lift-node)$);
    \coordinate (mixed-right-shoulder) at ($(mixed-lift-node)!.40!(mixed-lift-two)$);
    \path[sheet]
      (mixed-lift-one-top)
      .. controls ($(mixed-left-shoulder)!.32cm!90:(mixed-lift-two)$)
              and ($(mixed-left-shoulder)!.20cm!90:(mixed-lift-two)$)
      .. (mixed-lift-node)
      .. controls ($(mixed-right-shoulder)!.20cm!90:(mixed-lift-two)$)
              and ($(mixed-right-shoulder)!.27cm!90:(mixed-lift-two)$)
      .. (mixed-lift-two-top) -- (mixed-lift-two-bottom)
      .. controls ($(mixed-right-shoulder)!.27cm!-90:(mixed-lift-two)$)
              and ($(mixed-right-shoulder)!.20cm!-90:(mixed-lift-two)$)
      .. (mixed-lift-node)
      .. controls ($(mixed-left-shoulder)!.20cm!-90:(mixed-lift-two)$)
              and ($(mixed-left-shoulder)!.32cm!-90:(mixed-lift-two)$)
      .. (mixed-lift-one-bottom) -- cycle;
    \path (mixed-lift-one) --
      node[lift rim,pos=0,minimum width=1.88mm,minimum height=6.4mm] {}
      node[lift rim,pos=1,minimum width=1.64mm,minimum height=5.4mm,draw=black] {}
      (mixed-lift-two);
    \fill[black!75] (mixed-lift-node) circle[radius=1.15pt];
    \node[brane label,anchor=south] at ($(mixed-lift-one)+(0,.37)$)
      {D3\textsubscript{1}};
    \node[brane label,anchor=south] at ($(mixed-lift-two)+(0,.32)$)
      {D3\textsubscript{2}};
  \end{scope}

  \node[panel caption] at (0,-1.02) {\textbf{(a)} \LLMCartoonCaptionA};
  \node[panel caption] at (5.05,-1.02) {\textbf{(b)} \LLMCartoonCaptionB};
  \node[panel caption] at (10.55,-1.02) {\textbf{(c)} \LLMCartoonCaptionC};
\end{tikzpicture}%
}
\endgroup
\caption{Proposed worldsheet topologies for various types of non-perturbative terms.}
\label{fig:llm-worldsheet-topologies}
\end{figure}

\section{Discussion\label{sec:discussion}}
We studied integrated four-point functions involving giant graviton operators and two $\cO_2$ operators both in the large $N$ limit and at finite $N$. Using the modular properties of the correlator we proposed a finite $N$ and finite coupling result for the integrated four-point functions, and we studied their strong 't Hooft coupling expansion. Despite the apparent complexity of the normal-ordered operators in the Gaussian matrix model, the integrated correlator has a remarkably simple expression in terms of disconnected expectation values in a Ginibre ensemble for generic Schur polynomial operators. The Ginibre representation of the correlator also reveals the origin of the strong coupling universality observed for correlators of sphere and AdS giant gravitons \cite{Brown:2025huy}. This allows us to establish the universality properties for a general class of giant HHLL integrated correlators. We conclude with some potential future directions. 

\paragraph{Holographic interpretation of the universality}

One peculiar feature of the universal tower of stringy corrections arising at strong 't Hooft coupling is that the only dependence on the details of the sphere or AdS giant operators is found in its overall sign -- more generally, only through $\nu = n_S - n_{\text{AdS}}$. This immediately implies an index-like formula for the tower of corrections in the background of giant bound states. It would be very interesting to understand the gravitational origin of this property.

\paragraph{Heavier operators and bubbling geometries}

The techniques introduced here extend naturally to arbitrary heavy operators, in particular those dual to bubbling geometries. The integrated correlators in these cases provide information about possible higher-curvature corrections to bubbling solutions, as well as their quantum corrections from the $1/N$ expansion. An interesting target would be operators whose eigenvalue density is not constant in the large $N$ limit. These are expected to describe superstar geometries, and it is known that the large $N$ analysis of these states is subtle even in the three-point function case. Another interesting setting is that of heavy states which can be tuned to criticality by taking a double scaling limit. These kinds of operators should display interesting universality properties in the double scaling limit.

\paragraph{Extension to other gauge groups}
Finally, it would be interesting to consider the universality properties in theories with different gauge groups. The case of $SU(N)$ is a natural target, and we expect to be able to use the $U(N)$ results as seeds for computing $SU(N)$ correlators as in \cite{deMelloKoch:2004crq}. For the maximal sphere giant correlator we find that the universal term is common between $U(N)$ and $SU(N)$ theories and that the $SU(N)$ correlator is expressible in terms of subdeterminant correlators of the $U(N)$ theory, and we report the complete result in \autoref{app: SU(N) maximal}. It would be interesting to understand to what extent this universality persists to orthogonal and symplectic gauge groups. 

\section*{Acknowledgments}
We would like to thank Daniele Dorigoni and Congkao Wen for discussions and comments on our results at various stages.
The work of N\v{C} was supported in part by Taighde \'Eireann - Research Ireland under the grant agreement 22/EPSRC/3832. The work of AH and HK was supported by ERC-2022-CoG - FAIM 101088193. AH is also supported by the Institut Philippe Meyer at the Ecole Normale Sup\'erieure in Paris. WW was supported by funding from the Leinweber Institute for Theoretical Physics at Stanford University. 

\textbf{Use of AI tools.} The authors accessed commercial versions of OpenAI's ChatGPT (GPT Sol) and Anthropic's Claude (Opus and Fable) for assistance with technical aspects of the work, for creation of figures, and for proofreading, particularly in dealing with hypergeometric functions and in performing checks of our proposals by explicit integration of Nekrasov's partition function. 

\appendix
\section{The complex Ginibre ensemble and half-BPS states}\label{app:ginibre}
After supersymmetric localisation, correlators of half-BPS operators in $\mathcal{N}=4$ SYM
reduce to a matrix model computation. For the observables of interest, the relevant matrix model is the
complex Ginibre ensemble: $N$ complex eigenvalues $z_1,\dots,z_N$ with joint
probability density
\begin{equation}\label{eq:jpdf}
P(z_1,\dots,z_N)=\frac{1}{\mathsf{Z}_N}\,\prod_{i<j}|z_i-z_j|^2\,\prod_{i=1}^N e^{-|z_i|^2}\,.
\end{equation}
This is a determinantal point process. Introducing the normalised single-particle
wavefunctions
\begin{equation}\label{eq:wf}
\phi_n(z)=\frac{z^{\,n}}{\sqrt{\pi\,n!}}\,e^{-|z|^2/2}\,,\qquad
\int dz d\bar z\,\phi_m(z)\overline{\phi_n(z)}=\delta_{mn}\,,
\end{equation}
the ensemble \autoref{eq:jpdf} is the ground state of $N$ free fermions occupying the lowest
$N$ modes $\{0,1,\dots,N-1\}$. All correlations are built from the reproducing kernel
\begin{equation}\label{eq:kernelvac}
K_N(z,w)=\sum_{n=0}^{N-1}\phi_n(z)\overline{\phi_n(w)}
=\frac{e^{-(|z|^2+|w|^2)/2}}{\pi}\sum_{n=0}^{N-1}\frac{(z\bar w)^{\,n}}{n!}\,,
\end{equation}
the one-point density being its diagonal, $\rho(z)=K(z,z)$. The labels $\boldsymbol{h}=(h_1, h_2, \dots , h_N)$ label the occupation numbers of the free fermions.

By orthogonality the kernel satisfies the following normalization, hermiticity, and gluing conditions:
\begin{equation}
\begin{aligned}
    &\int dz d\bar z\,|K_{N}(z,z)|=N, \quad K_{N}(z,w)= K_{N}(w,z)^*,\\
    &\int dw d\bar w\, K_{N}(z,w) K_{N}(w, z')= K_{N}(z,z').
\end{aligned}
\end{equation}
where $dz d\bar z= dz d\bar{z}$.
By symmetry of the measure, all expectation values in the ensemble are reducible to determinants of one-complex-dimensional Gaussian integrals. 
From the kernel one can define the eigenvalue distribution function 
\begin{equation}
\begin{aligned}
   \rho_N(z)&= K_N(z,z)=\frac{1}{\pi} e^{-|z|^2} \sum_{n=0}^{N-1} \frac{( z\bar{z})^{n}}{n!}.\\
\end{aligned}
\end{equation}
\paragraph{Young-diagram states.}
One set of half-BPS states we are interested in are labelled by a Young diagram $R=(R_1\ge R_2\ge\cdots\ge R_N)$ maps to an
excited fermionic state in which the occupied modes are the shifted weights
\begin{equation}\label{eq:shift}
h_i=R_i+N-i\,,\qquad i=1,\dots,N\,.
\end{equation}
The operator is then described by a set of occupation numbers $n_p^R \in \{0,1\}$ corresponding to whether a particular free fermion orbital is filled or not. For example the vacuum occupation numbers are 
\begin{equation}
    n_p^0=1, \quad 0 \leq p\leq N-1.
\end{equation}
It makes sense to define kernels associated to a Young-diagram, $K_R(z,w)$;
the following formulae will be useful later:
\begin{equation}
\begin{aligned}
    K^R(z,w)&= \sum_{p\geq0} n_p^R\, \phi_p(z) \overline{\phi_p(w)}\\
     |K^R(z,w)|^2&= \sum_{p,q\geq0} n_p^R n_q^R\, \phi_p(z) \phi_q(w) \overline{\phi_q(z)} \overline{\phi_p(w)}\\
    \rho^R(z) \rho^R(w)&= \sum_{p,q\geq0} n_p^R n_q^R\,|\phi_p(z)|^2\,|\phi_q(w)|^2.
\end{aligned}
\end{equation}

\subsection{Determinant insertion}
The complex matrix model correlator for the heavy operator $O_{\mathcal D_N}(Z)=\det(Z)$ is associated with the eigenvalue measure 
\begin{equation}
 \frac{1}{\mathcal{Z}_{Z\bar{Z}}} \prod_{j=1}^N \, e^{-|z_j|^2}\, |z_j|^2\times \big|\Delta(z)\big|^2,
\end{equation}
which is still of determinant form. Because of this form of the integration measure, the relevant orthogonal polynomials are still monomials, but the determinant factor has the effect of shifting the orbital levels up by one. This means that the kernel in this case is the projector into Hilbert space with $N+1$ orbitals filled and the lowest orbital removed. Since the wavefunction for the lowest eigenvalue is $z^0 = 1$ the kernel and density have a simple form in terms of the vacuum kernel for $N+1$ fermions, minus the contribution from the lowest eigenvalue:
\begin{equation}
\begin{aligned}
    K_{N}^{\mathcal D_N}(z,w) &= K_{N+1}(z,w)- \frac{1}{\pi} e^{-\frac{1}{2}(|z|^2+ |w|^2)}\\
    \rho_N^{\mathcal D_N}(z) &= \rho_{N+1}(z)-\frac{1}{\pi} e^{-|z|^2}.
\end{aligned}
\end{equation}

\begin{figure}[t]
    \centering
    \includegraphics[width=0.5\linewidth]{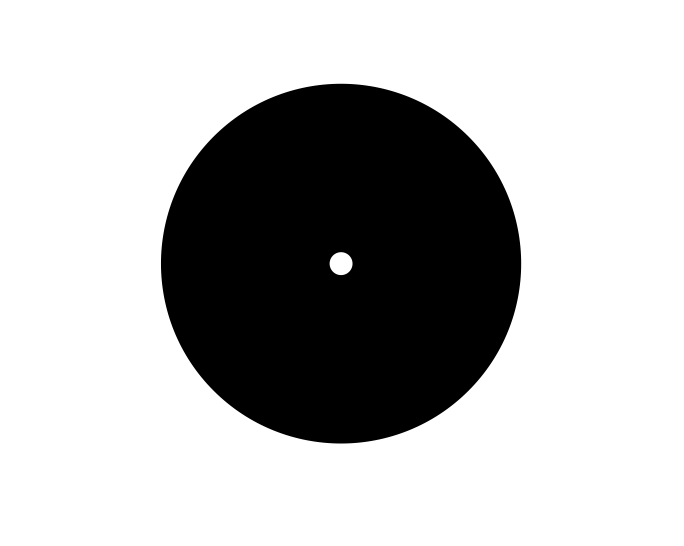}
    \caption{The eigenvalue distribution corresponding to the maximal determinant operator. }
    \label{fig:maximal-det}
\end{figure}

\subsection{Ring distribution}
We will need the kernels for the single-row and single-column Schur polynomials. The single column Schur polynomials are subdeterminant operators. The shifted determinant describes a semiclassical sphere giant at a fixed position, while the subdeterminant describes a fixed $R$-charge wavefunction. The distribution and kernel associated to a subdeterminant of rank $\Delta = N-M<N$ is obtained by removing the $M$-th orbital from the Hilbert space of $N+1$ filled orbitals :
\begin{equation}  
\begin{aligned}
    K^{\mathcal D_\Delta}_{N}(z,w)&= K_{N+1}(z,w)- \frac{1}{\pi}e^{-\frac{1}{2}(|z|^2+ |w|^2)}\frac{(z\bar{w})^M}{M!}\\
\rho^{\mathcal D_\Delta}_N&= \rho_{N+1}(z)-\frac{e^{-|z|^2}}{\pi} \frac{|z|^{2M}}{M!}.
\end{aligned}
\end{equation}
where $M<N$. This formula is exact because its a linear combination of kernels for disks. 

\begin{figure}[t]
    \centering
    \includegraphics[width=0.5\linewidth]{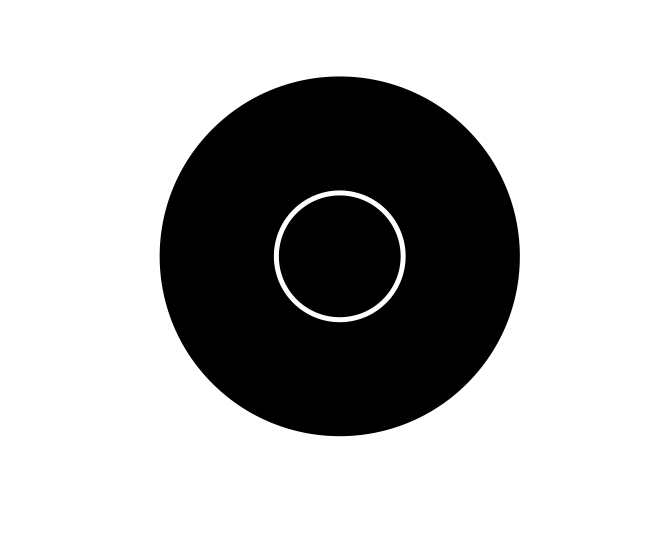}
    \caption{The eigenvalue distribution corresponding to the subdeterminant operator. }
    \label{fig:subdeterminant}
\end{figure}

Similarly for a single row Schur polynomial of rank $\Delta$ we should add the $(N+\Delta)$-th orbital to the Hilbert space of the first $N-1$ orbitals:
\begin{equation}  
\begin{aligned}
    K_{N}^{\text{AdS}_\Delta}(z,w)&= K_{N-1}(z,w)+ \frac{1}{\pi}e^{-\frac{1}{2}(|z|^2+ |w|^2)}\frac{(z\bar{w})^{(N+\Delta-1)}}{(N+\Delta-1)!}\\
\rho^{\text{AdS}_\Delta}_N(z)&= \rho_{N-1}(z)+ \frac{e^{-|z|^2}}{\pi} \frac{|z|^{2(N+\Delta-1)}}{(N+\Delta-1)!}.
\end{aligned}
\end{equation}

\subsection{Shifted determinant}
Now we consider the case of the shifted determinant $|\!\det(Z-\xi)|^2$. The relevant orthogonal polynomials were found in \cite{Bergere:2003ht}. To construct the kernel we need orthogonal polynomials $q_n(z;\xi)$ for the following shifted distribution
\begin{equation}
  \frac{1}{\pi}  \int dz d\bar{z}\, e^{-|z|^2}|z-\xi|^2\, q_n(z) q_m^*(z)= \kappa_{n}(\xi, \bar{\xi})\, \delta_{n,m}.
\end{equation}
Consider the polynomials $\varphi_n(z)= (z-\xi) q_n(z;\xi)$. Clearly these are orthogonal with respect to the original measure
\begin{equation}
  \frac{1}{\pi}  \int dz d\bar{z}\, e^{-|z|^2} \, \varphi_n(z) \varphi_m^*(z)\propto\delta_{n,m},
\end{equation}
Since $\varphi_n(z)$ is a polynomial of degree $n+1$ the span of $\varphi_n(z)$ with $n < N$ lies inside the span of $\left\{1, z, \dots, z^{N}\right\}$. The kernel  $K^{\xi}$ is the projector into the span of $\varphi_n$ for $n<N$ and from the relation above it is given by first projecting into the span of $\left\{1, z, \dots, z^{N}\right\}$ and then subtracting the orthogonal complement. In terms of kernels this means that 
\begin{equation}
     \sum_{n=0}^{N-1} \frac{\varphi_n(z) \varphi^*_n(w)}{\kappa_n}= \sum_{n=0}^{N} \frac{|z\bar{w}|^n}{n!}- \Pi_\perp(z,w; \xi).
\end{equation}
Because the complement is one dimensional it is enough to find a polynomial $Q_N(z,\xi)$ which is orthogonal to all of the $\varphi_n$ with $n<N$
\begin{equation}
    \frac{1}{\pi}  \int dz d\bar{z}\, e^{-|z|^2} \,Q_N(z, \xi)\, (\bar{z}-\bar{\xi}) q^*_n(z)=0.
\end{equation}
The kernel of the unperturbed distribution does the job (these are the $Q_n$ polynomials in eq (12) of \cite{Bergere:2003ht}). From this we get
\begin{equation}
\begin{aligned}
  K^{\text{shifted}}_{N}(z,w;\xi)&= K_{N+1}(z,w)- \frac{K_{N+1}(z, \xi)K_{N+1}( \xi,w)}{K_{N+1}( \xi, \xi)} \\
  \rho^{\text{shifted}}_{N}(z;\xi)&= \rho_{N+1}(z)- \frac{|K_{N+1}(z, \xi)|^2}{K_{N+1}( \xi, \xi)}. 
\end{aligned}
\end{equation}

\subsection{Coherent state}

For AdS giant gravitons the operator insertion can be expressed as 
\begin{equation}
    \int d\chi d \chi^\dagger \, e^{\bar{\xi} \chi^\dagger Z\chi}\propto \int \,ds \frac{e^{ s \bar{\xi}}}{\det(Z-s)}.
\end{equation}
Using partial fraction decomposition we can show that \begin{equation}
    \frac{\Delta_N(z)}{\det(z-s)}= \sum_{k=1}^N \frac{1}{z_k-s} \Delta_{N-1}(z_1, \dots ,\hat{z}_k,\dots z_N),
\end{equation}
where $\Delta_{N-1}$ is the Vandermonde with one of the eigenvalues removed, and by permutation symmetry of the integral over $z_i$ all terms give the same answer so we can isolate the $N$th eigenvalue from the rest. The integral over $s$ is a Hilbert transform and formally we have
\begin{equation}
   \frac{1}{2\pi } \int ds \, \frac{e^{s \bar{\xi}}}{z-s}\propto e^{z \bar{\xi}}.
\end{equation}
This means that effectively the last eigenvalue decouples as long as $\xi$ is not in the support of $z_1, \dots, z_{N-1}$ and its wave function is roughly of the form
\begin{equation}
 e^{-|z|^2}  | \Psi(z; \xi)|^2\,\propto e^{-|z-\xi|^2}.
\end{equation}
This wavefunction is not orthogonal to the wavefunctions of the other orbitals. To find the appropriate orthogonal wavefunction we must find a function $\tilde{Q}_{N}(z;\xi)$ which is orthogonal to all monomials of degree less than $N-1$ and normalized with respect to the shifted Gaussian measure. Such a function is 
\begin{equation}
    \tilde{Q}_{N}(z; \xi)= \sum_{k=N-1}^{\infty} \frac{(z\,\bar{\xi})^k}{k!}.
\end{equation} 
So the kernel for the coherent state insertion is obtained by the adding this state to the span of the first $N-1$ orbitals. 
The kernel and density are given by
\begin{equation}
\begin{aligned}
   K_N^{\text{cs}}(z,w;\xi)&= K_{N-1}(z,w)+ \frac{e^{-\frac{1}{2}(|z|^2 + |w|^2)}}{\pi} \frac{\tilde{Q}_{N}(z, \xi)\tilde{Q}_{N}( \xi,w)}{\tilde{Q}_{N}(\xi, \xi)}    \\
     \rho_N^{\text{cs}}(z;\xi)&= \rho_{N-1}(z)+ \frac{e^{-|z|^2}}{\pi} \frac{|\tilde{Q}_{N}(z, \xi)|^2}{\tilde{Q}_{N}(\xi, \xi)}  .
\end{aligned}
\end{equation}

\section{Free fermion overlaps}\label{app:Overlaps}
In this appendix we discuss some of the technical details and building blocks of the spectral densities. The starting point is the fact that the coefficients or the perturbative expansion of the integrated correlators are sums of binomial convolutions. 
\subsection{Binomial Convolution}\label{app: Binomial convolution}

The form of the perturbative coefficients $c_{2\ell}$ is in general the following
\begin{align}
    c_{2\ell} = \sum_{j=0}^{2\ell}\, (-1)^j \binom{2\ell}{j}\, \alpha_{2\ell-j}\,\beta_{j}\,.
\end{align}
Now let us define two series
\begin{align}
    A(x) \equiv \sum_{k=0}^{\infty}\, \frac{\alpha_k}{k!}\,t^k\,, \qquad B(t) \equiv \sum_{k=0}^{\infty}\, \frac{\beta_k}{k!}\,t^k\,.
\end{align}
It can be shown that the coefficient of the $t^{2\ell}$ factor of $A(t) B(-t)$ is  $c_{2\ell}/ (2\ell)!$ or in other words
\begin{align}
    c_{2\ell} = (2\ell)! [t^{2\ell}] A(t)B(-t)\,.
\end{align}

One can define the generating function of $c_{k}$ as 
\begin{align}
    C(t) = \sum_{k = 0}^\infty \frac{c_{k}}{k!} t^k. 
\end{align}
When these are calculated in the matrix model only the even contributions matter, and one obtains expressions of the form:
\begin{align}
    C(t) = e^{t^2}P(-t^2)  = \sum_{k=0}^\infty\,\frac{c_{2k}}{(2k)!} t^{2k}\,,
\end{align}
where $P(t)$ is a polynomial. 
Note that the prefactor $e^{t^2}$ diverges in the positive direction along $t$. 
Defining $x = -t^2$, we write
\begin{align}\label{eq:C-expansion-even}
    C(x) = e^{-x}P(x) = \sum_{k=0}^{\infty}\,\frac{c_{2k}}{(2k)!}(-x)^k\,. 
\end{align}
We will explain in the next subsection \autoref{app: mellin transform spectal} that the Mellin transform   extracts the coefficients $c_{2k}$ of this asymptotic expansion.

Let us see how it works in more detail for our example. 
The coefficients of the binomial contributions for our relevant cases can be separated into two kinds of terms, the disconnected terms which are build from single eigenvalue densities, and the connected terms which are build from integrals of kernels\footnote{Here connected and disconnected refer to the correlators of the Ginibre ensemble, the correlator itself is a sum of connected three-point functions in the gaussian matrix model.}:
\begin{equation}
\begin{aligned}
  \text{Corr}^{\text{disc}}_{n,m}(\mathcal{H}) &= \Delta_n^{\mathcal{H}} \mu_m+ \Delta_m^{\mathcal{H}} \mu_n+ \Delta_n^{\mathcal H}\Delta_m^{\mathcal{H}} + \Delta_{n+m}^{\mathcal{H}} \\
   \text{Corr}^{\text{conn}}_{n,m}(\mathcal{H}) &= -\delta \mathcal{K}^{\mathcal{H}}_{n,m}.
\end{aligned}
\end{equation}
 For concreteness we will restrict to the case where the operator $\mathcal{H}$ is a Schur polynomial associated to a Young diagram $R$.
From the definitions of $\mu_n$ and $\Delta_n^R$ we need the generating functions
\begin{equation}
    \sum_{n=0}^\infty \frac{t^n}{n!}\, \psi_n(z+\bar z) = e^{-\frac{1}{2}t^2+ t(z + \bar z)},
\end{equation}
and every contribution the coefficients of the integrated correlator reduce to the integrals of the form
\begin{equation}\label{eq:disp}
\frac1\pi\int dz d\bar z \;z^{\,p}\,\bar z^{\,q}\,e^{-|z|^2}\,e^{t\,(z+\bar z)}=e^{t^2}\,p!\;t^{q-p}\,L_p^{(q-p)}(-t^2)\qquad(p\le q)\,
\end{equation}
with $L_p^{(\alpha)}(x)$ the associated Laguerre polynomial. The building blocks of the disconnected terms are encoded in the functions:
\begin{equation}
\begin{aligned}
    A_R(t)&= \sum_{n=0}^\infty \frac{t^n}{n!} \Delta^R_{n}= e^{\frac{t^2}{2}} \sum_{p\geq0} (n_p^R -n^0_p) L_p(-t^2)\\
    B(t)&=\sum_{n=0}^\infty \frac{t^n}{n!} \mu_{n}= e^{\frac{t^2}{2}} \sum_{p=0}^{N-1} L_p(-t^2)=e^{\frac{t^2}{2}}\sum_{n=0}^\infty n_p^0 L_p(-t^2). 
\end{aligned}
\end{equation}
The disconnected contributions to the coefficients may be extracted from the series coefficients of the function (in terms of the variable $x=-t^2$):
\begin{equation}
\begin{aligned}
    C_R^{\text{disc}}(x)
    &= e^{-x} \sum_{p, q\geq 0} (n_p^R n_q^R- n_p^0 n_q^0) L_p(x) L_q(x). 
\end{aligned}
\end{equation}
A similar calculation gives the following form for the kernel/connected contributions to the generating functions of the coefficients
\begin{equation}
    C^{\text{conn}}_R(x)= e^{-x} \sum_{p, q\geq 0} (n_p^R n_q^R- n_p^0 n_q^0) \frac{\min(p,q)!}{\max(p,q)!}x^{|p-q|}\left[L_{\min(p,q)}^{(|p-q|)}(x) \right]^2.
\end{equation}

\subsection{Mellin transform and spectral density} \label{app: mellin transform spectal}
As mentioned in the last subsection, the Mellin transform of $C(x)$ can be used to read off the coefficients of the expansion \autoref{eq:C-expansion-even} from its analytic structure. 
The Mellin transform of $C(x)$ is 
\begin{align}
    M[C](s) = \int_0^{\infty}\,dx\, x^{s-1}\, C(x) = \int_0^{\infty}\,dx\, x^{s-1}\,e^{-x}P(x)\,.
\end{align}
The residues of $M[C](s)$ at non-positive integers give $(-1)^\ell\,c_{2\ell}/(2\ell)!$, or
\begin{align}
\label{eq:Coeffs}
    c_{2\ell} = (-1)^{\ell} (2\ell)!\,\mathrm{Res}_{s= -\ell}\,M[C](s)\,.
\end{align}

Now we introduce the spectral densities
\begin{equation}
\begin{aligned}
  \mathcal{F}_R^{\text{disc}}(s)&= \frac{1}{\Gamma(s)} \int_0^\infty dx \, x^{s-1}\,
  C_R^{\text{disc}}  (x),\\
  \mathcal{F}_R^{\text{conn}}(s)&= \frac{1}{\Gamma(s)} \int_0^\infty dx \, x^{s-1}\,
  C_R^{\text{conn}}  (x)\\
  \mathcal{F}_R(s)&= \mathcal{F}_R^{\text{disc}}(s)- \mathcal{F}_R^{\text{conn}}(s).
\end{aligned}
\end{equation}
The perturbative coefficients of the integrated correlator are then given by
\begin{equation}
    c^R_{2\ell}= \frac{(2\ell)!}{\ell!} \mathcal{F}_R(-
    \ell).
\end{equation}
We can then check that for $p\leq q$ the following formula holds after analytic continuation
\begin{equation}
    \frac{p!}{q!\,\Gamma(s)} \int_0^\infty dx \, x^{s+q-p-1}\, e^{-x} \left[L_{p}^{(q-p)}(x)\right]^2= \frac{1}{\Gamma(1-s)} \int_0^\infty dx \, x^{-s}\, e^{-x} \, L_p(x) L_q(x).
\end{equation}
This implies the reflection formula for all Schur polynomial operators $\mathcal{F}_R^{\text{disc}}(s)= \mathcal{F}_R^{\text{conn}}(1-s)$, and so the entire perturbative series can be recovered from the disconnected contributions.

 \section{Finite $N$ maximal giant correlator for $SU(N)$}\label{app: SU(N) maximal}
Here we present a finite $N$ formula for the maximal sphere giant integrated correlator in the $SU(N)$ theory. This completes the asymptotic results presented in \cite{Brown:2026dhy}. The idea is relate the $SU(N)$ calculations to $U(N)$ correlators by introducing an auxiliary ghost field $c$ \cite{deMelloKoch:2004crq}:
\begin{equation}
   \langle c c^*\rangle= \langle c^* c\rangle = -\frac{1}{N}, \quad \langle cc\rangle=\langle c^* c^*\rangle=0.
\end{equation}
This ghost field can be used to impose the tracelessness condition in the $SU(N)$ Wick contractions by shifting the matrices $Z$ as follows:
\begin{equation}
\langle Z_i^j \bar{Z}_k^l\rangle_{SU(N)}=\big\langle (Z_i^j + c \,\delta_i^j)  (\bar{Z}_k^l + c^* \,\delta_k^l)\big\rangle_{U(N), cc^*}= \delta_i^l\delta_k^j- \frac{1}{N}\delta_i^j \delta_k^l.
\end{equation}
This is particularly useful for determinant operators since we can expand in terms of subdeterminants
\begin{equation}
    \det(Z+c\,\mathbb{I})= \sum_{k=0}^{N} c^{N-k} \mathcal{D}_k(Z).
\end{equation}
This allows us to recast the $SU(N)$ maximal giant correlator as a sum of $U(N)$ non-maximal giant correlators. We have one such expansion for each of the two heavy operator insertions. Notice that off-diagonal contributions where the two subdeterminants have different dimensions vanish. In the $U(N)$ matrix model we compute normalized correlators, so to obtain the $SU(N)$ answer we need to remove the normalization factors for the heavy operators. The normalizations of the determinant in the $SU(N)$ theory can be worked out from the normalization for $U(N)$ (\autoref{eq:heavy-insertion-normalization}) from the expansion above:
\begin{equation}
    \mathsf{N}_{\mathcal D_N}^{SU(N)}=\sum_{k=0}^N k! \left(-\frac{1}{N}\right)^k \,\mathsf{N}^{U(N)}_{\mathcal{D}_{N-k}} = N! \,\frac{1-\left(-\frac{1}{N}\right)^{N+1}}{1+\frac{1}{N}}.
\end{equation}
At the level of the spectral densities this means 
\begin{align}
    \mathcal{F}_{\mathcal D_N}^{SU(N)}(s)&= \frac{1}{|\mathsf{N}_{\mathcal D_N}|_{SU(N)}^2}\sum_{k=0}^{N}\big\langle (cc^*)^{N-k}\big\rangle_{c,c^*}\, |\mathsf{N}^{U(N)}_{\mathcal{D}_k}|^2 \, \mathcal{F}_{\mathcal{D}_k}^{U(N)}(s)\\
    &=\frac{1+\frac{1}{N}}{1-\left(-\frac{1}{N}\right)^{N+1}}\, \sum_{k=0}^{N} \left(-\frac{1}{N}\right)^{N-k}\, \, \mathcal{F}_{\mathcal{D}_k}^{U(N)}(s).
\end{align}
In particular this implies that the universal edge term is the same between $U(N)$ and $SU(N)$ theories. We believe a similar argument implies that the edge contributions are universal between $U(N)$ and $SU(N)$ theories for all giant operators. This calculation also explains the factors $\frac{1}{1-\left(-\frac{1}{N}\right)^{N+1}}$ in the results of \cite{Brown:2026dhy}.
\bibliographystyle{JHEP}
	\cleardoublepage

\renewcommand*{\bibname}{References}

\bibliography{references}
\end{document}